\documentclass[twocolumn]{aastex7}

 \usepackage{url}
\usepackage{graphicx}   %
\usepackage{amsmath}    %
\usepackage{amssymb}    %
\usepackage{makecell}

\makeatletter
\newcommand*{\hyperlinkcite}[1]{\hyper@link{cite}{cite.#1}}%

\makeatother

\newcommand{\marius}[1]{#1}

\newif\ifshownotes
\shownotestrue

\shorttitle{MHD Winds in Protoplanetary Disks}
\shortauthors{Lehmann et al.}
\begin{document}

\title{Observational Signatures of MHD Winds in Protoplanetary Disks}

\author[0000-0002-0496-3539]{Marius Lehmann}
\email{mariusl@iastate.edu}
\affiliation{Department of Physics and Astronomy, Iowa State University, Ames, IA 50011, USA}

\author[0000-0002-3771-8054]{Jacob B. Simon}
\email{jbsimon@iastate.edu}
\affiliation{Department of Physics and Astronomy, Iowa State University, Ames, IA 50011, USA}

\author[0000-0003-2657-1314]{Kevin Flaherty}
\email{kevin.flaherty@williams.edu}
\affiliation{Department of Physics and Astronomy, Williams College, Williamstown, MA 01267, USA}

\author[0000-0002-4803-6200]{A. Meredith Hughes}
\email{amhughes@wesleyan.edu}
\affiliation{Department of Astronomy, Wesleyan University, Middletown, CT 06459, USA}

\author[0000-0003-1413-1776]{Charles J. Law}
\email{law06855@umn.edu}
\affiliation{Minnesota Institute for Astrophysics, School of Physics and Astronomy, University of Minnesota, Minneapolis, MN 55455, USA}

\begin{abstract}
Magnetized winds can drive accretion in protoplanetary disks, but their observational signatures remain uncertain. We use global, axisymmetric non-ideal magnetohydrodynamic simulations and synthetic $^{12}$CO $J=2$--1 and [C\,{\sc i}]~1--0 observations to test how field strength, far-ultraviolet (FUV) shielding, and disk evolution affect wind signatures.

Near systemic velocity, poloidal wind motion distorts the Keplerian emission lobes into spiral-shaped features in channel maps. The [C\,{\sc i}] features are clearest for initial midplane plasma beta values of $\beta_0=(2.5\text{--}5)\times10^3$. The $^{12}$CO maps show spirals only in the strongest-field fiducial model ($\beta_0=1.25\times10^3$). Deeper FUV penetration shifts emission into slower, rotation-dominated gas and can erase the apparent spirals even while the wind persists. In the two strongest-field models, spirals dim over $\sim10^4$~yr after peak brightness, partly as CO columns decline. They remain visible through the end of the simulations ($\sim28{,}000$~yr). Aligned Hall drift and higher stellar X-ray luminosity can promote asymmetries across the disk midplane, yielding lopsided [C\,{\sc i}] channel maps. Winds fill the central dip of the integrated [C\,{\sc i}] profile and can mimic microturbulent broadening, while $^{12}$CO largely retains a double-peaked profile. Ambipolar heating of the midplane current layer produces narrow, bright $^{12}$CO stripes in the two strongest-field runs.

Our sensitivity estimates favor deep ALMA Band~8 observations at $0.2''$--$0.3''$ angular resolution to recover extended [C\,{\sc i}] wind signatures. In $^{12}$CO, the narrow stripes are the most promising targets and require resolution finer than $0.1''$ to resolve the heated accretion layer.
\end{abstract}


\section{Introduction}\label{sec:intro}

Magnetic fields influence the evolution of protoplanetary
disks and the conditions for planet formation. Magnetic
stresses transport angular momentum and drive accretion,
while magnetically launched winds remove gas from the
disk \citep{bai2017,Pascucci2023}. MHD processes can also
generate gas substructures and organized accretion flows
\citep{roberts2025,roberts2026}, modifying the settling,
migration, and concentration of solids. Recent simulations
show that these flows and the associated pressure
structures can enhance dust concentration in wind-launching
disks, potentially promoting planetesimal formation
\citep{Hsu2026,Huang2026}. Establishing their importance
requires observational constraints on magnetic fields and
their dynamical effects.

MHD disk winds offer a mechanism for sustaining accretion over the
several-million-year lifetimes of protoplanetary disks
\citep{Pascucci2023}. The low ionization
fraction in much of the disk introduces non-ideal MHD
effects that can suppress the magnetorotational instability
(MRI; \citealt{balbus1991}), while permitting magnetic
stresses and winds to sustain accretion
\citep{bai2017}. Gas coupled to a large-scale
poloidal magnetic field gains angular momentum as it
accelerates away from the disk, allowing the remaining
material to accrete inward. Such outflows can coexist
with a largely laminar disk, with their strength and
structure depending on magnetic flux, ionization, and
the thermal properties of the atmosphere
\citep{bai2017,Gressel2020}.

Observations increasingly support the presence of magnetic
fields and disk winds, although identifying their contribution
to individual kinematic features remains challenging.
Early CN Zeeman polarization measurements set upper
limits of $0.8$~mG on the vertical field and $30$~mG on the toroidal
field in TW~Hya \citep{Vlemmings2019}. In AS~209, the reported upper
limits on the net field were $6.2$ and $5.2$~mG (vertical) and $8.7$
and $7.3$~mG (toroidal) on the redshifted and blueshifted sides,
respectively \citep{Harrison2021}.
Using differential Zeeman broadening and excitation analysis of CN
emission in TW~Hya, \citet{teague2025b} infer total magnetic-field strengths
of approximately $6$--$13$~mG and lower bounds on plasma $\beta$ of order
$10^{-2}$--$10^{-1}$ in the CN-emitting layer at radii
$R\simeq60$--$120$~AU and estimated heights
$z/R\simeq0.2$--$0.3$.

Spatially resolved observations
with the Atacama Large Millimeter/submillimeter Array
(ALMA) also reveal
departures from Keplerian rotation that may trace
outflowing gas.
Examples include a coherent upward flow from an annular gap
near 200~AU in AS~209
\citep{GallowaySprietsma2023} and a rotating CO outflow in HH~30
\citep{Louvet2018}.
Using data from the exoALMA Large Program \citep{teague2025},
\citet{pinte2025} report non-Keplerian structures including large-scale
arcs, velocity kinks, and filamentary features. Their physical origins
remain uncertain.
Similarly, \citet{Law2026} find extended, non-Keplerian CO
emission in the edge-on GoHam disk that is consistent with a wind but
does not uniquely distinguish magnetic launching from
photoevaporation. Interpreting these features requires
predictions connecting the flow to the observable emission.

The chemical stratification of the disk atmosphere is central
to this connection. CO traces molecular gas below its
photodissociation front, whereas neutral carbon occupies
a more exposed layer between the CO dissociation and
carbon ionization fronts. In IM~Lup, \citet{Law2023}
resolve [C\,{\sc i}]~1--0 emission at $z/R\gtrsim0.5$, above the
$^{12}$CO layer at $z/R\simeq0.3$--$0.4$. In HD~163296, the ordering is
reversed on average: [C\,{\sc i}]~1--0 lies below $^{12}$CO $J=2$--1.
\citet{Urbina2024} suggest that vertical mixing or deeper UV penetration
could explain the lower [C\,{\sc i}] emission layer. These tracers
can therefore sample different parts of the transition
from disk rotation to wind outflow. Wind visibility depends on the flow
and on the location, abundance, and temperature of the emitting gas.

Previous numerical studies have demonstrated that magnetically driven disk winds can produce distinctive molecular and atomic emission signatures, including non-Keplerian channel-map structures and altered integrated line profiles.
\citet{Gressel2020} combined radiation-MHD simulations
with chemical and line-transfer postprocessing. Their
magnetically driven outflow produced blueshifted,
asymmetric [O I] $63.2\,\mu\mathrm{m}$, [C\,{\sc i}]~1--0 (492~GHz), and HCN line profiles, together with
characteristic asymmetries in the velocity maps.
The outflow in their simulations also largely suppressed the double-peaked
[C\,{\sc i}] profile. 

\citet{Hu2025} subsequently modeled $^{12}$CO
$J=2$--1 and [C\,{\sc i}]~1--0 emission from magnetized
and photoevaporative winds using global 2D axisymmetric
Athena++ simulations \citep{Stone2020} with fully coupled
thermochemistry. Their models covered radii of 10--500~AU at moderate
resolution, leaving the inner disk and the denser wind
launched there outside the domain. They simulated one hemisphere and
used a reflecting boundary to impose symmetry across the midplane, so
asymmetries across the disk midplane could not develop. They found twisted and figure-eight channel-map
structures in magnetized winds and related them to
projected poloidal motion using parametric velocity
maps and reconstructed CO optical-depth surfaces.
Their weaker-wind models produced subtle distortions resembling
planet-induced velocity kinks. Their predicted [C\,{\sc i}] emission was
weak and largely optically thin. They suggested that including the denser
inner wind could increase the neutral carbon density and thereby brighten
the line. Thus, interpreting departures
from Keplerian channel patterns requires accounting for
both wind kinematics and the regions sampled by each tracer.

However, the physical conditions governing the strength, morphology, and persistence of these signatures remain incompletely understood. In particular, their dependence on magnetic-field strength, ionization structure, and secular disk evolution complicates the interpretation of individual observational features.
In this work, we use global non-ideal MHD simulations coupled to synthetic CO and [C\,{\sc i}]~1--0 observations to investigate these dependencies systematically. By varying magnetic-field strength and FUV shielding, tracking the evolution of line-forming gas, and isolating the contributions of individual velocity components, we identify the physical mechanisms governing observable wind signatures. We further investigate the emergence of asymmetric outflows and quantify the detectability of the predicted signatures with ALMA.

The paper is structured as follows. Sections~\ref{sec:model} and \ref{sec:numerical_methods} describe the disk model and the numerical MHD solver, respectively. Section~\ref{sec:inner_evolution} outlines the early evolution of the inner disk and wind and compares the results against previous simulations. Section~\ref{sec:synthetic_observations} presents synthetic channel maps, moment maps, and line profiles produced from our simulations, and shows how the MHD wind shapes each. Sections~\ref{sec:wind_time_evolution}--\ref{sec:wind_thermal_effects} trace the secular evolution of the wind signatures and examine the origins and observational consequences of asymmetries across the disk midplane and thermal structures developing in our simulations. Section~\ref{sec:discussion} compares our results with earlier simulations and existing observations, assesses detectability, and outlines strategies for future observations. Section~\ref{sec:summary} summarizes our findings.

\section{Global MHD Disk Model}
\label{sec:model}

\subsection{Governing Equations}
\label{sec:eqs}

We solve the non-ideal MHD equations in spherical coordinates
$(r,\theta,\phi)$ centered on the star, with $\theta$ measured from the
disk rotation axis and $\phi$ the azimuth in the disk plane. The
cylindrical radius is $R=r\sin\theta$, and the signed height relative
to the disk midplane is $z=r\cos\theta$, with $z=0$ at the midplane.
The governing conservation laws are
\begin{align}
  \frac{\partial \rho}{\partial t}
  &+ \nabla \cdot \left( \rho \boldsymbol{v} \right) = 0,
  \label{eq:mass} \\
  \frac{\partial \left( \rho \boldsymbol{v} \right)}{\partial t}
  &+ \nabla \cdot \left(
      \rho \boldsymbol{v}\boldsymbol{v}
      - \boldsymbol{B}\boldsymbol{B}
      + P^{*} \mathbf{I}
    \right) = -\rho \nabla \Phi,
  \label{eq:mom} \\
  \frac{\partial E}{\partial t}
  &+ \nabla \cdot \Big[
      \left( E + P^{*} \right) \boldsymbol{v}
      - \boldsymbol{B} \left( \boldsymbol{B} \cdot \boldsymbol{v} \right)
  \nonumber \\
  &\qquad\quad
      + \boldsymbol{\mathcal{E}}_{\mathrm{ni}} \times \boldsymbol{B}
    \Big]
  = -\rho \boldsymbol{v} \cdot \nabla \Phi - \mathcal{L}.
  \label{eq:energy}
\end{align}
Here $\rho$, $\boldsymbol{v}$, and $\boldsymbol{B}$ are the gas density,
velocity, and magnetic field, with magnetic permeability set to unity.
The magnetic pressure is $P_{\rm mag}=B^2/2$ in this unit convention.
The total pressure and energy density are $P^{*}=P+P_{\rm mag}$ and
$E=\rho v^2/2+P_{\rm mag}+P/(\gamma-1)$, with $P$ the thermal pressure.
Here $\mathbf{I}$ is the identity tensor and $\gamma$ is the ratio
of specific heats.
The stellar potential is $\Phi=-GM_*/r$, with $M_*=1\,M_\odot$,
and $\mathcal{L}$ is the cooling term (Section~\ref{sec:thermo}).
The electric field has ideal and non-ideal contributions:
\begin{equation}
  \begin{split}
  \boldsymbol{\mathcal{E}}
  &= -\boldsymbol{v} \times \boldsymbol{B}
     + \boldsymbol{\mathcal{E}}_{\mathrm{ni}},
  \\
  \boldsymbol{\mathcal{E}}_{\mathrm{ni}}
  &= \eta_{\mathrm{O}} \boldsymbol{J}
     + \eta_{\mathrm{H}}
       \left( \boldsymbol{J} \times \hat{\boldsymbol{b}} \right)
     - \eta_{\mathrm{A}}
       \left( \boldsymbol{J} \times \hat{\boldsymbol{b}} \right)
       \times \hat{\boldsymbol{b}},
  \end{split}
  \label{eq:ohm}
\end{equation}
Here $\boldsymbol{J}=\nabla\times\boldsymbol{B}$ is the current density,
$\hat{\boldsymbol{b}}=\boldsymbol{B}/|\boldsymbol{B}|$, and
$\eta_{\mathrm{O}}$, $\eta_{\mathrm{H}}$, and $\eta_{\mathrm{A}}$ are the
Ohmic, Hall, and ambipolar diffusivities, respectively
(Section~\ref{sec:nonideal}).
The ambipolar term is $\eta_{\mathrm{A}}\boldsymbol{J}_\perp$, with
$\boldsymbol{J}_\perp$ the current perpendicular to $\boldsymbol{B}$.

The energy flux in Equation~\eqref{eq:energy} includes
$\boldsymbol{\mathcal{E}}_{\mathrm{ni}}\times\boldsymbol{B}$.
Ohmic and ambipolar diffusion heat the gas at rates $\eta_{\mathrm{O}}J^2$
and $\eta_{\mathrm{A}}J_\perp^2$, respectively, whereas the Hall term
does no work because $(\boldsymbol{J}\times\hat{\boldsymbol{b}})\cdot\boldsymbol{J}=0$.
Hall drift makes the evolution sensitive to the field polarity relative
to the rotation axis, but ambipolar diffusion dominates over Hall drift
in the FUV-ionized surface layers and outer disk that launch and shape
the wind \citep{Wardle2007,Lesur2014}. We therefore include Hall drift
only in select runs (Section~\ref{sec:Lx_asymmetry}).

Unlike direct integration of
$\partial\boldsymbol{B}/\partial t=-\nabla\times\boldsymbol{\mathcal{E}}$
\citep[e.g.][]{Lesur2014,bai2017,roberts2025,roberts2026}, our
constrained-transport scheme \citep{EvansHawley1988} updates the edge-centered
vector potential via $\partial\boldsymbol{A}/\partial t=-\boldsymbol{\mathcal{E}}$.
The discrete curl $\boldsymbol{B}=\nabla\times\boldsymbol{A}$ gives the
face-centered field and preserves $\nabla\cdot\boldsymbol{B}=0$ to machine
precision without divergence cleaning.

\subsection{Column Densities}
\label{sec:columns}
The ionization rates depend on the shielding columns (Section~\ref{sec:ioniz}).
Following \citet{bai2017}, we compute a radial shielding column along each
stellar ray and two polar columns at fixed $r$, weighted by the vertical
displacement $|dz|=r\sin\theta'\,d\theta'$:
\begin{align}
    \Sigma_r(r,\theta,t)
    &= \int_{R_{\mathrm{in}}}^{r}
       \rho_{\mathrm{col}}(r',\theta,t)\,dr',
       \label{eq:sigma_radial}\\
    \Sigma_{\mathrm{above}}(r,\theta,t)
    &= \int_{0}^{\theta}
       \rho_{\mathrm{col}}(r,\theta',t)\,
       r\sin\theta'\,d\theta',
       \label{eq:sigma_above}\\
    \Sigma_{\mathrm{below}}(r,\theta,t)
    &= \int_{\theta}^{\pi}
       \rho_{\mathrm{col}}(r,\theta',t)\,
       r\sin\theta'\,d\theta'.
       \label{eq:sigma_below}
\end{align}
The density floor and Alfv\'en-speed cap add mass to avoid prohibitively
short timesteps (Section~\ref{sec:damp}). We exclude this mass from the
attenuation density $\rho_{\mathrm{col}}$. Passive tracers track the injected
mass, which remains in the MHD state and can affect the dynamics.
This matters especially for $\Sigma_r$: mass injected at small
radii would otherwise shield every point farther out on the same ray.
We recompute the columns at each timestep and
apply an exponentially weighted moving average with a timescale of half
the orbital period at the inner boundary to suppress rapid numerical
fluctuations before using the columns for cooling, the temperature
prescription, and ionization. Appendix~\ref{app:column_tracers} details
how we track the injected mass, exclude it from the shielding columns,
and smooth the columns in time.

\subsection{Thermodynamics}
\label{sec:thermo}

\subsubsection{Gas Cooling}
The gas obeys an ideal equation of state,
\begin{equation}
    P = (1/\bar{m}) \,
\rho k_B T,
\end{equation}
with adiabatic index $\gamma=1.4$ and mean particle mass
$\bar{m}=2.33\,m_{\mathrm H}$ for a mixture of molecular hydrogen and helium.
The squared isothermal sound speed is
\begin{equation}
    c_s^2 \equiv P/\rho.
    \label{eq:cs2}
\end{equation}
The target temperature $T_{\mathrm{eq}}(r,\theta,t)$ blends the cooler disk with a hot corona across the FUV front, defined here as the surface where the radial shielding column reaches the prescribed FUV penetration column, $\Sigma_r=\Sigma_{\mathrm{FUV}}$ (Section~\ref{sec:temperature}). As the shielding column evolves, this front moves, so we update the target each timestep using the smoothed radial column (Section~\ref{sec:columns}). 
The energy equation includes the relaxation term
\begin{equation}
    \mathcal{L}
    =
    \frac{P - P_{\mathrm{eq}}}
    {(\gamma-1)\,t_{\mathrm{cool}}},
    \label{eq:cooling}
\end{equation}
where $P_{\mathrm{eq}}=\rho k_B T_{\mathrm{eq}}/\bar{m}$.
Following \citet{bai2017}, we use the cooling time
\begin{equation}
    t_{\mathrm{cool}}
    =
    \frac{\Omega_K^{-1}(R)}
    {1 + \Sigma_{\mathrm{FUV}} /
    \max(\Sigma_r,\,0.1\,\Sigma_{\mathrm{FUV}})},
\end{equation}
where $\Sigma_{\mathrm{FUV}}$ is the FUV penetration column and the Keplerian
frequency $\Omega_K(R)=\sqrt{GM_*/R^3}$ is evaluated at $\max(R,1\,\mathrm{AU})$.
The ratio $\Sigma_r/\Sigma_{\mathrm{FUV}}$ distinguishes shielded disk gas from the irradiated corona. We prescribe slower thermal relaxation in the disk and faster relaxation in the corona, qualitatively motivated by their different optical depths. Following \citet{bai2017}, the disk timescale is chosen to suppress vertical shear instability, while the shorter coronal timescale helps maintain the prescribed hot atmosphere against expansion cooling and advection. These timescales are prescribed rather than calculated from radiative transfer.

\subsubsection{Gas Temperature}
\label{sec:temperature}
The relaxation target $T_{\text{eq}}$ blends a vertically stratified disk with a hot corona.
For the disk we adopt the observationally motivated Type II profile of \citet{Dartois2003}, with a cold
midplane and a warmer atmospheric plateau. The midplane temperature is
\begin{equation}
  T_{\mathrm{mid}}(R)
  =
  T_{\mathrm{d},0}
  \left( R/R_0 \right)^{q_d},
\end{equation}
with $q_d=-0.5$, corresponding to a midplane aspect ratio
\begin{equation}
  h_d(R) = h_{d,0} \left( R/R_0\right)^{0.25},
\end{equation}
consistent with the temperature slope of the minimum-mass solar nebula.
With $h_{d,0}=0.03$ at $R_0=1$~AU, we obtain $T_{\mathrm{mid}}\simeq16$--$23$~K
over $R=100$--$200$~AU, comparable to the HD~163296 midplane
($17$--$22$~K; \citealt{Rosenfeld2013}). DM~Tau motivates the
vertical temperature contrast: at 100~AU, \citet{Dartois2003} inferred
a midplane temperature of about 13~K and about 32~K in the higher
layer traced by optically thick $^{12}$CO. The vertical profile is
\begin{equation}
  T_{\mathrm{d}}(R, z) = T_{\mathrm{atm}} + \left[T_{\mathrm{mid}}(R) - T_{\mathrm{atm}}\right]
  \cos^{2\delta}\!\left( \tfrac{\pi \min(|z|,\,z_q)}{2 z_q} \right),
\end{equation}
with a plateau $T_{\mathrm{atm}}=2.5T_{\mathrm{mid}}(R)$,
reached at $|z|=z_q=2H_d(R)$. The exponent $\delta=2$ controls the steepness;
$T_{\mathrm{atm}}=T_{\mathrm{mid}}$ recovers a vertically isothermal disk.
At 100~AU, our midplane and plateau temperatures ($\simeq23$ and
$56$~K) lie within the respective ranges inferred from exoALMA
($13$--$32$ and $34$--$67$~K), where midplane temperatures are
extrapolated from the emitting layers \citep{GallowaySprietsma2025exoALMAV}.

The coronal temperature depends on spherical radius:
\begin{equation}
  T_{\mathrm{c}}(r)
  =
  T_{\mathrm{c},0}
  \left( r/R_0 \right)^{q_{\mathrm{c}}},
  \label{eq:t_corona}
\end{equation}
We parameterize its normalization by $h_{c,0}\equiv c_{s,\mathrm{c}}(R_0)/v_K(R_0)$, a dimensionless thermal parameter analogous to the disk aspect ratio, rather than a geometric thickness of the outflowing corona. We adopt $h_{c,0}=0.06$,  giving $T_{\mathrm{c},0}\simeq902$~K at 1~AU, and
$q_{\mathrm{c}}=-0.5$, comparable to the shallow gradients measured in the
disk atmospheres of DM~Tau, HD~163296, and IM~Lup
\citep{Dartois2003,Rosenfeld2013,Law2023}. Unlike the disk profile, which uses
cylindrical $R$, the coronal profile uses $r$ to reflect geometric dilution
of stellar irradiation: $T\propto r^{-1/2}$ in the optically thin blackbody limit.

We join the disk and corona with a smooth weight centered on the FUV
front, where $W_{\mathrm{cor}}=1/2$:
\begin{equation}\label{eq:wcor_dyn}
  W_{\mathrm{cor}}
  =
  0.5
  \left(
    1+
    \tanh\left[
      \ln\!\left(\Sigma_{\mathrm{FUV}}/\Sigma_r\right)
           /\Delta_{\mathrm{tr}}
    \right]
  \right),
\end{equation}
with $\Delta_{\mathrm{tr}}=0.5$. The relaxation target is the weighted
geometric mean,
\begin{equation}\label{eq:temperature}
    T_{\text{eq}}(r, \theta, t) = T_{\mathrm{d}}(R, z) \left[ T_{\mathrm{c}}(r)/T_{\mathrm{d}}(R, z) \right]^{W_{\mathrm{cor}}} ,
\end{equation}
where the time dependence enters through the radial shielding column
$\Sigma_r(r,\theta,t)$ in $W_{\mathrm{cor}}$. Equivalently, the blend is
a linear interpolation of the logarithm,
\begin{equation}
    \ln T_{\text{eq}} = (1-W_{\mathrm{cor}})\ln T_{\mathrm{d}} + W_{\mathrm{cor}}\ln T_{\mathrm{c}} .
\end{equation}
This blend keeps $T_{\text{eq}}>0$ and the vertical gradient $\partial\ln T_{\text{eq}}/\partial z$
smooth for the hydrostatic equilibrium solver (Section~\ref{sec:hse_solver}).

\subsection{Non-Ideal MHD Diffusivities}
\label{sec:nonideal}
At each timestep, we compute the non-ideal MHD diffusivities from the local
ionization state using the multifluid framework of \citet{Wardle2007} as
applied to disks by \citet{Bai2011} and \citet{bai2017}. We obtain the
electron fraction from algebraic ionization--recombination balance
\citep[e.g.][]{Lesur2014}, without evolving a chemical network.

\subsubsection{Ionization Sources}
\label{sec:ioniz}
Radioactive decay supplies a uniform ionization rate
$\zeta_{\mathrm{RD}} = 6 \times 10^{-19}$~s$^{-1}$ \citep{bai2017}.

For a fiducial stellar X-ray luminosity $L_X=10^{30}$~erg~s$^{-1}$, the
ionization rate includes direct and Compton-scattered photons:
\begin{equation}
\begin{split}
  \zeta_{X} =\, &R_{\mathrm{AU}}^{-2.2} \left( \frac{L_X}{10^{30}\,\mathrm{erg\,s}^{-1}} \right)\times \left[ \zeta_1 e^{-(\Sigma_r / 5\Sigma_{Xa})^{\alpha}} \right. \\
  \quad & \left. + \zeta_2 \left( e^{-(\Sigma_{\mathrm{above}}/\Sigma_{Xs})^{\beta}} + e^{-(\Sigma_{\mathrm{below}}/\Sigma_{Xs})^{\beta}} \right) \right],
\end{split}
\end{equation}
Here $R_{\mathrm{AU}}=\max(R,R_{\mathrm{in}})/(1\,\mathrm{AU})$,
$\zeta_1 = 6 \times 10^{-11}$~s$^{-1}$, $\zeta_2 = 10^{-14}$~s$^{-1}$, $\Sigma_{Xa} = 3.6 \times 10^{-3}$~g~cm$^{-2}$, $\Sigma_{Xs} = 1.7$~g~cm$^{-2}$, $\alpha = 0.4$, and $\beta = 0.65$.

Cosmic-ray ionization is attenuated exponentially from both disk surfaces:
\begin{equation}
  \zeta_{\mathrm{CR}} = \zeta_{\mathrm{CR},0} \left[ \exp\left(-\frac{\Sigma_{\mathrm{above}}}{\Sigma_{\mathrm{CR}}}\right) + \exp\left(-\frac{\Sigma_{\mathrm{below}}}{\Sigma_{\mathrm{CR}}}\right) \right],
  \label{eq:zetacr}
\end{equation}
where $\zeta_{\mathrm{CR},0} = 10^{-17}$~s$^{-1}$ is the unattenuated rate \citep{bai2017} and $\Sigma_{\mathrm{CR}} = 96$~g~cm$^{-2}$ is the attenuation column \citep{UmebayashiNakano1981}.

FUV radiation ionizes the disk surface down to a shielding column
$\Sigma_{\mathrm{FUV}}$ \citep{PerezBecker2011}.
Following \citet{bai2017}, we prescribe an FUV electron fraction
\begin{equation}
    x_{e,\mathrm{FUV}} = 2.0\times10^{-5}\exp\!\left[-\left(\frac{\Sigma_r(r,\theta)}{\Sigma_{\mathrm{FUV}}}\right)^{4}\right],
    \label{eq:xefuv}
\end{equation}
and multiply it by a prescribed grain-charging factor
\begin{equation}
    g \equiv \exp\!\left[\frac{0.3\,\Sigma_{\mathrm{FUV}}}{\Sigma_r(r,\theta) + 0.03\,\Sigma_{\mathrm{FUV}}}\right],
    \label{eq:gfuv}
\end{equation}
to approximate ideal MHD in the irradiated wind, motivated by the strong
surface coupling found in detailed chemical models \citep[e.g.][]{Walsh2012}.

\subsubsection{Electron Fraction and Transport Coefficients}
\label{sec:transport}
Balancing non-FUV ionization with dissociative recombination
\citep{Gammie1996,Fromang2002} and adding the FUV contribution gives the
electron fraction $x_e=n_e/n_n$:
\begin{equation}
  x_e = \sqrt{\frac{\zeta_{\mathrm{tot}}}{\alpha_{\mathrm{dr}}\, n_n}} + x_{e,\mathrm{FUV}}\, g,
  \label{eq:xe}
\end{equation}
Here $\zeta_{\mathrm{tot}}=\zeta_{\mathrm{RD}}+\zeta_X+\zeta_{\mathrm{CR}}$
and $\alpha_{\mathrm{dr}}=3\times10^{-6}\,T^{-1/2}$~cm$^3$~s$^{-1}$ is
the molecular-ion recombination coefficient \citep{Gammie1996,Fromang2002}.
We use $n_n=\rho/\bar{m}$ for the neutral number density\footnote{The
neutral mass density is $\rho-\rho_i$. Using $\rho$ in the number density
and in Equation~\eqref{eq:etaA} neglects an ion mass fraction
$\rho_i/\rho\simeq 13x_e\lesssim10^{-3}$ where non-ideal effects matter.}.
We do not explicitly model metal ions, grain-surface reactions, or
time-dependent chemistry.

For electrons and a single species of molecular ions ($n_i=n_e$), the
diffusivities in Gaussian cgs units are \citep{Wardle2007,Lesur2014}
\begin{align}
  \eta_{\mathrm{O}}
  &= \frac{c^{2}\, m_e\, n_n}{4\pi\, e^{2}\, n_e}\, \langle\sigma v\rangle_e
   = \frac{c^2 m_e}{4\pi e^2}\, x_e^{-1}\, \langle\sigma v\rangle_e,
  \label{eq:etaO} \\
  \eta_{\mathrm{H}}
  &= \frac{c\, B}{4\pi\, e\, n_e}
   = \frac{c\, B}{4\pi\, e\, n_n}\, x_e^{-1},
  \label{eq:etaH} \\
  \eta_{\mathrm{A}}
  &= \frac{B^{2}}{4\pi\, \gamma_{\mathrm{AD}}\, \rho_i\, \rho},
  \label{eq:etaA}
\end{align}
The electron--neutral and ion--neutral momentum-transfer collision rate coefficients are
$\langle\sigma v\rangle_e=8.28\times10^{-9}(T/100\,\mathrm{K})^{0.5}$ and
$\langle\sigma v\rangle_i=2.0\times10^{-9}$~cm$^3$~s$^{-1}$, respectively.
We use a fixed representative molecular ion mass
$m_i=30\,m_{\mathrm H}$, close to that of HCO$^+$, a common molecular ion
in CO-rich disk gas \citep{gressel2015,GallowaySprietsma2023}.
This gives $\rho_i=x_e\rho\,m_i/\bar{m}$ and
$\gamma_{\mathrm{AD}}=\langle\sigma v\rangle_i/(\bar{m}+m_i)
\simeq3.7\times10^{13}$~cm$^3$~g$^{-1}$~s$^{-1}$
(cf.\ $3.5\times10^{13}$ in \citealt{Draine1983}).
The Ohmic and ambipolar Elsässer numbers are
\begin{align}
  \Lambda & \equiv \frac{v_A^2}{\eta_{\mathrm{O}} \Omega_K},\\
  \mathrm{Am}&  \equiv \frac{v_A^2}{\eta_{\mathrm{A}} \Omega_K} = \frac{\gamma_{\mathrm{AD}}\,\rho_i}{\Omega_K},
  \label{eq:Am}
\end{align}
where $v_A$ is the Alfv\'en speed ($B/\sqrt{4\pi\rho}$ in Gaussian cgs
units). Values $\lesssim1$ indicate strong diffusion of the corresponding
type; values $\gg1$ indicate weak diffusion.

\subsection{Initial State}
\label{sec:ic}

We compute the initial hydrostatic equilibrium (HSE) numerically
to obtain density and rotation profiles consistent with our stratified
temperature prescription (Section~\ref{sec:hse_solver}).

\subsubsection{Density and Temperature Constraints}
Before the shielding columns are available, we initialize the HSE solver
with a temperature profile that blends the disk and corona according to
height. The initial blending weight is $W_{\rm seed}=0.5$ at
$|z|=5.5H_d(R)$, where $H_d(R)=h_d(R)R$.
This starting height is based on the fiducial model of \citet{bai2017} at
$R=2$~AU.

An exponentially tapered gas surface density sets the midplane density
\citep{bai2017}:
\begin{equation}
  \Sigma(R)
  =
  \Sigma_0
  \left( R/R_0 \right)^{-s}
  \exp\!\left(-R/R_c\right),
  \label{eq:sigma}
\end{equation}
with $s=1$, $\Sigma_0=500~\mathrm{g\,cm^{-2}}$, $R_0=1$ AU, and
$R_c=150$ AU.  The corresponding midplane density is
\begin{equation}
  \rho_{\mathrm{mid}}(R)
  =
  \frac{\Sigma(R)}{\sqrt{2\pi}\,H_d(R)} .
\end{equation}

\subsubsection{Hydrostatic Equilibrium Solver}
\label{sec:hse_solver}
We solve for hydrostatic equilibrium (HSE) on the computational grid,
assuming axisymmetry, inviscid flow, zero poloidal velocity, and no magnetic
field. In terms of $L=\ln P$, polar and radial force balance give
\begin{align}
    \frac{\partial L}{\partial \theta} & = \frac{v_\phi^2 \cot \theta}{c_s^2} ,
    \label{eq:hse_polar}\\
    \frac{v_\phi^2}{r} & = \frac{G M_*}{r^2} + c_s^2 \frac{\partial L}{\partial r} .
    \label{eq:hse_radial}
\end{align}
We fix $L(r,\pi/2)=\ln[\rho_{\mathrm{mid}}(r)c_s^2(r,\pi/2)]$ at the midplane.
At fixed temperature, $L$ is the only unknown: $v_\phi$ follows from
Equation~\eqref{eq:hse_radial} once $\partial L/\partial r$ is known.

The initial guess combines the prescribed temperature with
$\rho_{\rm seed}(r)=\rho_S(r/R_0)^{-2.25}\exp(-r/R_c)$ to set $L$, where
$\rho_S=\Sigma_0/[\sqrt{2\pi}\,H_d(R_0=1 \text{AU})]$. We use the approximate\footnote{Within $0.125$~rad ($\approx7^\circ$) of either
pole, we continue the cone-edge value as solid-body rotation (cf. 
\citealt{roberts2025}).
We smoothly keep the expression for $v_\phi^2$ nonnegative as a safeguard
during the HSE iteration scheme (see Appendix~\ref{app:hse_solver}). We verified
that the unmodified force-balance expression is positive in the converged
initial state outside the numerical damping zones.
} rotation profile
\begin{equation}
v_\phi \simeq
\left[
\frac{GM_*}{R}
\left\{1+q_T\left(\frac{R}{r}-1\right)\right\}
-\left(\frac{9}{4}+q_T\right)c_s^2
\right]^{1/2},
\label{eq:hse_rotation_guess}
\end{equation}
where $c_s^2=k_{\rm B}T/\bar{m}$ and $q_T=-(\partial\ln T/\partial\ln R)_z$.

At fixed $c_s^2(r,\theta)$, we solve the equilibrium equations
on successive polar rows by undamped Newton iteration, starting at the
midplane and proceeding toward each pole.
We update the shielding columns and temperature after each march, then
repeat until the maximum relative residual in $c_s^2$ falls below $10^{-5}$
(Appendix~\ref{app:hse_solver}).
The converged density and rotation initialize both the simulation
and the boundary and damping backgrounds, which subsequently evolve through
an exponential moving average before being frozen (Section~\ref{sec:bc}).

\subsubsection{Magnetic Field}
\label{sec:ic_mag}

We initialize the poloidal field from a purely azimuthal vector potential
\citep{bai2017}. Its normalization sets the initial midplane
gas-to-magnetic pressure ratio, $\beta_0\equiv P_{\rm gas}/P_{\rm mag}$,
at $R_{\mathrm{ref}}=1$~AU:
\begin{equation}
    A_\phi(R, z) = A_0 R^{p_A} \left[ 1 + \left( m_{\mathrm{bend}} \tan\theta \right)^{-2} \right]^{-0.625},
\end{equation}
where $p_A = -0.375$ yields an initial radial field scaling of $B \propto R^{-1.375}$, and $m_{\mathrm{bend}}$ controls the initial field-line bending. We set $m_{\mathrm{bend}}=1.0$.

\section{Numerical Methods}\label{sec:numerical_methods}

All simulations are performed with the GPU-accelerated
MHD code \textsc{Idefix} \citep{Lesur2023idefix}.  
The fiducial runs use the HLLD Riemann solver \citep{MiyoshiKusano2005}
for the ideal MHD fluxes. The Hall runs and the
HLL-solver control use HLL (Table~\ref{tab:runs}).
Primitive variables are reconstructed at cell
interfaces using the piecewise-linear method (PLM) with a
monotonized-central (MC) slope limiter, yielding second-order
spatial accuracy \citep[see also][]{Lesur2014}.  Time integration
employs a two-stage, second-order Runge--Kutta (RK2) scheme with a
CFL number of $0.9$.
Ohmic resistivity and ambipolar diffusion are integrated separately
using the second-order
Runge--Kutta--Legendre (RKL2) super-time-stepping (STS) scheme of
\citet{Meyer2014}.  

The simulation domain spans $r \in [1,\, 300]$~AU in the radial
direction and $\theta \in [0,\, \pi]$ in the polar direction, covering
both disk hemispheres.
The radial grid uses $N_r = 1188$ logarithmically spaced cells
($\Delta r/r  \approx 4.8\times10^{-3}$), so that
the number of cells per disk scale height,
$h_{d,0} (R/R_0)^{1/4} / (\Delta r/r)$,
grows from $\approx 6$ at $R = 1$~AU to $\approx 26$ at $R = 300$~AU. The polar direction uses $N_{\theta} = 660$
uniformly spaced cells ($\Delta\theta = \pi/N_\theta \approx 4.8 \times
10^{-3}$~rad), which gives the same number of
cells per $H_{\mathrm{d}}$ at the midplane to within one per cent.
We ran the simulations on NVIDIA A100, H200, or GH200 hardware,
typically using two GPUs per run.

\subsection{Boundary Conditions}
\label{sec:bc}

The inner boundary and damping zones share background density and
rotation fields initialized from the HSE solution. To let these fields
adjust during the initial MHD relaxation, we update them over the first
80 inner orbits using an exponential moving average (EMA)
\citep[cf.][]{SchmidtBrueckner2025},
\begin{equation}
    X_{\mathrm{bg}}(t+\Delta t) = (1-\alpha)\,X_{\mathrm{bg}}(t) + \alpha\,X(t),
    \label{eq:ema}
\end{equation}
where $X$ is the instantaneous density $\rho$ or azimuthal velocity $v_\phi$,
$\alpha=1-\exp(-\Delta t/\tau_{\mathrm{bg}})$, and
$\tau_{\mathrm{bg}}=10$ inner orbits. After 80 inner orbits, we freeze both
background fields at their relaxed values.

At the inner radial boundary, the ghost cells use the background density
$\rho_{\mathrm{bg}}$, subject to the Alfv\'en-speed cap, and the background
azimuthal velocity $v_{\phi,\mathrm{bg}}$. The ghost-cell pressure is
$P=\rho c_s^2$, where $\rho$ is the resulting ghost-cell density and
$c_s^2$ is evaluated from the same evolving temperature prescription
$T_{\mathrm{eq}}(\Sigma_r)$ used for cooling (Section~\ref{sec:thermo}).
The column densities entering that evaluation are taken from the first active
cell.

The ghost-cell radial velocity obeys a diode condition
($v_r = \min(v_{r,\mathrm{active}}, 0)$), which allows inward accretion
through the inner boundary.
The meridional velocity is set to zero ($v_\theta = 0$).

We extrapolate the magnetic field components as $B_r \propto r^{-2}$ and
$B_\phi \propto r^{-1}$ and copy $B_\theta$ from the first active cell.
We set the azimuthal electric field to zero at the inner boundary
($E_\phi = 0$) for numerical stability.

At the outer boundary, we extrapolate density and radial magnetic field
as $r^{-2}$. The azimuthal velocity, sound speed, and azimuthal magnetic
field scale as $r^{-0.5}$, $r^{-0.25}$, and $r^{-1}$, respectively. We copy
$B_\theta$ and $v_\theta$ from the last active cell. The radial velocity
obeys an outflow-only condition ($v_r = \max(v_{r,\mathrm{active}}, 0)$).

At both polar axes ($\theta=0,\pi$), we use the axis-regularisation boundary conditions implemented in \textsc{Idefix}, as in \citet{roberts2026}, which provide a smooth continuation of the fields across the axis.

\subsection{Numerical Caps and Damping Zones}
\label{sec:damp}

We damp boundary perturbations at $r<r_{\mathrm{damp}}=1.5\,R_{\mathrm{in}}$
and within $\theta_{\mathrm{sp}}=12^\circ$ of either pole ($|z/R|>4.7$).
Both zones relax $(\rho,v_\theta,v_\phi)$ toward
$(\rho_{\mathrm{bg}},0,v_{\phi,\mathrm{bg}})$; only the inner radial zone
also damps $v_r$ toward zero, allowing polar outflow elsewhere.
We update the momentum using the damped density and velocities
and adjust the total energy by the corresponding change in kinetic
energy, preserving the internal energy during this step.\footnote{Otherwise,
removing kinetic energy while holding the total energy fixed would
spuriously heat the gas.} 
For each damped variable $X$, the relaxation obeys
$\left.\partial_t X\right|_{\mathrm{damp}}=-\lambda(X-X_{\mathrm{bg}})$,
where $\lambda$ is the inverse relaxation timescale.
The rates add where the zones overlap:
\begin{align}
    \lambda_{\mathrm{in}} & = 10\,\Omega_K(R_{\mathrm{in}})\,
    \cos^2\!\left[\frac{\pi}{2}\,
    \frac{r-R_{\mathrm{in}}}{r_{\mathrm{damp}}-R_{\mathrm{in}}}\right],\\
    \lambda_{\mathrm{p}} & = 10\,\Omega_K(r)\,
    \sin^2\!\left[\frac{\pi}{2}\left(1-\frac{\theta_{\mathrm{p}}}{\theta_{\mathrm{sp}}}\right)\right],
\end{align}
where $\theta_{\mathrm{p}}$ is the angle from the nearest pole. The inner zone
reduces wave reflection at the boundary. With the same radial
taper, we blend the cooling time toward $0.1\,\Omega_K^{-1}$ and add an Ohmic
diffusivity that peaks at $0.05\,\Omega_KH_{\mathrm d}^2$ at the inner edge.
The polar damping zones, extending $12^\circ$ from either axis,
limit the spread of boundary perturbations along the axes and into the wind.

The damping targets use the same evolving, then frozen backgrounds
defined in Section~\ref{sec:bc}; the thermal relaxation target continues to
follow Equation~\eqref{eq:temperature}.

To avoid short timesteps in the corona, we impose a density floor
$\rho_{\mathrm{floor}}=10^{-9}\rho_S(r/{\rm AU})^{-2.25}$
\citep[as in][]{roberts2026}, with $\rho_S$ defined in Section~\ref{sec:ic},
and cap the Alfv\'en speed at $v_K(R_{\mathrm{in}})$
\citep[as in][]{Bethune2017}. Both add mass as needed at fixed temperature.
We advect the tagged mass with the flow but exclude it from the shielding
columns (Section~\ref{sec:columns} and Appendix \ref{app:column_tracers}).
To limit the diffusive timestep constraint in the low-density corona, we
apply
$\eta\mapsto\eta_{\mathrm{max}}\tanh(\eta/\eta_{\mathrm{max}})$, with
$\eta_{\mathrm{max}}=4\,\Omega_KH_{\mathrm d}^2$ \citep{Bethune2017}.

\begin{table*}
    \centering
    \caption{List of all conducted simulations}
    \label{tab:runs}
    \small
    \setlength{\tabcolsep}{5pt}
    \begin{tabular}{lcccccl}
    \hline
    Run & $\beta_0$ & Hall drift & $L_X/(10^{30}\,{\rm erg\,s^{-1}})$ & $h_{c,0}$ & $\Sigma_{\rm FUV}/({\rm g\,cm^{-2}})$ & Modification \\
    \hline
    B5e4 & 50,000 & off & 1 & 0.060 & 0.03 & Fiducial \\
    B1e4 & 10,000 & off & 1 & 0.060 & 0.03 & Fiducial \\
    B5e3 & 5000 & off & 1 & 0.060 & 0.03 & Fiducial \\
    B2.5e3 & 2500 & off & 1 & 0.060 & 0.03 & Fiducial \\
    B1.25e3 & 1250 & off & 1 & 0.060 & 0.03 & Fiducial \\
    \hline
    B5e3-X & 5000 & off & 10 & 0.060 & 0.03 & Enhanced X-rays \\
    B2.5e3-X & 2500 & off & 10 & 0.060 & 0.03 & Enhanced X-rays \\
    B5e3-H+ & 5000 & $+$ & 1 & 0.060 & 0.03 & Aligned Hall drift \\
    B2.5e3-H+ & 2500 & $+$ & 1 & 0.060 & 0.03 & Aligned Hall drift \\
    B2.5e3-H$-$ & 2500 & $-$ & 1 & 0.060 & 0.03 & Anti-aligned Hall drift \\
    B2.5e3-hot & 2500 & off & 1 & 0.090 & 0.03 & Hotter corona \\
    B1.25e3-cool & 1250 & off & 1 & 0.052 & 0.03 & Cooler corona \\
    B2.5e3-FUV2 & 2500 & off & 1 & 0.060 & 0.06 & Deeper FUV penetration \\
    B2.5e3-FUV4 & 2500 & off & 1 & 0.060 & 0.12 & Deeper FUV penetration \\
    \hline
    B5e4-RH+ & 50,000 & $+$ & 1 & 0.060 & 0.03 & Late restart \\
    B5e4-RH$-$ & 50,000 & $-$ & 1 & 0.060 & 0.03 & Late restart \\
    B5e4-RX & 50,000 & off & 10 & 0.060 & 0.03 & Late restart \\
    B5e4-HLL & 50,000 & off & 1 & 0.060 & 0.03 & HLL-solver control \\
    \hline
    \end{tabular}
    \par\smallskip
    \parbox{\textwidth}{\footnotesize All runs share the domain, grid,
    and fiducial parameters described in Sections~\ref{sec:model} and
    \ref{sec:numerical_methods}, except for the changes listed here.
    Hall $+$ and $-$ denote fields aligned and anti-aligned with the rotation
    axis, respectively. Hall runs and the HLL control use the HLL solver, while the
    other runs use the HLLD solver. The ``R'' branches restart B5e4 at 13,000 inner
    orbits. Hall drift begins ramping up at 477 inner orbits in B5e3-H+, B2.5e3-H+, and B2.5e3-H$-$.
    The parameter $h_{c,0}$ sets the coronal temperature normalization
    $T_{\mathrm{c},0}\propto h_{c,0}^2$ (Section~\ref{sec:temperature}). The
    ``hot'' and ``cool'' models multiply $T_{\mathrm{c},0}$ by 2.25 and
    approximately 0.75, respectively.
     } %
\end{table*}

\begin{figure*}
    \centering
    \includegraphics[width=\textwidth]{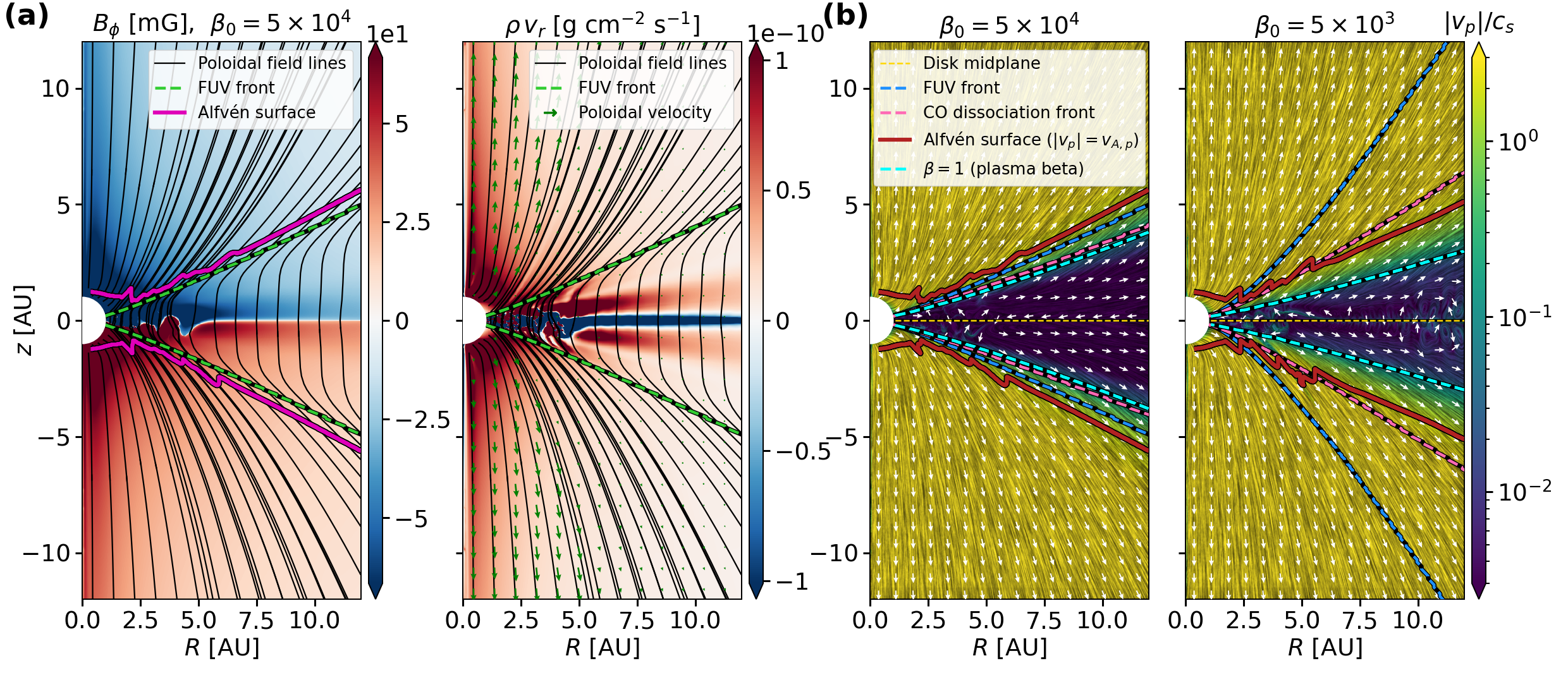}
    \caption{Meridional field and flow structure at 1000 inner orbits.
    \textbf{(a)} Toroidal field $B_\phi$ in mG (left) and radial mass
    flux density $\rho v_r$ in $\mathrm{g\,cm^{-2}\,s^{-1}}$
    (right) for B5e4, with poloidal field lines in black.
    Green dashed curves mark the FUV front, the solid magenta
    curve the Alfv\'en surface (left), and green arrows the poloidal
    velocity (right).
    Color limits are the 95th percentiles of $|B_\phi|$ and $|\rho v_r|$
    within the plotted window. \textbf{(b)} Line-integral-convolution maps
    of poloidal flow for B5e4 (left) and B5e3
    (right), colored by the dimensionless ratio $|v_p|/c_s$ on a logarithmic scale, with white
    arrows indicating direction. Dashed curves mark the FUV and CO
    dissociation fronts and $\beta=1$, while solid curves mark the
    Alfv\'en surface.}
    \label{fig:poloidal_b_lic}
\end{figure*}

\section{Initial evolution of the inner domain}\label{sec:inner_evolution}

We examine the early evolution of the inner disk ($R\lesssim20$~AU) around
1000 inner orbits, focusing on the MHD wind in the fiducial runs across
the range of field strengths. Table~\ref{tab:runs} summarizes all
simulations and defines the run names used below.

\subsection{Basic Picture of an MHD Wind}
\label{sec:wind}
Cold, steady, axisymmetric, ideal-MHD disk-wind theory \citep{blandfordpayne1982,spruit1996,pudritzray2019} predicts the terminal poloidal speed of gas flowing along a magnetic field line rooted at radius $R_0$ in an approximately Keplerian disk:
    $v_{p,\infty}^2 = \left(2\lambda-3\right)\Omega_K^2(R_0)R_0^2$,
where $\Omega_K(R_0)$ is the footpoint angular velocity and
$\lambda=(R_A/R_0)^2$ is the wind lever arm.

The qualitative picture is as follows. Deep in the disk midplane, thermal pressure dominates over the magnetic field, i.e.\ the plasma parameter
$\beta\equiv8\pi P/B^2\gg1$.
Away from the midplane, $\beta$ decreases until it reaches $\beta\sim1$, beyond which magnetic forces increasingly dominate the gas dynamics. The relevant measure of this dominance for the poloidal flow is the poloidal Alfv\'en Mach number,
$M_A\equiv v_p/v_{A,p}$, 
with the poloidal Alfv\'en speed
$v_{A,p}\equiv B_p/\sqrt{4\pi\rho}$,
and the poloidal gas velocity $v_p$.
The Alfv\'en radius $R_A$ is the cylindrical radius where $M_A$ first
reaches unity along the field line.
Because the field is frozen into the gas in ideal MHD, a parcel launched from the disk surface stays tied to a single, outward-inclined field line and is forced to slide along it as if threaded on a rigid, rotating wire. If the field line is inclined by more than $30^\circ$ from the rotation axis at the disk surface, the effective potential in the corotating frame decreases outward along the line, allowing magnetocentrifugal acceleration \citep{blandfordpayne1982}.

As the parcel moves to larger $R$, its own inertia keeps its specific angular momentum $Rv_\varphi$ from growing as fast as rigid corotation ($\propto R^2$) would require, so it falls behind the field line's rotation. On comparable length scales, magnetic tension and poloidal flow inertia scale as $B_p^2/(4\pi L)$ and $\rho v_p^2/L$, respectively, where $L$ is a characteristic length scale. Their ratio is therefore $B_p^2/(4\pi\rho v_p^2)=M_A^{-2}$: as the flow approaches the Alfv\'en point, the field's ability to enforce approximate corotation weakens. This lag winds the field into a trailing spiral. Magnetic tension pulls back on the disk gas near the footpoint and pushes the lagging gas forward farther up the field line, transferring angular momentum from the disk to the wind. As the disk gas loses angular momentum, it drifts inward. This torque can drive accretion even in a laminar disk.

\begin{figure*}
    \centering
    \includegraphics[width=0.75\textwidth]{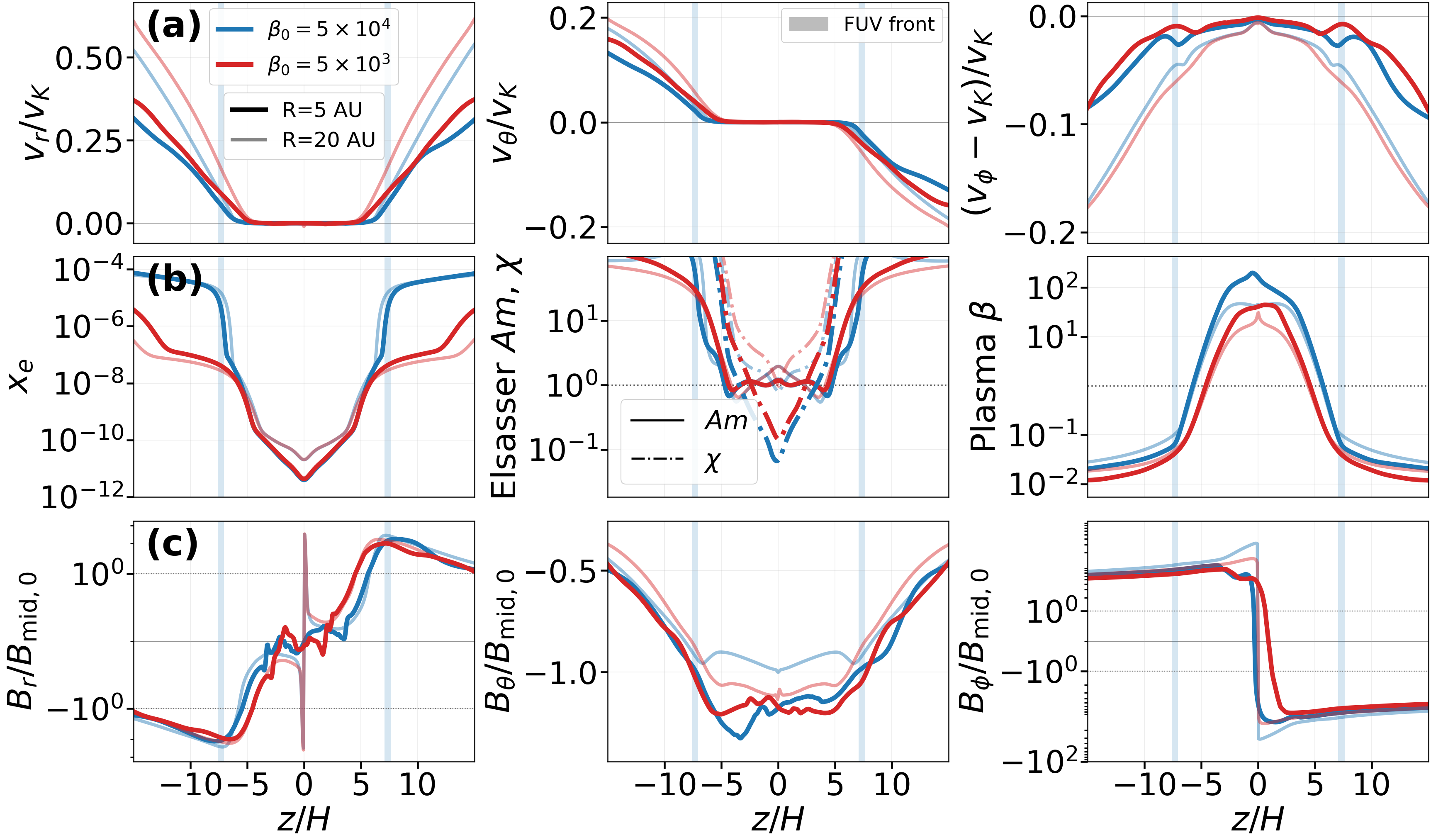}
    \caption{Vertical profiles for the runs B5e4 and B5e3 at $R=5$ and $20$~AU. Thicker, darker curves show $R=5$~AU and thinner, lighter curves show $R=20$~AU. (a): radial and polar velocity components and the fractional deviation of the azimuthal velocity from Keplerian. (b): ionization fraction (left), the ambipolar and Hall Els\"asser numbers $\mathrm{Am}$ (solid) and $\chi$ (dash-dot) (middle), and the plasma $\beta$ (right); the dotted horizontal lines mark $\mathrm{Am}=1$ and $\beta=1$. (c): poloidal and toroidal field components, normalized to the initial midplane field strength $B_{\rm mid,0}$. The shaded bands span the FUV front heights at the two radii. The B5e3 FUV front lies outside the plotted range. All curves are time-averaged over orbits 1000--2000.}
    \label{fig:z_profiles}
\end{figure*}

\subsection{Results: Magnetic Field and flow structures in the inner domain}\label{sec:initial_flow}

Figure~\ref{fig:poloidal_b_lic}a shows an outward wind above and below
the disk in run B5e4 around 1000 inner orbits.
The poloidal field bends outward on both sides of the disk, and a thin
midplane accretion layer coincides with the reversal of $B_\phi$.
As in the fiducial model of \citet{bai2017}, the associated
Maxwell-stress gradient drives accretion,
$\rho v_R\propto B_z\,\partial_z B_\phi$ (their Equation~25).
Run B5e4 also shows mild magnetic fluctuations
at small radii, similar to those in the fiducial $\beta_0=10^5$ run
of \citet[][their Figure~1]{bai2017}. This similarity holds despite the
different initial $\beta_0$ values and thermal structures: their disk
is vertically isothermal, whereas ours is stratified
(Section~\ref{sec:temperature}).

We measure radial accretion within $|z|\leq5H_{\rm d}$, which encloses the
accretion layers in all runs, and wind outflow at greater heights:
\begin{equation}
\dot{M}_{\rm acc}(R)=-2\pi R
\int_{-5H_{\rm d}(R)}^{+5H_{\rm d}(R)}\rho \, v_R\,dz,
\label{eq:mdotacc}
\end{equation}
and
\begin{equation}
\dot{M}_{\rm out}(r)=2\pi r^2
\int_{\mathcal W(r)}\rho\max(v_r,0)\sin\theta\,d\theta,
\label{eq:mdotout}
\end{equation}
where $\rho$ excludes numerically injected gas
(Appendix~\ref{app:column_tracers}). The angular region
$\mathcal W(r)$ includes both hemispheres outside the disk aperture
$|z|\leq5H_{\rm d}(R)$ and excludes the polar sponge cones
(Section~\ref{sec:damp}). At $R=20$~AU for accretion and
$r=20$~AU for outflow, time averages over 500--1500 inner orbits give
\textbf{$\dot M_{\rm acc}\simeq(2.23,11.6,25.1,49.0,104)\times10^{-8}\,
M_\odot\,\mathrm{yr}^{-1}$} and
\textbf{$\dot M_{\rm out}\simeq(4.04,15.8,31.2,62.5,129)\times10^{-8}\,
M_\odot\,\mathrm{yr}^{-1}$} for
B5e4, B1e4, B5e3, B2.5e3, and B1.25e3,
respectively. The accretion rates in B5e4 and B1e4 are
comparable to the $\sim2\times10^{-8}$ and
$\sim2\times10^{-7}\,M_\odot\,\mathrm{yr}^{-1}$ rates in the Hall-free
$\beta_0=10^5$ and $10^4$ models of \citet{bai2017}, respectively.
Their weaker-field model uses the FUV front as the vertical integration
boundary (their Figure~4), whereas their stronger-field model uses
$|z|\leq5H_{\rm d}$, as we do (their Figure~17). The rates may also sample
different radial regions.

In B5e3, the more heavily loaded wind lifts
more gas to large heights, raising both the FUV and CO dissociation
fronts relative to B5e4
(Figure~\ref{fig:poloidal_b_lic}b). This shifts the carbon abundance
layers and alters the synthetic channel maps
(Sections~\ref{sec:carbon} and \ref{sec:channel}).

The time-averaged profiles of B5e4 and B5e3 at $R=5$ and $20$~AU
(Figure~\ref{fig:z_profiles}a) show that $v_p$ stays below about 2\% of
the midplane $v_K$ for $|z|/H_{\rm d}\lesssim5$, then rises sharply,
reaching 55--65\% at 20~AU. The decline in azimuthal speed with height
is already present in the initial gravity and pressure balance
(Figure~\ref{fig:hse_check}c). At $5H_{\rm d}$ and 5~AU, both the initial
and evolved profiles give $v_\phi/v_K\simeq0.99$. At $15H_{\rm d}$, both
runs give $\simeq0.91$ at 5~AU and $0.82$--$0.83$ at 20~AU, below the
respective equilibrium estimates of $0.95$ and $0.92$ from
Equation~(9) of \citet{bai2017}.

At both radii, $\mathrm{Am}$ is of order unity in the disk interior
and rises above unity at $|z|/H_{\rm d}\approx4$--5
(Figure~\ref{fig:z_profiles}b). At 5~AU, $\beta$ drops below unity at
$|z|/H_{\rm d}\approx5.7$ and $4.5$ in B5e4 and B5e3,
respectively; $v_p$ exceeds 1\% of $v_K$ just above these
heights, at about $6H_{\rm d}$ and $5H_{\rm d}$. The wind thus emerges
where the gas is both magnetically coupled and magnetically dominated.

Ohmic diffusion exceeds ambipolar diffusion at the midplane only
inside $R\approx3.7$ and $2.6$~AU in B5e4 and B5e3,
respectively, where $\Lambda<1$. The midplane Hall Els\"asser
number $\chi$ (a diagnostic in these Hall-free runs) is the smallest
of the Els\"asser numbers for the three non-ideal terms out to
at least 60~AU in B5e4, where the midplane field is weak
($\beta\approx2\times10^4$), and to about 25~AU in B5e3.

Both $B_r$ and $B_\phi$ reverse across the midplane, whereas
$B_\theta$ retains its sign, consistent with a predominantly vertical
poloidal field near the disk (Figure~\ref{fig:z_profiles}c).
Differential rotation winds the poloidal field, making $B_\phi$ the
largest component away from its reversal. It is the steep gradient of
$B_\phi$ across that reversal, rather than its amplitude alone, that
concentrates the wind torque and the resulting accretion near the midplane.

The plasma-$\beta$ curves are closer than their tenfold initial
contrast because the evolved toroidal field dominates the magnetic
pressure ($90$--$99\%$ near the midplane) and grows more strongly
relative to the initial field in B5e4. Magnetic pressure is calculated before averaging, so field reversals can reduce the mean field components while retaining substantial magnetic pressure.

\section{Synthetic Observations}\label{sec:synthetic_observations}

To connect our simulated MHD winds to observable signatures, we post-process the gas density, velocity, and temperature with the \texttt{RADMC-3D} radiative transfer code \citep{Dullemond2012}. We consider complementary tracers of the molecular wind base and the more exposed upper atmosphere: $^{12}$CO and neutral atomic carbon (C\,{\sc i}), respectively. CO can survive in the shielded outflow near the wind base, whereas [C\,{\sc i}] emission probes the intermediate layer between CO-rich and ionized carbon gas. Together, these lines reveal how the wind signature depends on the chemical layer being observed.
We model the $^{12}$CO $J=2$--1 transition at $230.538$~GHz ($1300\,\mu\mathrm{m}$) and the [C\,{\sc i}]~1--0 ($^3P_1$--$^3P_0$) fine-structure line at $492.161$~GHz ($609\,\mu\mathrm{m}$). Using the abundance prescription below, we calculate channel maps, moment maps, and line profiles.
We set the CO and C\,{\sc i} abundances to zero inside the polar and radial damping zones, while retaining these regions' contributions to the shielding columns.

\subsection{Carbon abundance model}\label{sec:carbon}

We adopt a baseline gas-phase carbon abundance $X_{\mathrm{C}}=10^{-4}$ relative to hydrogen \citep{Bruderer2012,Miotello2016}, partitioned among C\,{\sc ii}, C\,{\sc i}, and CO through a parameterized shielding and depletion model.

The prescription follows the layered structure of photon-dominated regions: attenuation and self-shielding suppress carbon ionization and CO photodissociation with increasing column, producing a transition from C\,{\sc ii} through C\,{\sc i} to CO \marius{\citep{Tielens1985,Jonkheid2004}}. We associate the outer boundary of the neutral-carbon layer with the characteristic FUV penetration column, $\Sigma_{\rm FUV}$ \citep{bai2017}.

As a qualitative guide to the layer thickness, the cloud model of \citet{Wolfire2010} places neutral carbon in a CO-poor molecular envelope between the exposed C$^+$ layer and the shielded CO-rich interior. The H/H$_2$ transition and onset of optically thick CO emission occur at visual extinctions of $A_V=0.34$ and $1.0$~mag, respectively, suggesting a factor-of-few separation in shielding column.

We therefore identify $\Sigma_{\rm CII}=\Sigma_{\rm FUV}$ and prescribe the CO survival boundary as
\begin{equation}\label{eq:rat_fuv_diss}
    \Sigma_{\rm CO}=f_{\rm CO}\,\Sigma_{\rm CII}.
\end{equation}
Our fiducial choice $f_{\rm CO}=3$ assigns neutral carbon to $\Sigma_{\rm FUV}<\Sigma_r<3\Sigma_{\rm FUV}$, ionized carbon to smaller radial shielding columns, and CO to larger columns. The parameter $f_{\rm CO}$ thus controls the thickness of the effective C\,{\sc i} layer.

Unlike \citet{Hu2025}, who couple a 33-species nonequilibrium chemical network and high-energy photon transport to the dynamics, we prescribe carbon abundances in post-processing. This inexpensive, controlled parameterization allows shielding thresholds and depletion factors to be varied at fixed flow structure, separating kinematic signatures from abundance-dependent visibility. It does not capture chemical history or self-consistent thermochemical feedback.

Furthermore, we reduce the CO abundance by a factor $10^{-1}$ at $21\leq T\leq40$\,K to represent chemical conversion into CO$_2$ and organic ices \citep{Schwarz2018,Krijt2020,Sturm2023}, and by $10^{-4}$ below 21\,K to represent freeze-out and sequestration onto settling grains \citep{Krijt2020,Powell2022}. We set the CO abundance to zero above 2000\,K to approximate thermal dissociation.

Outside the inner damping zone ($r>1.5$~AU) and the polar axis, gas hotter than 2000\,K overlaps the CO-bearing layer persistently only in the two strongest-field runs, in the heated bands (Section \ref{sec:wind_thermal_effects}) at $R\approx7$--10\,AU for B2.5e3 and $R\approx3$--22\,AU for B1.25e3 (0.1\% and 3\% of the CO-bearing cells, but only $\sim10^{-8}$ and $\sim10^{-5}$ of their mass).
Recomputing the systemic-channel $^{12}$CO maps of the two strongest-field runs without thermal dissociation shows no noticeable difference.

\begin{figure*}
    \centering
    \includegraphics[width=1.0\textwidth]{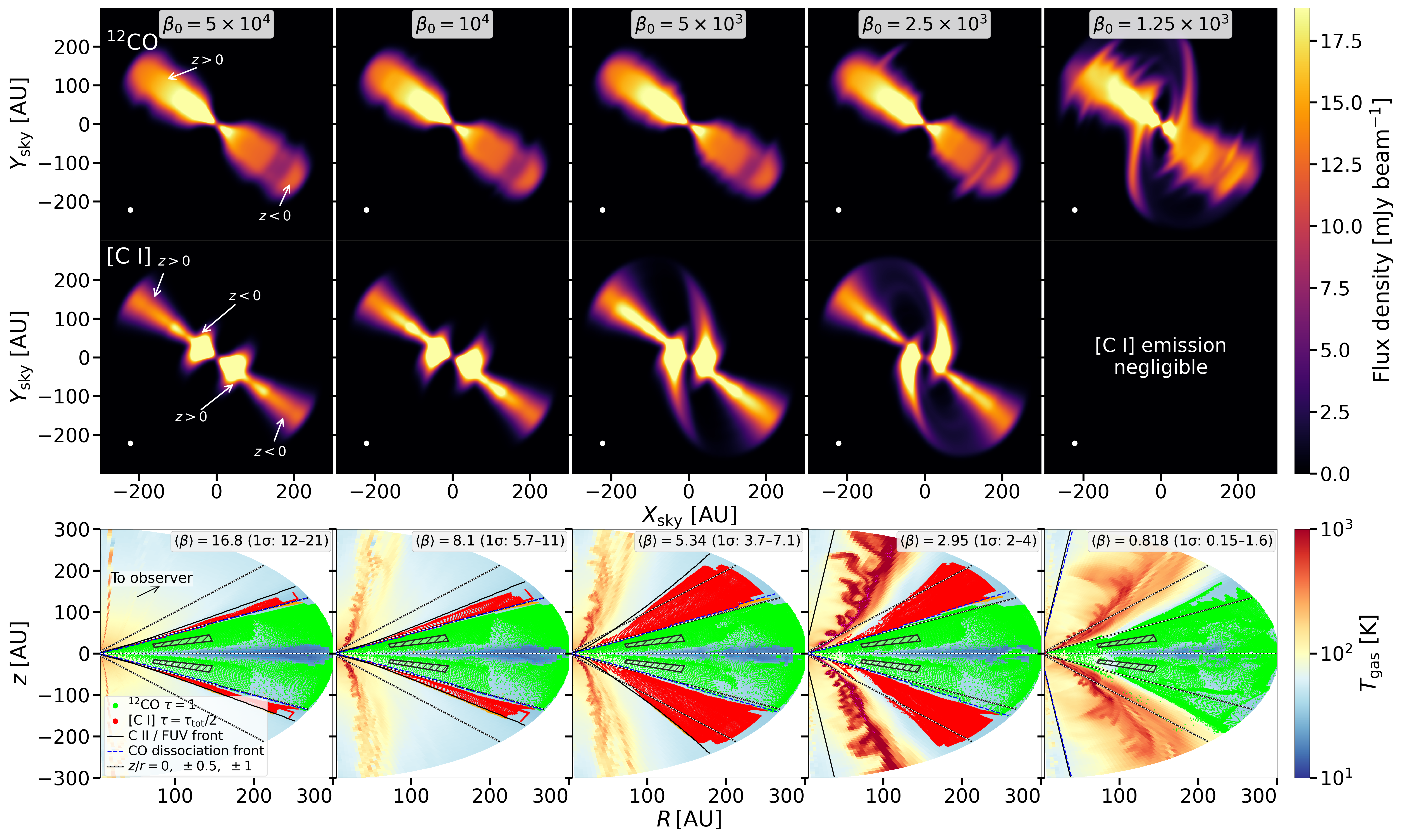} 
    \caption{Systemic-velocity channel maps of $^{12}$CO (top row) and [C\,{\sc i}]~1--0 (middle row), with the corresponding emitting locations overlaid on gas temperature in the $R$--$z$ plane (bottom row). The columns show the fiducial runs near their end, with increasing initial magnetic field strength from left to right. The maps are convolved with a circular Gaussian beam of $0.1''$ FWHM, indicated in each panel, corresponding to $15.8$~AU at the adopted distance of $158$~pc. Arrows in the B5e4 maps label the disk hemisphere from which the emission originates ($z>0$ or $z<0$). The upper-left inner [C\,{\sc i}] lobe, for example, traces the lower layer ($z<0$). 
    In $^{12}$CO, the $z<0$ arrow marks emission just beyond the dark band on the near side. The hot streaks flanking the polar outflow in the bottom row are discussed in Section~\ref{sec:thermal_bands}. [C\,{\sc i}] emission is negligible on the shared color scale in the strongest-field run (B1.25e3). The hatched regions mark the cells used to compute the median local plasma $\beta=P_{\rm gas}/P_{\rm mag}$ and its 16th--84th percentile interval. We sample $75<r<150$~AU and $0.2<|z|/r<0.3$ in both hemispheres. The height range follows the CN-emitting layer inferred for TW~Hya by \citet{teague2025b}, and the radial interval covers $0.25$--$0.50$ of our $300$~AU outer radius, matching the fraction of the $240$~AU aperture spanned by their $60$--$120$~AU field constraints. 
    }
    \label{fig:channelmaps_beta}
\end{figure*}

\subsection{Channel Maps and Emitting Layers}\label{sec:channel}

We use channel maps to show the projected emission and $R$--$z$ overlays
to relate representative emitting locations to the flow and temperature
structure.

\subsubsection{Channel-Map Construction and Velocity Projection}

We ray trace the prescribed abundances with \texttt{RADMC-3D}, assuming local thermodynamic equilibrium (LTE).
To approximate a top-hat channel response, we average nine monochromatic images at equally spaced velocities across each channel, including its endpoints:
\begin{align}
    \bar I_j(X_{\mathrm{sky}},Y_{\mathrm{sky}}) &= \frac{1}{9}\sum_{k=1}^{9} I_\nu\!\left(X_{\mathrm{sky}},Y_{\mathrm{sky}};v_j+\delta v_k\right),\\
    \delta v_k &= \left(k-5\right)\frac{\Delta v_{\rm ch}}{8}.\label{eq:channel_samples}
\end{align}
Here $(X_{\mathrm{sky}},Y_{\mathrm{sky}})$ are sky-plane offsets from the star in AU, including the adopted position-angle rotation; the subscripts distinguish them from disk-frame coordinates.

For both tracers, the spectral cubes used to construct the moment maps have a channel width $\Delta v_{\rm ch}=0.20\,\mathrm{km\,s^{-1}}$ and the same channel-center spacing. This spacing samples typical disk-integrated line widths with several channels and matches the spacing of the ALMA MAPS Band~6 cubes \citep{Oberg2021}. 

The channel in which a fluid element appears is determined by its line-of-sight velocity. For an axisymmetric disk viewed at inclination $i$, a fluid element at disk-frame cylindrical coordinates
$(R,z,\phi)$\footnote{We use $\phi=\operatorname{atan2}(y,x)$, the
two-argument arctangent that uses the signs of both coordinates to
determine the quadrant. The angle is measured from the positive $x$-axis
toward the positive $y$-axis.} has a velocity along the increasing
$Z_{\mathrm{los}}$ direction given by
\begin{equation}
v_{\rm los} = -v_\phi \sin i \cos\phi - v_R \sin i \sin\phi + v_z \cos i,
\label{eq:vlos_profile}
\end{equation}
where the three terms are the projected azimuthal, radial, and vertical velocities, respectively.

\subsubsection{Mapping the Emitting Locations}\label{sec:emitting_locations}
For a selected velocity channel, \texttt{RADMC-3D}'s \texttt{tausurf} mode returns the line-of-sight coordinate $Z_{\mathrm{los}}$ at a specified optical depth for pixels $(X_{\mathrm{sky}},Y_{\mathrm{sky}})$ whose rays reach that depth. We use the $\tau_\nu=1$ location for optically thick CO and, where indicated for [C\,{\sc i}]~1--0, the location at half the total optical depth of each ray. In the optically thin limit, if the source function varies little along the ray, this location approximately divides the emergent intensity into equal contributions from either side.
To project these points back into the disk frame, we first undo the position-angle rotation $\mathrm{PA}$ applied in the rendered sky image: 
\begin{align}
X' & = X_{\mathrm{sky}}\cos\mathrm{PA}+Y_{\mathrm{sky}}\sin\mathrm{PA}\label{eq:major},\\
Y' & = -X_{\mathrm{sky}}\sin\mathrm{PA}+Y_{\mathrm{sky}}\cos\mathrm{PA}\label{eq:minor}.
\end{align}
Here $X'$ is the line of nodes and therefore the projected disk major axis, while $Y'$ is the projected minor-axis coordinate. Applying the inverse inclination rotation about $X'$ gives the disk-frame Cartesian coordinates
\begin{align}
x & = X'\\
y & = Y' \cos i - Z_{\mathrm{los}} \sin i\\
z & = Y' \sin i + Z_{\mathrm{los}} \cos i
\end{align}
We plot these points in the cylindrical $(R,z)$ plane, with
$R=\sqrt{x^2+y^2}$ and
$z=r\cos\theta$ (Section~\ref{sec:eqs}).

\begin{figure*}
    \centering
    \includegraphics[width=0.7\textwidth]{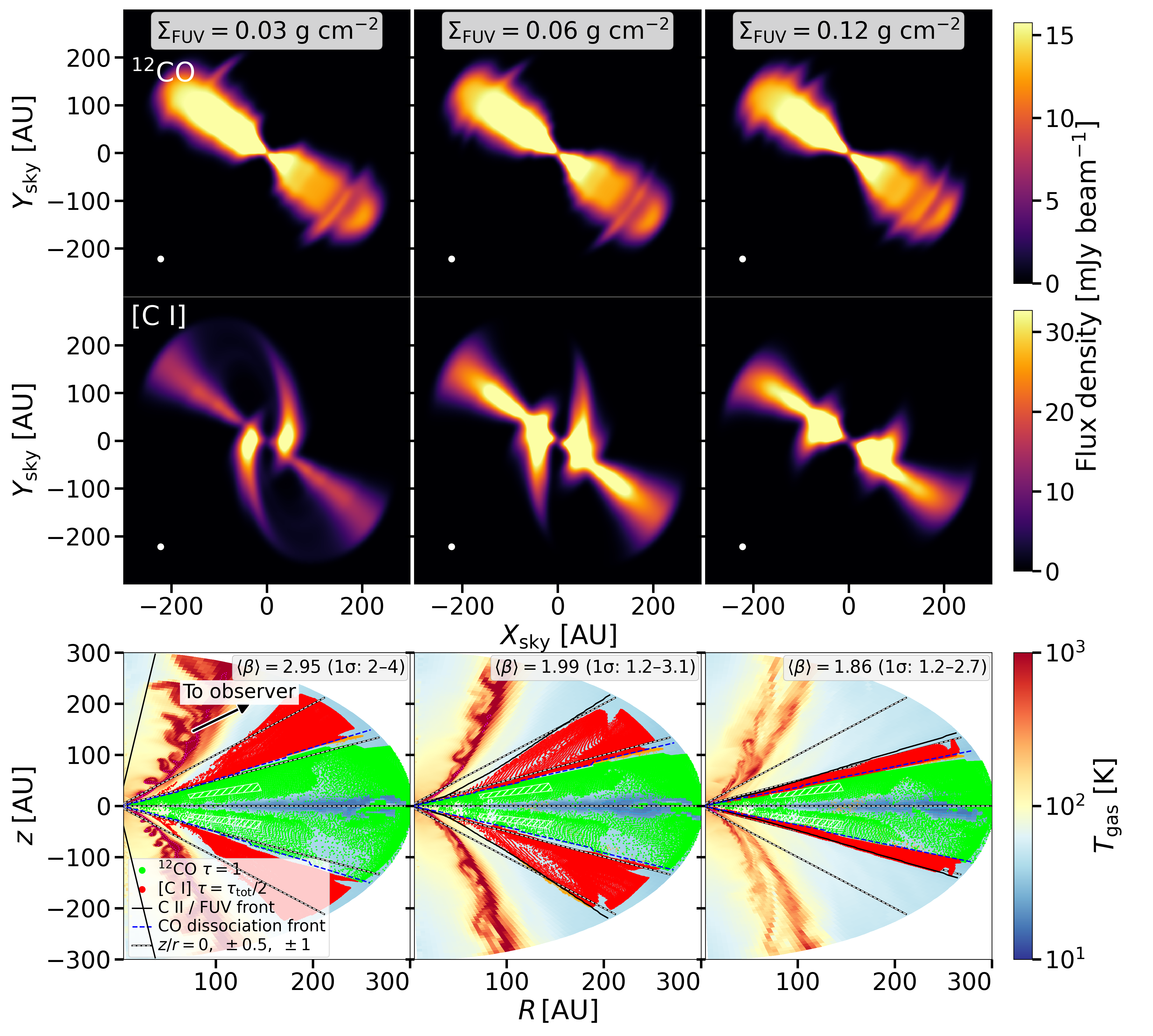} 
    \caption{Systemic-velocity $^{12}$CO (top) and [C\,{\sc i}]~1--0
    (middle) channel maps, with the corresponding $R$--$z$ overlays
    (bottom), for B2.5e3, B2.5e3-FUV2, and B2.5e3-FUV4 from left to right.
    Their FUV penetration columns are $\Sigma_{\rm FUV}=0.03$, $0.06$,
    and $0.12\,{\rm g\,cm^{-2}}$, respectively.}
    \label{fig:channelmaps_sigfuv}
\end{figure*}

\subsubsection{Results: Varying B-field strength}\label{sec:betavar}

Figure~\ref{fig:channelmaps_beta} compares systemic channel maps around
27,000 inner orbits, with increasing field strength from left to right.
The $^{12}$CO maps remain nearly Keplerian for
$\beta_0\geq2.5\times10^3$; only B1.25e3 deviates as it develops
two spiral arms around the main lobes, tracing the wind's poloidal
motion (Section~\ref{sec:spiral_origin}).

[C\,{\sc i}]~1--0 reveals winds over a wider field range: the
B5e4 map resembles an unmagnetized disk,
B1e4 shows a small asymmetric central excess, and
B5e3 and B2.5e3 develop increasingly prominent
spirals. In B1.25e3, however, [C\,{\sc i}] emission is negligible
(Section~\ref{sec:hu_comparison}). The spirals' evolution and detectability will be discussed in Sections~\ref{sec:wind_time_evolution} and \ref{sec:obs_constraints}.

All near-side (lower-right) $^{12}$CO lobes have a dark outer band.
Beyond a sky offset of $\sim100$~AU, projection carries sightlines
past the upper surface's outer edge: the $\tau_\nu=1$ surface wraps
around the disk rim, crosses the cold midplane, and continues along
the lower surface. On the far side it remains on the upper surface.
The exposed cold midplane produces the band, within which the heated
current layer appears as bright stripes for B2.5e3 and B1.25e3 (Section~\ref{sec:current_layer}).

The $R$--$z$ overlays mark the $^{12}$CO $\tau_\nu=1$ surface in green
and, for predominantly optically thin [C\,{\sc i}]~1--0, the half-total-optical-depth
locations ($\tau_\nu=\tau_{\rm tot}/2$ for each ray) in red.
Increasing wind mass loading at stronger fields pushes both chemical
fronts toward the disk axis. The bottom-row temperature maps
also show a pair of narrow hot bands extending from the inner disk
along the edges of the polar outflow. These bands have little effect
on the carbon-line maps (Section~\ref{sec:thermal_bands}).
\begin{figure*}
    \centering
    \includegraphics[width=0.85\textwidth]{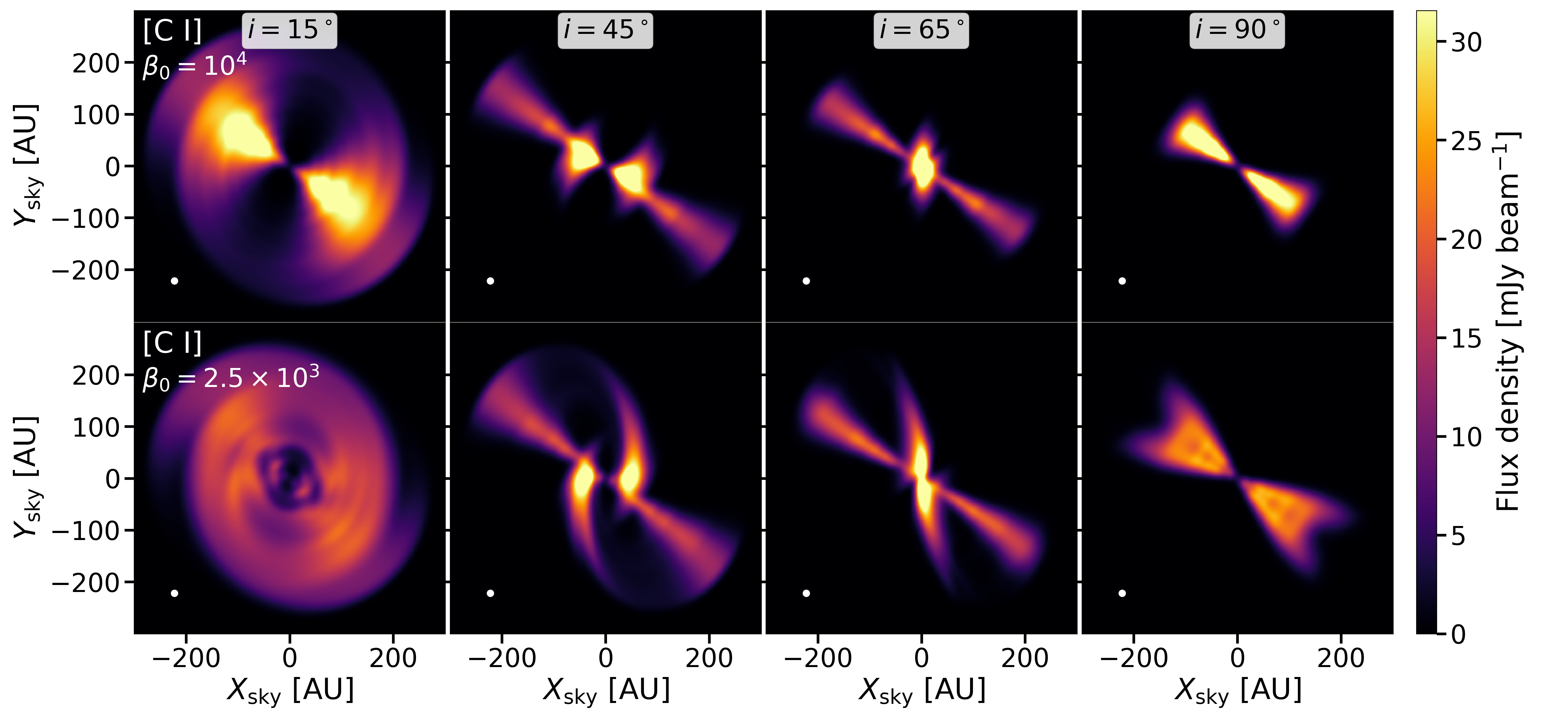} 
    \caption{Systemic-velocity [C\,{\sc i}]~1--0 channel maps at viewing inclinations of $15^\circ$, $45^\circ$, $65^\circ$, and $90^\circ$ from left to right. The top row shows B1e4, and the bottom row shows B2.5e3. 
    The systemic channel selects gas with near-zero net line-of-sight velocity. Exactly edge-on ($i=90^\circ$), vertical motion has no line-of-sight component, but projected radial outflow can cancel projected rotation away from the central vertical axis. In the flared emitting layers, these locations project into the bow-tie pattern. } 
    \label{fig:channelmaps_inclination} 
\end{figure*}
The [C\,{\sc i}]~1--0 maps of B5e4 and B1e4 show four lobes:
one closer to and one farther from the star in each direction
along the projected minor axis. They arise even without a magnetic field because
both the upper ($z>0$) and lower
($z<0$) emitting layers have a near side
($y<0$) and a far side ($y>0$).
The projected minor-axis coordinate is
$Y'=y\cos i+z\sin i$
(Equations~\ref{eq:major}--\ref{eq:minor}), positive toward the upper left.

In the upper layer the two terms are both positive on the far
side, forming the outer upper-left lobe, and partly cancel on the
near side, forming the inner lower-right lobe. In the lower layer
the height term is negative: it adds to the negative near-side
offset to form the outer lower-right lobe, but partly cancels the
positive far-side offset to form the inner upper-left lobe. Thus an
inner lobe and its neighboring outer lobe trace opposite disk
hemispheres, even though they appear on the same side of the star.

The [C\,{\sc i}]~1--0 emission is mostly optically thin, so both
layers can contribute along the same sightline. Optically thick
sightlines contribute substantially to the $^{12}$CO spiral
(Section~\ref{sec:spiral_origin}). Where the two layers overlap in the
same velocity channel, the upper $^{12}$CO layer generally obscures
the lower one, suppressing the four-lobe pattern. The lower
surface is exposed beyond the near-side dark band.

\subsubsection{Results: Varying \texorpdfstring{$\Sigma_{\rm FUV}$ and $f_{\rm CO}$}{Sigma FUV and f CO}}\label{sec:fuv}
The FUV and CO shielding thresholds, $\Sigma_{\rm FUV}$ and $\Sigma_{\rm CO}=f_{\rm CO}\Sigma_{\rm FUV}$, are model parameters and carry uncertainty (Section~\ref{sec:carbon}), which we assess here.

Figure~\ref{fig:channelmaps_sigfuv} shows that both fronts move toward the midplane as $\Sigma_{\rm FUV}$ increases from $0.03\,{\rm g\,cm^{-2}}$ in B2.5e3 to $0.06\,{\rm g\,cm^{-2}}$ in B2.5e3-FUV2 and $0.12\,{\rm g\,cm^{-2}}$ in B2.5e3-FUV4. The chemically defined C\,{\sc i} layer becomes geometrically thinner but its radial gas column, $2\Sigma_{\rm FUV}$, quadruples across the sequence. Over $R=30$--$250$~AU, its mass-weighted median $|z|/R$ falls from $0.74$ to $0.44$ and its density rises from $2.8\times10^{-18}$ to $2.4\times10^{-17}\,{\rm g\,cm^{-3}}$, while its temperature stays near $48$~K. Relative to the $0.03\,{\rm g\,cm^{-2}}$ case, the 95th-percentile [C\,{\sc i}]~1--0 intensity at $0.1''$ resolution rises by factors of $1.9$ and $1.7$, respectively. Despite this brightening, the broad wind spiral gives way to Keplerian lobes with partial spiral segments: the layer samples slower, more rotation-dominated gas, with median $v_{\rm pol}$ falling from $0.64$ to $0.11\,{\rm km\,s^{-1}}$ and $v_{\rm pol}/v_\phi$ from $0.28$ to $0.05$.

Varying $f_{\rm CO}$ from 2 to 5 changes spiral brightness only modestly for $\beta_0\geq2.5\times10^3$, with weaker features at $f_{\rm CO}=2$. B5e4 retains both inner and outer [C\,{\sc i}]~1--0 lobe pairs throughout the scan. In B1.25e3, however, $f_{\rm CO}\geq4$ nearly erases the $^{12}$CO spiral and reveals a [C\,{\sc i}] spiral instead: the deeper CO front places the same wind gas in the C\,{\sc i} layer.

\subsubsection{Results: Front smoothness and inner radial shielding}\label{sec:front_uncertainties}
We test two further uncertainties: the fiducial model assumes sharp chemical fronts that in reality may have finite widths, and the shielding from the inner damping zone depends on how that region is treated numerically.

Smoothing both chemical fronts over $w=0.1$~dex in $\log_{10}\Sigma_r$ makes weak wind features visible at larger $\beta_0$. Even narrow transitions can extend appreciable C\,{\sc i} fractions toward the polar damping zone where $\Sigma_r$ varies slowly with polar angle. In most runs, smoothing changes the spatial extent of the spirals only modestly. The maps are more sensitive to the choice of shielding thresholds (Section~\ref{sec:fuv}). The clearest exception is B1.25e3: even $w=0.05$~dex reveals a [C\,{\sc i}]~1--0 spiral because smoothing leaves a small neutral-carbon fraction at columns just above $\Sigma_{\rm CO}$ (i.e., just beneath the CO dissociation front), where the sharp-front model assigns the carbon to CO.  However, its characteristic intensity is still about two orders of magnitude below that of the bright [C\,{\sc i}] maps at intermediate field strengths. Much broader smoothing would blend the C/CO and C/C$^+$ fronts as their 10--90\% transition widths approach the separation between their centers.

Halving the inner damping zone's contribution to the radial shielding column replaces the $^{12}$CO spiral with a [C\,{\sc i}]~1--0 spiral in B1.25e3, as does $f_{\rm CO}\geq4$ (Section~\ref{sec:fuv}). Doubling that contribution instead replaces the [C\,{\sc i}] spiral with a $^{12}$CO spiral in B2.5e3. These tests (not shown) shift the tracer switch by about a factor of two in $\beta_0$. In B5e3, halving the inner shielding shrinks the [C\,{\sc i}] spiral by moving the FUV front toward the disk midplane  and leaving less wind gas in the C\,{\sc i} layer; the CO front barely moves. Doubling the shielding slightly strengthens the [C\,{\sc i}] spiral in B1e4, while B5e4 is unaffected. Because a real disk contains gas at these radii, our fiducial post-processing retains the shielding used in the simulations while excluding line emission from the damping zones.

\subsubsection{Results: Varying inclination}

Figure~\ref{fig:channelmaps_inclination} shows how the systemic-velocity [C\,{\sc i}]~1--0 morphology changes with viewing inclination for the simulations B1e4 and B2.5e3. At $i=15^\circ$, the nearly face-on emission is approximately circular. As the inclination increases, projected rotation and poloidal motion select progressively narrower azimuthal sectors, producing swept lobes at intermediate inclinations and a cross-like morphology near edge-on. A clear effect of the wind-spirals can be seen at all inclinations.

\begin{figure*}
    \centering
    \includegraphics[width=0.8\textwidth]{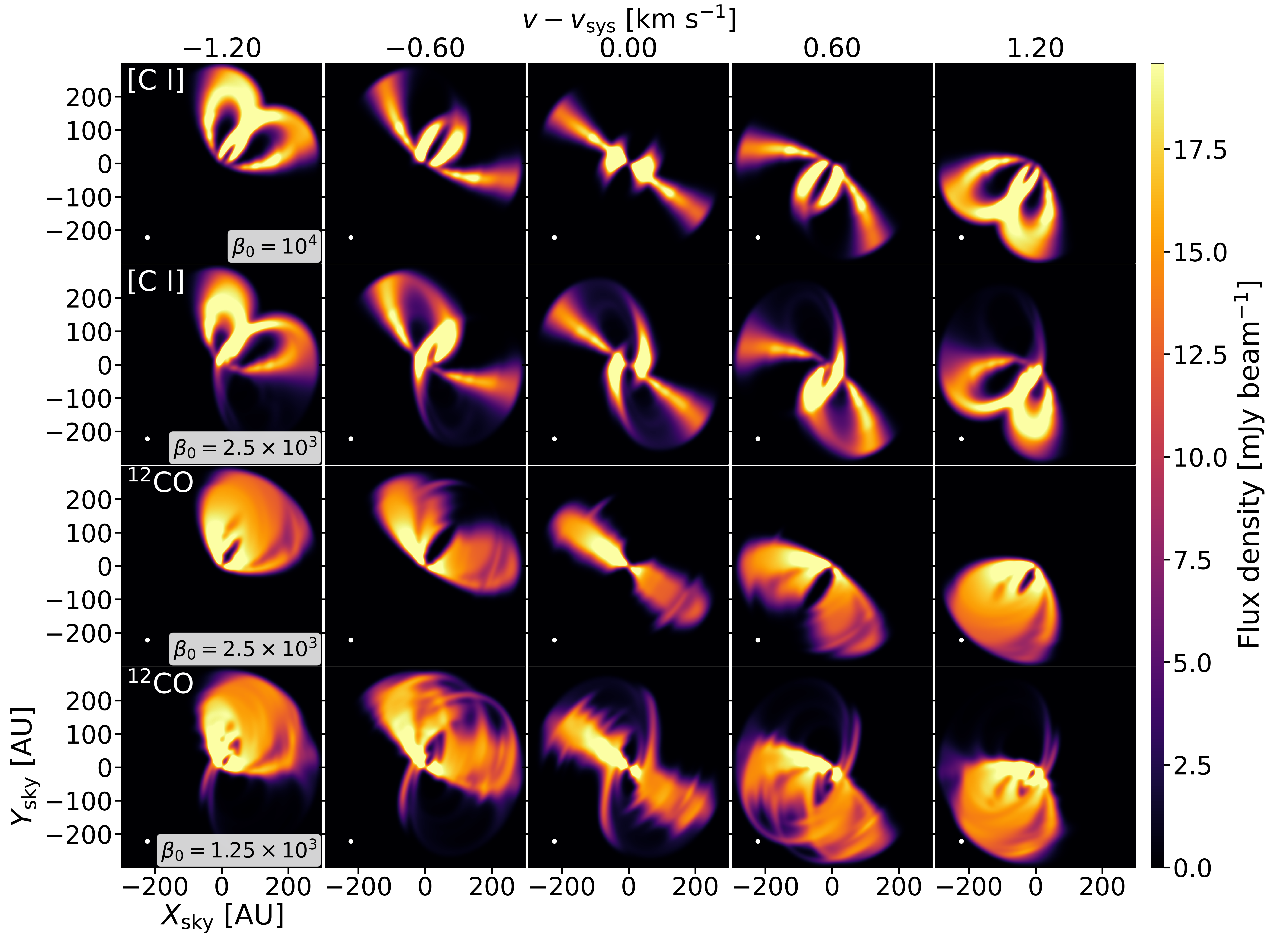} 
    \caption{Line-of-sight velocity-channel sequences showing, from top to bottom, [C\,{\sc i}]~1--0 for B1e4 and B2.5e3, and $^{12}$CO $J=2$--1 for B2.5e3 and B1.25e3. Columns share channel-center velocities from $-1.20$ to $+1.20\,\mathrm{km\,s^{-1}}$ relative to systemic.}
    \label{fig:channelmaps_vel}
\end{figure*}

\subsubsection{Results: Varying channel velocity}
Figure~\ref{fig:channelmaps_vel} compares [C\,{\sc i}]~1--0 in B1e4 and B2.5e3 and $^{12}$CO in B2.5e3 and B1.25e3, using the same channel-center velocities in all rows. The weaker-field B1e4 [C\,{\sc i}] maps retain an approximately Keplerian red--blue pattern, consistent with rotation dominating the line-of-sight velocity.

In Equation~\ref{eq:vlos_profile}, the projected azimuthal and radial velocities vary as $-\cos\phi$ and $-\sin\phi$, respectively. At fixed $(R,z)$, the vertical term shifts the line-of-sight velocity by the same amount at all azimuths. This offset varies with radius and height and has opposite signs in the two outflowing hemispheres. Together with the projected radial motion, it shifts the azimuths selected by a given channel by different amounts across the emitting layers, producing the curved lobes seen near systemic velocity.

In B2.5e3, the $^{12}$CO emission originates closer to the molecular wind base, whereas [C\,{\sc i}] traces the elevated wind. Across these different layers, both tracers show a similar large-scale pattern away from systemic velocity, with blueshifted and redshifted emission concentrated on opposite sides of the disk.

\subsubsection{Results: Origin of the wind-spirals}\label{sec:spiral_origin}
\begin{figure}
    \centering
    \includegraphics[width=0.5\textwidth]{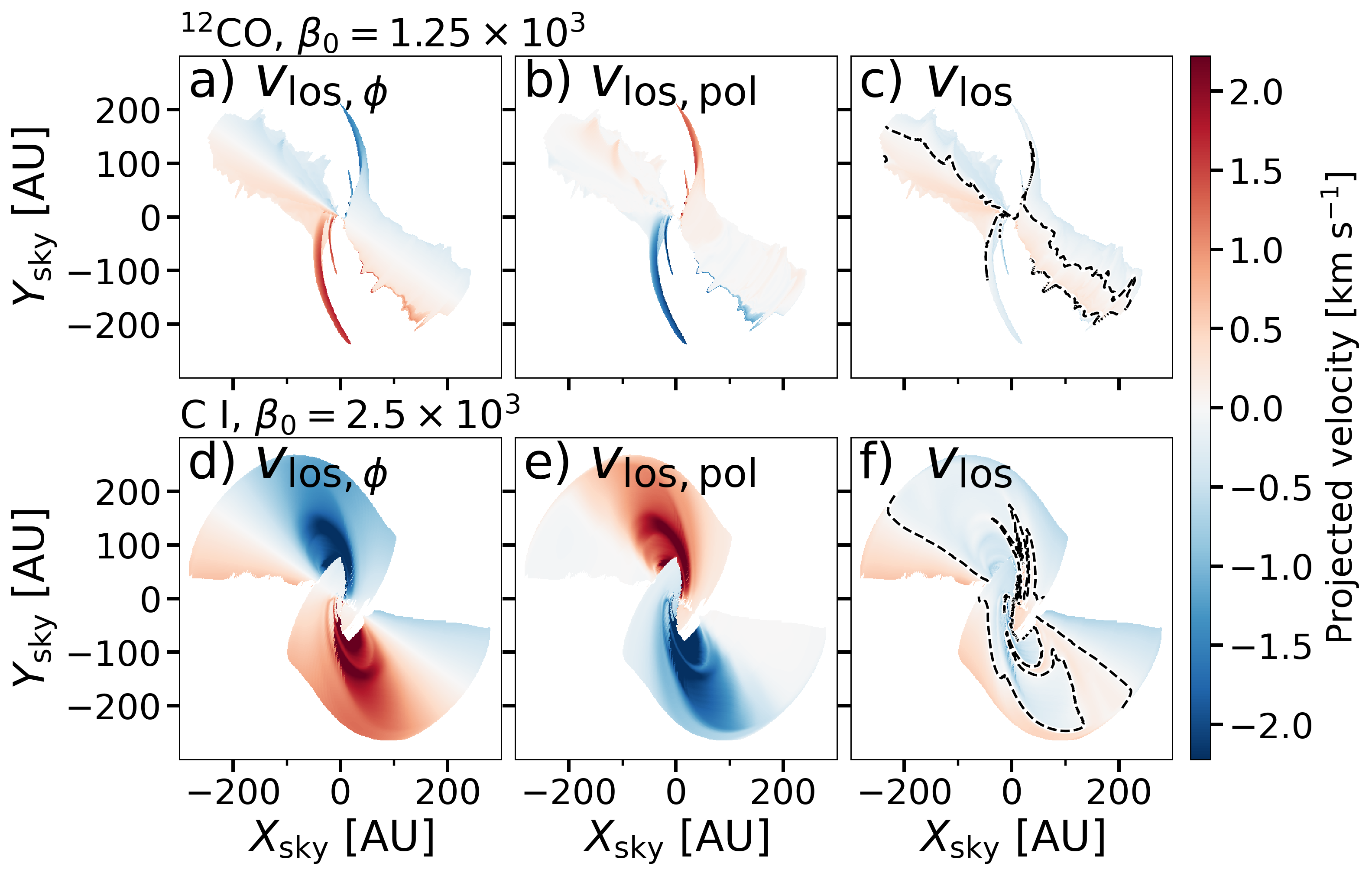}
    \caption{Projected rotational (left), poloidal (middle), and
    total (right) velocity at the representative systemic-channel emitting
    locations, for $^{12}$CO in B1.25e3 (top) and
    [C\,{\sc i}]~1--0 in B2.5e3 (bottom), around 20,000 inner orbits.
    The dashed contours in panels (c) and (f) mark where the total
    projected velocity is zero.}
    \label{fig:spiral_vlos}
\end{figure}
\begin{figure}
    \centering
    \includegraphics[width=\columnwidth]{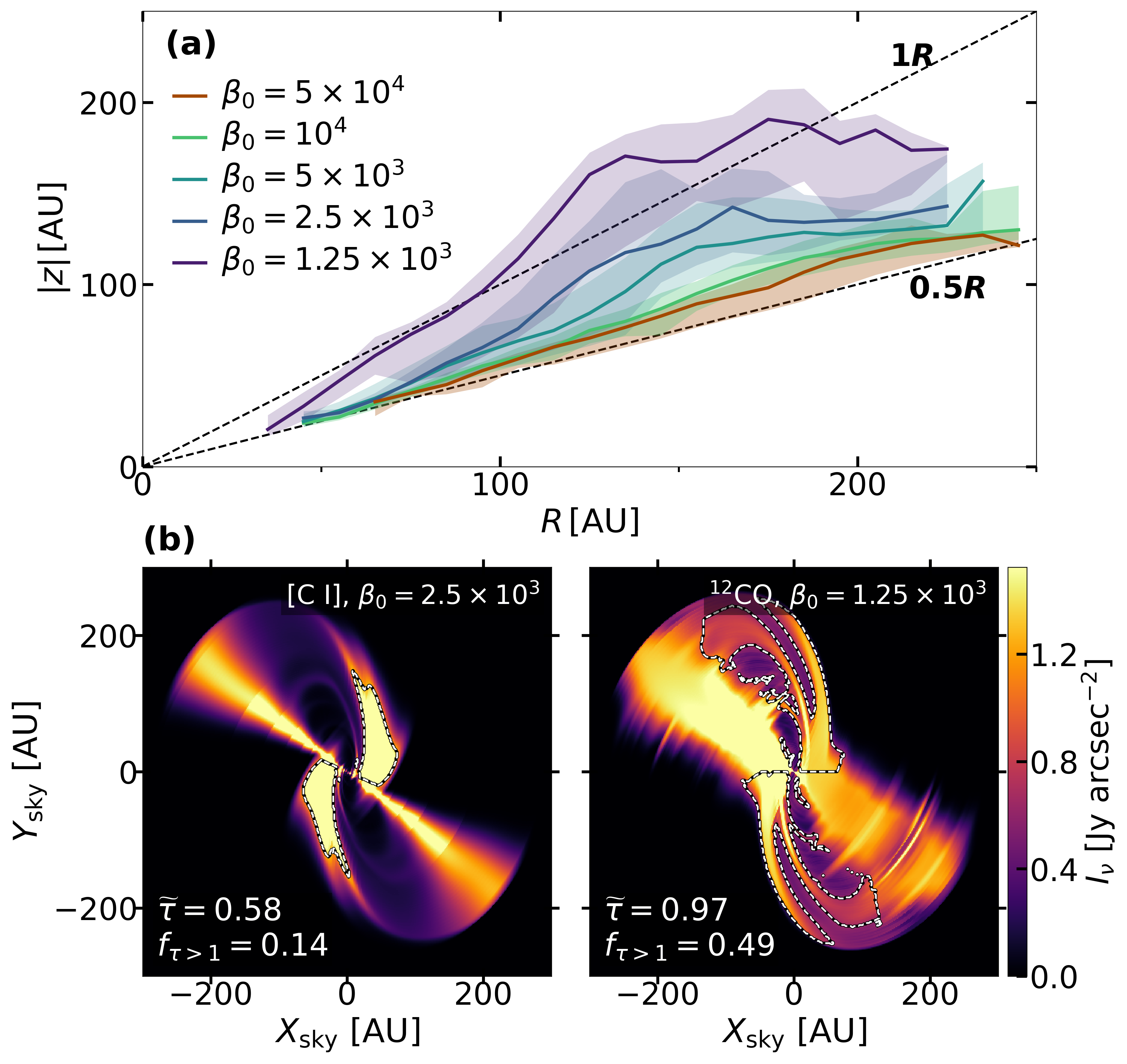}
    \caption{Locations and optical depths of selected systemic-channel
    wind-spiral emission at late times in the fiducial simulations.
    Panel \textbf{(a)} shows the intensity-weighted median height $|z|$ versus
    cylindrical radius $R$ for valid emitting locations within each run's
    selected pixel mask, combining both hemispheres, with shading
    spanning the weighted 16th--84th percentiles in each radial bin.
    The B1.25e3 curve uses $^{12}$CO and the others
    [C\,{\sc i}]. Representative locations occur at optical depth unity
    measured from the observer for optically thick rays, or half the
    ray's total optical depth otherwise. Panel \textbf{(b)} shows systemic-channel
    maps of [C\,{\sc i}] in B2.5e3 (left) and $^{12}$CO
    in B1.25e3 (right), with dashed outlines showing the
    masks used in panel (a). The annotations give $\widetilde{\tau}$, the
    median total optical depth through the full sightlines weighted by
    each selected pixel's emergent channel intensity, and $f_{\tau>1}$,
    the fraction of that intensity contributed by sightlines with total
    optical depth greater than unity.}
    \label{fig:spiral_origin}
\end{figure}
Controlled renderings confirm the kinematic origin of the
spirals: setting $v_R=v_z=0$ removes them (not shown), whereas imposing
$v_\phi=v_K(R)$ leaves them intact. Figure~\ref{fig:spiral_vlos} separates
Equation~\ref{eq:vlos_profile} into rotational and poloidal projections,
$v_{{\rm los},\phi} =-v_\phi\sin i\cos\phi$ and
$v_{{\rm los},{\rm pol}} =-v_R\sin i\sin\phi+v_z\cos i$.
For rotation alone, the systemic condition $\cos\phi=0$ selects
the $y$-axis in the disk plane. The pale transitions between
red and blue in panels (a) and (d) show where the projected rotation
passes through zero on the emitting layers. Adding the poloidal
contribution shifts where the two terms cancel. The dashed contours
in panels (c) and (f) show this zero-total-velocity locus, with both
nearly straight stretches and curved branches. The curved branches
roughly follow the wind spirals in the systemic-channel maps
(Figure~\ref{fig:spiral_origin}b).
The persistence of the spirals in our simulations therefore depends on both wind kinematics and
the distribution of emitting gas; the observed brightness evolution (Section \ref{sec:wind_time_evolution}) 
does not imply a corresponding decline in speed.

Figure~\ref{fig:spiral_origin} shows the emitting heights and
optical depths of selected systemic-channel spiral emission around
20,000 inner orbits. The intensity-weighted median total optical depth
is 0.97 for $^{12}$CO in B1.25e3 and 0.58 for [C\,{\sc i}]~1--0 in B2.5e3.
Sightlines with total optical depth greater than unity contribute 49\%
and 14\% of the selected emission, respectively.

\subsection{Moment Maps}\label{sec:moments}

\subsubsection{Moment-Map Construction}

We collapse the synthetic position--position--velocity cubes into velocity-integrated intensity (Moment 0) and intensity-weighted line-of-sight velocity (Moment 1, or centroid) maps. For a cube with channel-center velocities $v_j$, uniform spacing $\Delta v$, and the finite-width channel intensities $\bar I_j(X_{\mathrm{sky}},Y_{\mathrm{sky}})$ defined above, we calculate
\begin{equation}\label{eq:mom0}
M_0(X_{\mathrm{sky}},Y_{\mathrm{sky}}) = \Delta v\sum_j \bar I_j(X_{\mathrm{sky}},Y_{\mathrm{sky}}),
\end{equation}
\begin{equation}\label{eq:mom1}
M_1(X_{\mathrm{sky}},Y_{\mathrm{sky}}) = \frac{\Delta v\sum_j v_j \bar I_j(X_{\mathrm{sky}},Y_{\mathrm{sky}})}{M_0(X_{\mathrm{sky}},Y_{\mathrm{sky}})}.
\end{equation}

Using the $0.2\,\mathrm{km\,s^{-1}}$ channels described in Section~\ref{sec:channel}, we set the velocity range of each cube adaptively: starting from $-5\leq v\leq+5\,\mathrm{km\,s^{-1}}$, we extend it in wing bands at the same channel spacing until the intensity summed over all image pixels in both edge channels falls below 1\% of the largest such sum among the channels. This yields $-10\leq v\leq+10\,\mathrm{km\,s^{-1}}$ (101 channels) for all $^{12}$CO maps and for the [C\,{\sc i}]~1--0 maps of the two strongest-field runs, and $-5\leq v\leq+5\,\mathrm{km\,s^{-1}}$ (51 channels) for the [C\,{\sc i}] maps of the weaker-field runs, whose line is narrower. Repeating the calculation with channel widths and spacings of $0.1$ and $0.4\,\mathrm{km\,s^{-1}}$ produced visually indistinguishable moment maps. 

All moment maps shown below are convolved with a circular Gaussian beam $\mathcal{B}$ whose FWHM is given in each figure; at the adopted distance of $158$~pc, $0.1''$ and $0.3''$ correspond to $15.8$ and $47.4$~AU, respectively. Moment~0 is linear in the channel intensities and is therefore convolved directly, $\mathcal{B}\otimes M_0$. Moment~1 is a ratio and is not convolved; instead we convolve its first-moment numerator $M_0M_1$ and divide by the convolved Moment~0, $(\mathcal{B}\otimes M_0M_1)/(\mathcal{B}\otimes M_0)$. 

\subsubsection{Results: Varying B-field strength}
We show only Moment~1 maps. At the angular resolutions considered here, beam convolution makes the differences in Moment~0 morphology between the simulations difficult to distinguish. The Moment~1 maps retain visible differences in the projected velocity pattern at the same resolutions.

\begin{figure}
    \centering
    \includegraphics[width=0.45\textwidth]{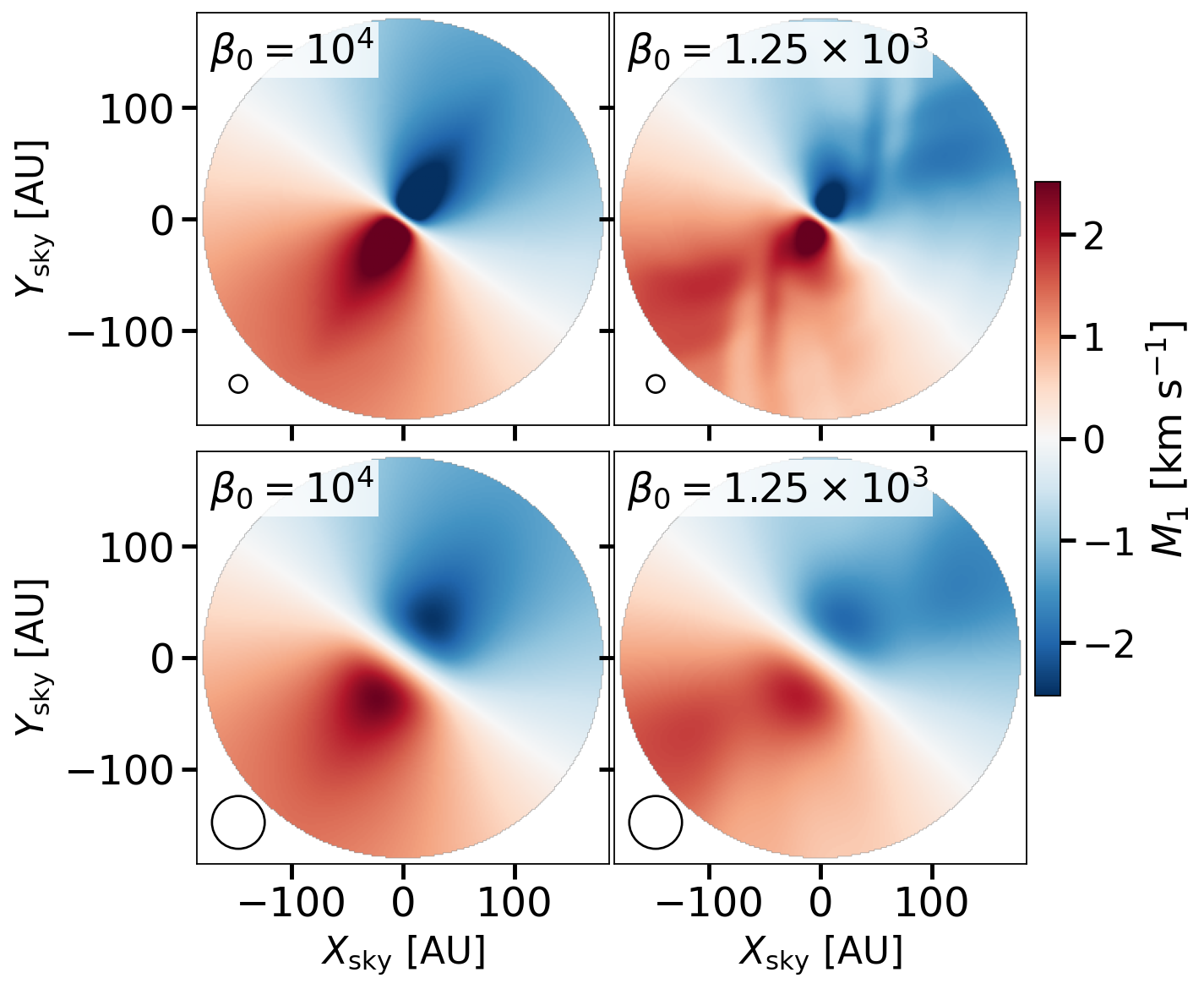}
    \caption{$^{12}$CO $J=2$--1 Moment~1 maps for B1e4 (left) and B1.25e3 (right), convolved with a circular Gaussian beam of $0.1''$ (top row) and $0.3''$ (bottom row); the beam is drawn in the lower left of each panel. At the adopted distance of $158$~pc these correspond to $15.8$ and $47.4$~AU. All four panels share one velocity scale. The outer velocity twist in B1.25e3 is clearest at $0.1''$ and is strongly smoothed at $0.3''$.}
    \label{fig:12co_moments_beta}
\end{figure}

Figure~\ref{fig:12co_moments_beta} shows the $^{12}$CO $J=2$--1 Moment~1 maps for B1e4 and B1.25e3. From B5e4 to B2.5e3 the $^{12}$CO maps are nearly indistinguishable from one another. 
They retain the approximately antisymmetric red--blue velocity pattern expected for a rotation-dominated disk. The centroid pattern becomes visibly twisted only in B1.25e3, and only outside $R\sim30$\,AU, where the $M_1=0$ contour is bent; inside, compact rotation lobes remain as in the weak-field run. For $R\gtrsim30$\,AU, the poloidal wind velocity contributes strongly enough to the line-of-sight motion to distort the centroid pattern.

\begin{figure}
    \centering
    \includegraphics[width=0.45\textwidth]{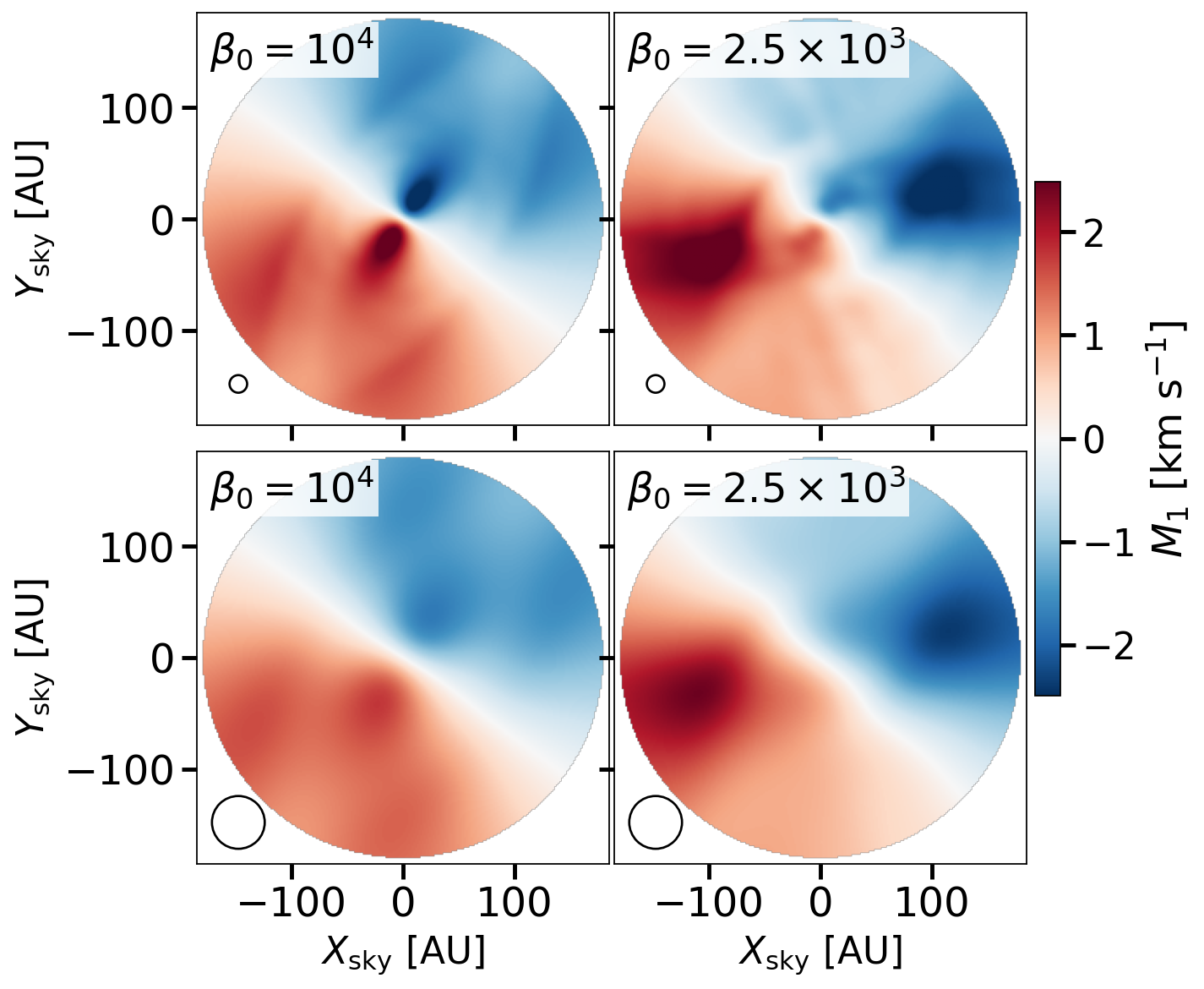}
    \caption{As Figure~\ref{fig:12co_moments_beta}, but for [C\,{\sc i}]~1--0, in B1e4 (left) and B2.5e3 (right). The weak-field map shows the rotation-dominated pattern typical of $\beta_0\geq10^4$, the strong-field map the wound pattern typical of $\beta_0\leq5\times10^3$. The finer beam better resolves the bend in the zero-velocity contour of B2.5e3. The displacement of the velocity extrema remains visible at $0.3''$.}
    \label{fig:ci_moments_beta}
\end{figure}

Figure~\ref{fig:ci_moments_beta} shows the corresponding [C\,{\sc i}]~1--0 maps for B1e4 and B2.5e3. 
In B5e4 and B1e4 the [C\,{\sc i}] Moment~1 maps are close to the rotation-dominated pattern of $^{12}$CO. In B5e3 and B2.5e3 they are distorted as well.  The $M_1=0$ contour is bent and the velocity extrema are displaced to $R\sim100$\,AU.

The distorted Moment~1 patterns ($^{12}$CO in B1.25e3 and [C\,{\sc i}]~1--0 in B5e3 and B2.5e3) and the wind spirals in the systemic-velocity channel maps (Section~\ref{sec:channel}) share a kinematic origin in the poloidal wind velocity projected onto the line of sight. The systemic channel highlights gas with $v_{\rm los}\simeq0$ where it contributes appreciably to the emergent intensity. On the other hand, Moment~1 is the intensity-weighted mean velocity of the emergent line profile at each sky position. The two diagnostics thus sample the velocity field differently, and their features can differ in shape, size, and orientation.

\subsection{Integrated Line profiles}\label{sec:lineprofiles}

We compute disk-integrated $^{12}$CO $J=2$--1 and [C\,{\sc i}]~1--0 profiles by summing the synthetic channel maps over the sky, using $0.2\,\mathrm{km\,s^{-1}}$ channels representative of the velocity sampling in high-resolution data such as the MAPS $^{12}$CO observations of IM~Lup \citep{Oberg2021}.

\subsubsection{Results: varying B-field strength}
Figure~\ref{fig:line_profiles} shows the line profiles of the five simulations B5e4 to B1.25e3 at a common late-time epoch. The detectable profiles retain the double-horned shape of a Keplerian disk, with horns at $\approx\pm1$\,km\,s$^{-1}$. The $^{12}$CO profiles of the four simulations with $\beta_0\ge2.5\times10^3$ have nearly identical shapes, with line-center-to-peak flux ratios of $0.57$--$0.59$. B1.25e3 shows more central filling (ratio $0.73$), consistent with a stronger contribution from the wind. This ratio is independent of a common multiplicative flux calibration. The synthetic peak flux is $5.9$~Jy in B1.25e3 and $4.4$--$4.5$~Jy in the other runs.

The [C\,{\sc i}]~1--0 profile shape varies more across the simulations than the $^{12}$CO profile shape. The line-center-to-peak ratio rises from $0.57$ in B5e4 to $0.77$ in B2.5e3, with both profiles retaining their double horns. B2.5e3 also has broader wings than B5e3. In B1.25e3, the C\,{\sc i} layer is almost absent (Section~\ref{sec:wind_thermal_effects}) and the synthetic line nearly vanishes.

\subsubsection{Wind motions versus turbulent broadening}\label{sec:lineprofiles_turbulence}

\begin{figure}
    \centering
    \includegraphics[width=\columnwidth]{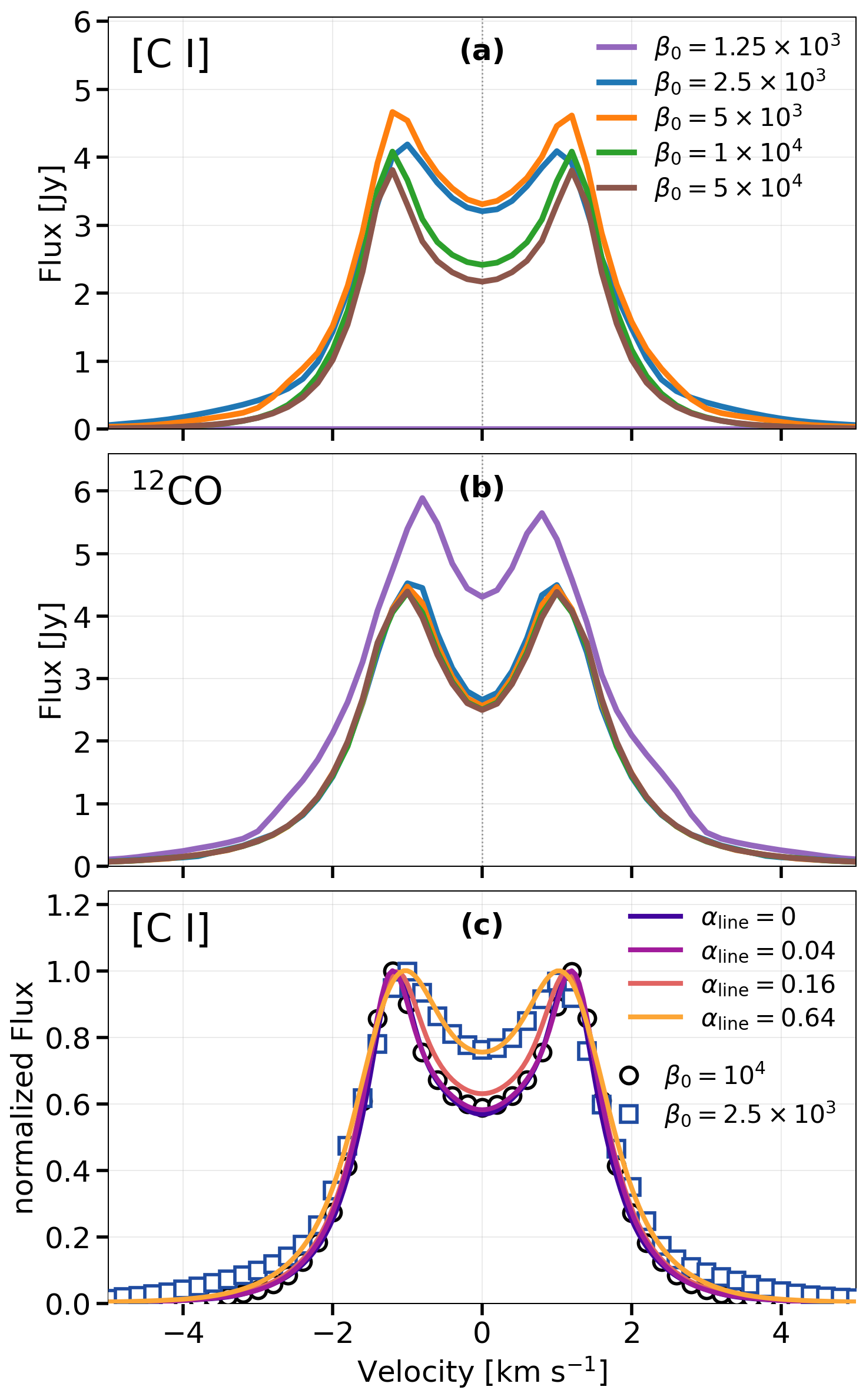}
    \caption{Disk-integrated profiles at the end of the simulations. (a) [C\,{\sc i}]~1--0 and (b) $^{12}$CO $J=2$--1 for the five initial field strengths. The B1.25e3 [C\,{\sc i}] line is too faint to be seen, and the four weaker-field CO profiles nearly coincide. (c) Independently peak-normalized [C\,{\sc i}] profiles: symbols show B1e4 and B2.5e3, while colored lines show rotation plus local Gaussian broadening with $\alpha_{\rm line}=(\sigma_{\rm turb}/c_s)^2$. The $0.04$ and $0.64$ curves use the weaker- and stronger-field snapshots, respectively. At $0$ and $0.16$, lines show the mean of the two normalized snapshot profiles. Wind and turbulent profiles in panel (c) use the same reduced-resolution grid (Section~\ref{sec:lineprofiles_turbulence}). All panels show the central $\pm5\,\mathrm{km\,s^{-1}}$ of the computed $\pm10\,\mathrm{km\,s^{-1}}$ range.}
    \label{fig:line_profiles}
\end{figure}

Projected vertical motion shifts the emission from the two
wind hemispheres in opposite directions, bringing some of it closer
to systemic velocity and filling the line core. This helps explain
the deeper central filling in [C\,{\sc i}] in B2.5e3 and in $^{12}$CO
in B1.25e3 (Figure~\ref{fig:line_profiles}, panels a and b,
respectively). The fastest wind gas
contributes to the wings, and radial motion increases the range of
projected velocities at fixed $(R,z)$
(Equation~\ref{eq:vlos_profile}).

For B1e4 and B2.5e3, we recompute [C\,{\sc i}]~1--0
profiles with $v_R=v_z=0$ and add a local Gaussian velocity dispersion
$\sigma_{\rm turb}=\sqrt{\alpha_{\rm line}}\,c_s$
\citep{Hughes2011,Flaherty2015}, retaining the other snapshot fields
and thermal broadening. The spatially constant parameter
$\alpha_{\rm line}$ is the square of the ratio of the turbulent velocity
dispersion to the local sound speed,
$c_s=\sqrt{k_B T/(2.33m_p)}$. Each profile is normalized to its own
peak to compare the line shapes.

Figure~\ref{fig:line_profiles}(c) shows that
$\alpha_{\rm line}=0.04$ and $0.64$ give close agreement with the
simulated wind profiles for B1e4 and B2.5e3,
respectively. In the stronger-field run, the turbulent model
reproduces the central filling but underpredicts the outer wings.

Thus, coherent wind motions can mimic substantial turbulent broadening
in normalized, disk-integrated [C\,{\sc i}]~1--0 profiles. Attributing
this broadening entirely to turbulence can therefore overestimate the
turbulent velocity dispersion. The integrated profile alone gives
limited leverage on wind properties. Combining it with spatially
resolved channel maps can help distinguish wind from turbulence
(Section~\ref{sec:obs_constraints}).

\begin{figure*}
    \centering
    \includegraphics[width=0.8\textwidth]{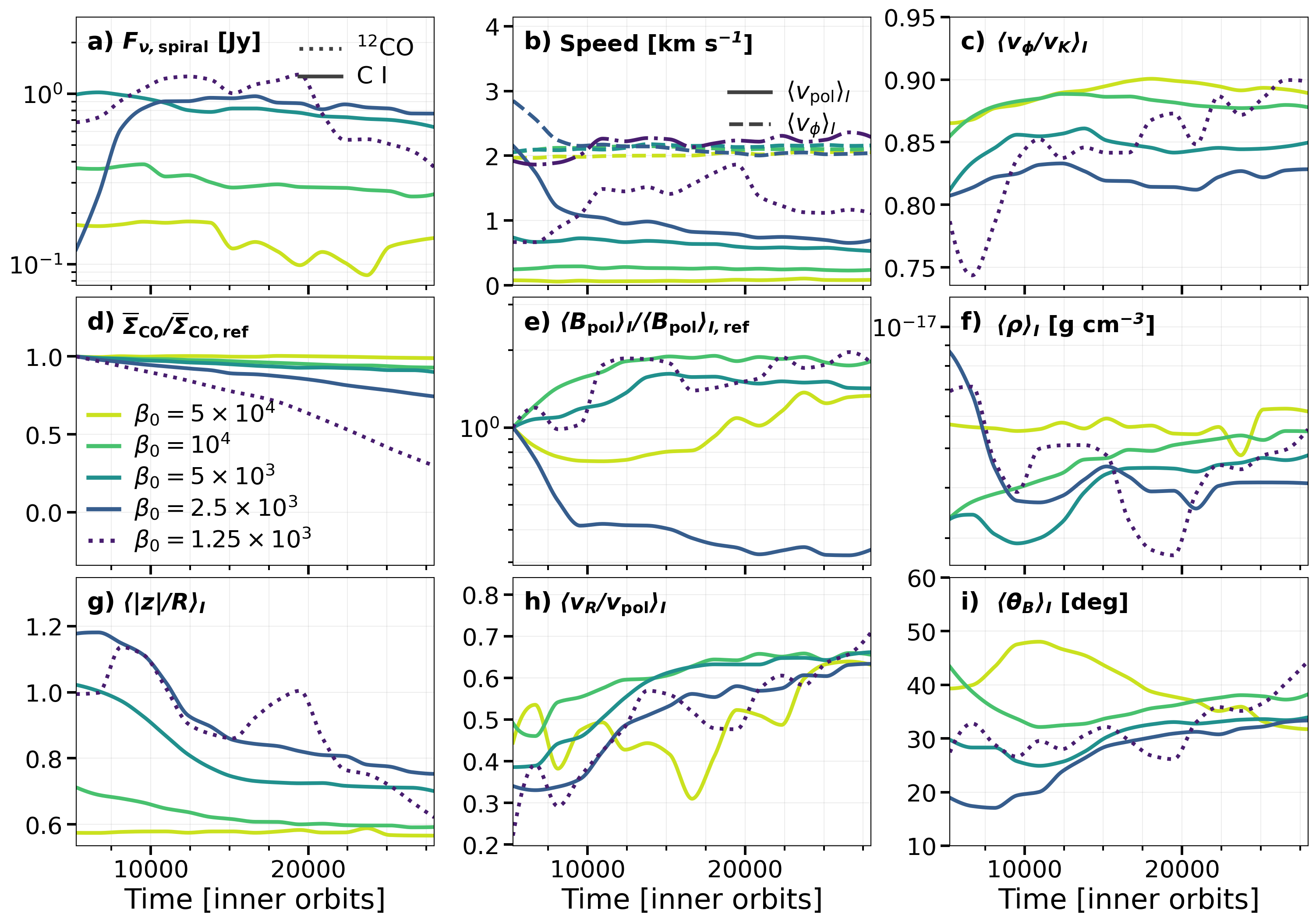}
    \caption{Secular evolution of the fiducial MHD winds; colors denote initial $\beta_0$.
    Dotted curves use $^{12}$CO for B1.25e3; solid curves use
    [C\,{\sc i}]~1--0 for the other runs. Panels show (a) spatially integrated
    systemic-channel brightness, (b) poloidal and azimuthal speeds (azimuthal:
    dashed, or dash-dotted for B1.25e3), (c) rotational support
    relative to local midplane $v_K(R)$, (d) molecular CO mass column
    area-averaged over $75<R<150$\,AU, (e) poloidal field strength,
    (f) gas density, (g) emitting-gas aspect ratio $\langle |z|/R\rangle_I$,
    (h) radial fraction of poloidal velocity, and (i) field inclination from
    the rotation axis. The subscript $\mathrm{ref}$ in panels (d)
    and (e) denotes each run's own CO column and poloidal field strength,
    respectively, at 5260 inner orbits ($\sim$one orbit at 300\,AU).
    In panels (b), (c), and
    (e)--(i), we evaluate optical depth at the frequency of the central
    ($k=5$) of the nine monochromatic ray traces in the systemic channel
    (Equation~\ref{eq:channel_samples}). We weight the sampled properties by
    the intensity averaged over all nine samples.}
    \label{fig:time_evol}
\end{figure*}

\section{Secular evolution of the wind}
\label{sec:wind_time_evolution}

We track how the synthetic wind signatures change as the disk loses mass through accretion and the wind. Because orbital periods increase with radius, the same time interval spans many more local orbits in the inner disk than in the outer disk. We ray-trace systemic-channel maps at 20 target epochs spanning 1000--28,000 inner orbits ($\approx5.4$ orbits at 300\,AU), using $^{12}$CO for B1.25e3 and [C\,{\sc i}]~1--0 for the other runs (Figure~\ref{fig:channelmaps_beta}).

\subsection{Isolation of wind signatures}
We define $\mathcal M(t)$ as the set of sky-plane pixels selected for the wind signature in the systemic-velocity channel at simulation time $t$. We exclude the Keplerian lobes with contour-guided cuts for CO and a $\pm25^\circ$ angular exclusion about the lobe axis for [C\,{\sc i}]~1--0, then retain pixels above 20\% of the remaining peak brightness. Masks are visually inspected, and examples are shown in Figure~\ref{fig:spiral_origin}. In B5e4, the mask selects the small central [C\,{\sc i}] lobes. Along each selected sightline, we evaluate the optical depth at the frequency corresponding to the systemic velocity, the center of the channel. We sample the location at $\tau_\nu=1$ or, for optically thin rays, at half the ray's total optical depth. The weight for each sampled location is the emergent intensity averaged across the full $0.2\,\mathrm{km\,s^{-1}}$ channel,
$\langle q\rangle_I=\int_{\mathcal M}I_\nu q\,dX\,dY/\int_{\mathcal M}I_\nu\,dX\,dY$.
For B1.25e3, we exclude pixels whose representative emitting locations lie within $|z|<5H_{\rm d}(R)$ to separate the wind from disk emission. We also evaluate both tracers' integrated brightness over the same footprint, $Q_\nu=\int_{\mathcal M(t)}I_\nu\,dX\,dY$.

\subsection{Results: Evolution of Spiral Brightness and Disk Mass}
Figure~\ref{fig:time_evol} compares the brightness and emitting-gas properties with the vertical molecular CO column (panel d). We integrate the CO mass density vertically at fixed cylindrical radius and area-average the resulting columns over $75<R<150$\,AU. Panel (a) shows [C\,{\sc i}]~1--0 for the four weaker-field runs and $^{12}$CO for the strongest-field run, B1.25e3. The hydro quantities are intensity-weighted at the selected emitting locations. We omit initial relaxation by displaying epochs from 5260 inner orbits, approximately one orbit at 300\,AU, and normalize the CO column and poloidal field strength there\footnote{For display, we connect sampled epochs using piecewise cubic Hermite interpolation, applied in log space for quantities plotted on logarithmic axes \mbox{\citep{FritschButland1984}}.}.

The weaker-field [C\,{\sc i}]~1--0 features are established near the start of this interval. The B2.5e3 [C\,{\sc i}] spiral brightens until $\sim10,000$--12,000 orbits, while the CO spiral in B1.25e3 reaches a broad maximum near 12,000 orbits. The later peaks likely reflect the longer dynamical times of the outer disk and wind, where these large-scale spirals form. The selected emitting area grows during this interval, so the brightness trend also depends on the mask and does not imply uniform acceleration: in B2.5e3, the spiral brightens while the sampled poloidal speed decreases. In this run, the growing spiral also shifts the brightness weighting toward larger radii, likely contributing to the early decline in sampled density and poloidal field strength. Subsequent evolution is generally slower, with persistent signatures despite declining columns and emitting heights. In the four weaker-field runs, field inclinations approach $30^\circ$--$40^\circ$ and radial flow fractions $v_R/v_{\rm pol}$ approach 0.6--0.7.

After their initial development, the selected emission generally fades at late times (panel a). This decline plausibly combines mass depletion and changing flow projection, without requiring the wind to cease. By approximately 28,000 inner orbits, the annular CO column has fallen by $(1,7,10,26,70)\%$ relative to 5260 orbits in B5e4, B1e4, B5e3, B2.5e3, and B1.25e3, respectively. Lower columns reduce line opacity and can shift emitting locations downward (panel g). Meanwhile, increasing $v_R/v_{\rm pol}$ reduces the magnitude of the vertical contribution $v_z\cos i$ and increases the amplitude of the radial contribution $-v_R\sin i\sin\phi$ at fixed $v_{\rm pol}$ (Equation~\ref{eq:vlos_profile}), redistributing systemic-channel emission without an equivalent loss of material. In B2.5e3, the accompanying increase in field inclination is consistent with a more outward-directed wind. We do not separate these contributions quantitatively.

Superposed brightness variations are strongest in B5e4 and B1.25e3. The former develops a transient asymmetry across the midplane (Section~\ref{sec:Lx_asymmetry}), despite little CO-column loss. In B1.25e3, initial brightening accompanies an increase in $v_{\rm pol}$ from $\sim0.6$ to 1.5\,km\,s$^{-1}$ and less sub-Keplerian rotation; later brightness changes broadly accompany variations in speed and emitting height, while density also fluctuates. Its evolving spiral mask affects both brightness and hydro means, so individual excursions should not all be interpreted as physical wind variability.

We note that annular CO-column depletion is distinct from global disk mass loss. The local CO column also responds to radial redistribution and changes in carbon partition, without requiring gas to leave the disk. By 20,000 orbits, disk gas masses decrease by approximately $(4,10,16,24,33)\%$ in order of increasing initial field strength. Over 18,000--21,000 orbits, mean accretion rates at $R=20$\,AU and outward wind mass-loss rates measured through $r=20$\,AU are respectively $(2.1,8.1,19.1,21.3,30.7)$ and $(1.8,5.4,11.7,13.3,31.4)\times10^{-8}\,M_\odot\,\mathrm{yr}^{-1}$ (Equations~\ref{eq:mdotacc}--\ref{eq:mdotout}). The accretion rate measures radial transport within the disk. The wind rate measures outward mass flux through the $r=20$\,AU sphere and samples only part of the global wind loss, which also includes outflows launched at larger radii. Global depletion slows while radial redistribution produces surface-density rings and gaps extending to $\sim100$\,AU in the stronger-field runs. Inspection of the midplane pressure and azimuthal-velocity profiles across all fiducial runs (not shown) confirms pressure bumps accompanied by radial rotation bands consistent with zonal flows in the stronger-field runs.

In summary, the secular evolution of the disks is accompanied by accretion and wind mass loss, with the strongest-field runs losing the most disk gas. The prominent spirals in B2.5e3 and B1.25e3 brighten and then fade as the winds persist. Declining CO columns and changes in projected wind velocity can both contribute to the late fading. The stronger depletion in B1.25e3 suggests that its CO spiral may remain visible for less time than the [C\,{\sc i}]~1--0 spirals in weaker-field disks. The simulations do not establish when the spirals disappear.

\section{Brightness asymmetries and the Hall effect}\label{sec:Lx_asymmetry}

\subsection{Additional simulations}
We supplement the fiducial sequence with aligned Hall-effect runs (B2.5e3-H+ and B5e3-H+) and an anti-aligned run (B2.5e3-H$-$), and runs with tenfold higher X-ray luminosity, $L_X=10^{31}$~erg~s$^{-1}$, B2.5e3-X and B5e3-X. Asymmetries across the disk midplane are present after the initial dynamical adjustment of the disk atmosphere in B5e4, B2.5e3-H+, B5e3-H+, and B5e3-X. In B2.5e3-X, the asymmetry is confined to the first $\sim10^4$ inner orbits, so we omit that run from the analysis below.

\subsection{Results: Time-evolution of asymmetries}\label{sec:asymmetry_cvolution}
\begin{figure}
    \centering
    \includegraphics[width=\columnwidth]{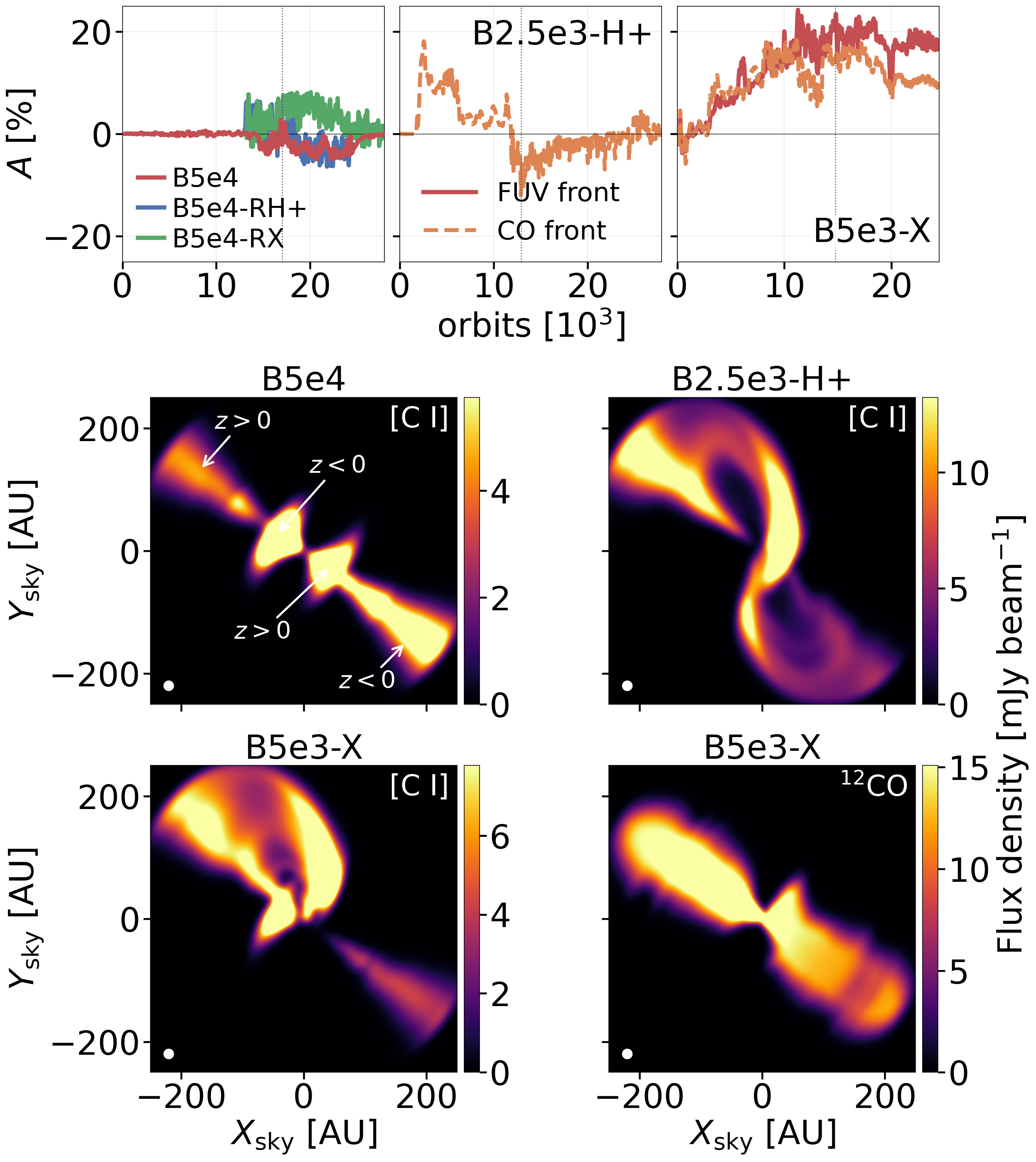}
    \caption{Asymmetries across the disk midplane in B5e4, B2.5e3-H+, and B5e3-X. Top: asymmetry of the chemical front heights, averaged over $R=70$--$280$~AU (running mean over $\sim 100 $ orbits); the top-left panel shows the FUV front of B5e4 (control) and of B5e4-RH+ and B5e4-RX, restarted at 13{,}000 orbits. The top-middle panel shows only the CO front because the FUV front in B2.5e3-H+ lies at the edge of the polar damping zone. Bottom: [C\,{\sc i}]~1--0 systemic channel maps of the three runs and the $^{12}$CO $J=2$--1 channel map of B5e3-X (lower right), at the epochs marked by the dotted lines in the top panels. Arrows in the B5e4 channel map label the disk hemisphere from which each lobe originates ($z>0$ or $z<0$).}
    \label{fig:asymmetry_summary}
\end{figure}

Figure~\ref{fig:asymmetry_summary} compares B5e4 and its 13,000-orbit restarts B5e4-RH+\footnote{The Hall runs use the HLL Riemann solver instead of HLLD. B5e4-HLL evolves very similarly to B5e4, so the differences discussed here arise from the Hall term rather than from the solver.} and B5e4-RX, B2.5e3-H+, and B5e3-X. We quantify the asymmetry in each chemical front as $A=(h_+-h_-)/(h_++h_-)$, where $h_+$ and $h_-$ are its absolute heights above and below the midplane, respectively. Positive $A$ indicates that the front extends farther from the midplane in the upper hemisphere.

B5e4 becomes asymmetric at $\sim14,500$ orbits: its upper FUV front lies closer to the midplane, with $A\approx-3$ to $-5\%$ over $R=70$--280~AU until $\sim25,000$ orbits, before symmetry returns by $\sim28,000$. The upper wind becomes less dense, first at $R\lesssim70$~AU and then farther out, while its thermal band (Section \ref{sec:wind_thermal_effects}) becomes hotter and more extended. B5e4-RH+ and B5e4-RX also develop asymmetries: B5e4-RH+ gives a similar FUV-front contrast ($A\approx-3\%$) but a denser upper wind, whereas B5e4-RX reverses and increases the front contrast ($A\approx+3$ to $+5\%$; Figure~\ref{fig:asymmetry_summary}, top left), until it fades after $\sim23{,}000$ orbits while the upper wind stays less dense. 

In B2.5e3-H+, the CO-front asymmetry appears soon after Hall activation (at 477 inner orbits), initially at $A\approx+10$--$15\%$. It weakens after $\sim6000$ orbits, reverses at $\sim12,000$, reaches $-12\%$ near 12,900 orbits, and then declines. Its FUV front lies at the polar damping-zone edge and is not informative. The Hall-free fiducial B2.5e3 stays within $|A|\leq3\%$. In B2.5e3-H$-$, the upper wind is 10--40\% less dense than the lower wind at $R\approx30$--80~AU after $\sim15,000$ orbits. Despite this, the chemical fronts remain nearly symmetric ($|A|\lesssim2\%$), and the synthetic [C\,{\sc i}]~1--0 channel maps are only slightly fainter than those of the fiducial run (not shown). B5e4-RH$-$ follows the asymmetry episode of the fiducial run, but has not returned to symmetry by 28,000 orbits.

In B5e3-X, both fronts extend farther above the midplane after $\sim3000$ orbits, reaching $A\approx+17$--$20\%$ (FUV) and $+10$--$16\%$ (CO) beyond $10^4$ orbits, and the asymmetry persists throughout the simulation. The upper wind is 75--80\% denser, with little change since $\sim12,500$ orbits. Its fiducial control B5e3 stays within $|A|\lesssim3\%$.

\begin{figure*}
    \centering
    \includegraphics[width=0.9\textwidth]{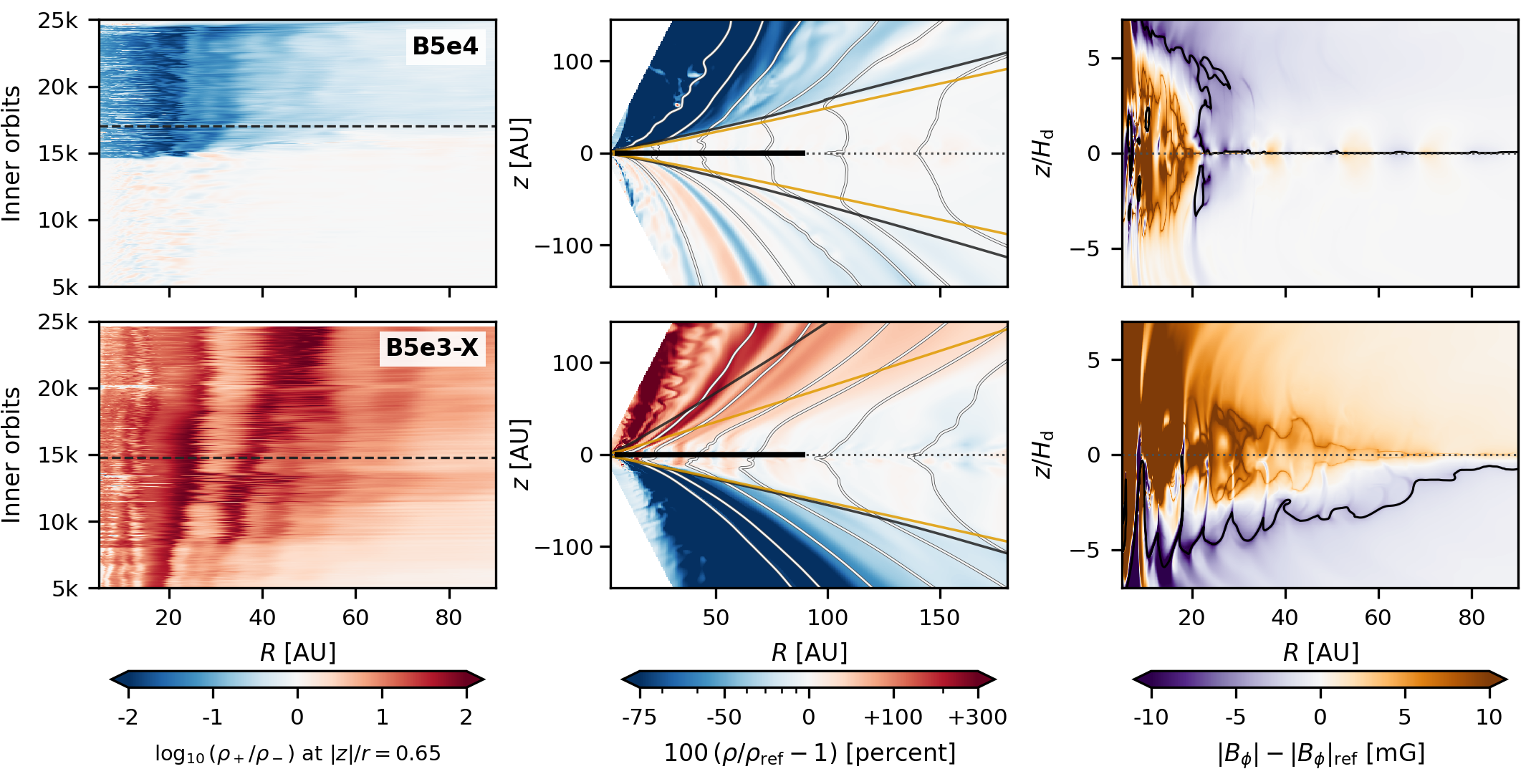}
    \caption{Density and magnetic-field asymmetries in B5e4 (top) and
    B5e3-X (bottom). Left panels show the logarithm of the density ratio
    $\rho_+/\rho_-$ between the upper and lower hemispheres at $|z|/r=0.65$
    as a function of radius and time.
    Horizontal dashed lines mark the snapshot epochs (17,000 and 14,770
    inner orbits, respectively), matching the channel maps in
    Figure~\ref{fig:asymmetry_summary}. Middle panels show the percent
    density difference $100(\rho/\rho_{\rm ref}-1)$.
    Thin black and gold curves mark the FUV and CO fronts,
    respectively. Thin white curves trace the poloidal magnetic field from the
    same set of midplane radii in both runs.
    Right panels show the toroidal field-strength residual
    $|B_\phi|-|B_\phi|_{\rm ref}$. The reference density $\rho_{\rm ref}$
    is the mean of $\rho(R,+|z|)$ and $\rho(R,-|z|)$. The reference field
    strength $|B_\phi|_{\rm ref}$ is the mean of $|B_\phi(R,+|z|)|$ and
    $|B_\phi(R,-|z|)|$. Both references use B5e4 at 13,000 inner orbits
    for the top row and fiducial B5e3 at 14,770 inner orbits for the
    bottom row. Dotted lines mark the midplane in the middle and right
    panels. The thick solid segment in each middle panel marks the
    radial range shown in the left and right panels ($5\leq R\leq90$~AU).
    The solid black contour in the right panels marks
    $B_\phi=0$ in each snapshot.}
    \label{fig:asymmetry_density_field}
\end{figure*}

\subsection{Results: Channel map asymmetries}
The [C\,{\sc i}]~1--0 maps at the selected epochs are strongly lopsided
(Figure~\ref{fig:asymmetry_summary}), unlike the nearly point-symmetric
fiducial maps (Figure~\ref{fig:channelmaps_beta}). In B5e4, projection
places the lower layer in the upper-left inner lobe and the lower-right
outer lobe. The upper layer produces the lower-right inner lobe and
the upper-left outer lobe (Section~\ref{sec:betavar}). Both lobes from
$z<0$ are brighter than their respective counterparts from $z>0$.
Of the two lobes from $z>0$, the inner one is brighter. At this epoch the upper
FUV front lies closer to the midplane. The FUV-front contrast develops around 14,500
inner orbits and fades after about 25,000 inner orbits, with the channel
maps returning to near symmetry (Section~\ref{sec:asymmetry_cvolution}).
In B2.5e3-H+, the outer emission is brighter toward the upper left, where
the upper layer projects. In this run the upper CO front lies closer to the midplane.
These contrasts trace the thin [C\,{\sc i}]-emitting layer between the FUV
and CO fronts at the wind base.

B5e3-X shows the strongest [C\,{\sc i}] brightness asymmetry among the maps in Figure~\ref{fig:asymmetry_summary}. Rather than a clearly separated upper-left inner lobe, its [C\,{\sc i}]~1--0 emission forms a spiral-like arc extending sideways from the minor-axis region and curving back toward the upper-left outer emission. At the shown epoch (14,770 orbits), the two half-planes separated by the projected major axis have a total [C\,{\sc i}] flux ratio of $\approx5$ within 300~AU, favouring the upper-left half. This projected contrast does not directly measure the luminosity ratio between disk hemispheres because the wind distorts the emission into an arc and breaks the simple hemisphere assignment based on the inner and outer lobes. Its CO map remains much more symmetric but develops a small partial spiral absent from the fiducial run.

\subsection{Asymmetries in previous studies}
Earlier global non-ideal MHD simulations also exhibit vertical symmetry
breaking. \citet{Bethune2017} found that noise can select the disk surface
toward which the $B_\phi$-reversal current sheet migrates, with the wind
launched mainly from the other surface. \citet{bai2017} found asymmetric
winds and long-lived patches of alternating $B_\phi$ associated with Hall
amplification.

Figure~\ref{fig:asymmetry_density_field} compares B5e4 and B5e3-X.
The left column tracks the density contrast across the midplane over time, the
middle column shows meridional density residuals, chemical fronts, and
poloidal field lines,
and the right column shows toroidal field-strength residuals, with a
solid black contour at the field reversal ($B_\phi=0$). The snapshots
match the epochs of the channel maps in
Figure~\ref{fig:asymmetry_summary}. The current sheet shifts toward $z>0$
at $R\lesssim30$~AU in B5e4 and toward $z<0$ at $R\lesssim60$~AU in B5e3-X.
In B5e3-X, for example, the field line crossing the midplane at
$R=68$~AU passes through $R\simeq74$~AU at $z=+20$~AU and
$R\simeq64$~AU at $z=-20$~AU (middle column).
The hemisphere toward which the sheet shifts has a lower wind density
(middle column). Relative to the reference, the toroidal field weakens
mainly above the midplane in B5e4. In B5e3-X it strengthens above the
midplane and weakens below it (right column). At $R=20$~AU and
$|z|=6H_{\rm d}$, for example, $|B_\phi|$ is lower on that side by
a factor of about 2--3.

In both runs the displacement is partial and confined to the inner disk.
In B5e4 the sheet later returns to the midplane.
Enhanced X-ray ionization may help sustain an existing wind
asymmetry by modifying magnetic coupling near the wind base, although
the mechanism that initiates the asymmetry remains unclear.
In the aligned Hall
runs B2.5e3-H+ and B5e3-H+, the sheet stays at the midplane. Long-lived
bands of alternating density contrast at $R\approx40$--60~AU in these
runs resemble the Hall-induced patches of \citet{bai2017}.

Finally, we note that a separate near-/far-side brightness contrast occurs in all optically thick CO maps, including weak-field runs (Figure~\ref{fig:channelmaps_beta}). Elevated emission in an axisymmetric, circularly rotating disk already produces this contrast through projection, strengthened by opacity and vertical temperature gradients \citep{Rosenfeld2013}. The optically thin [C\,{\sc i}]~1--0 maps lack this optical-depth asymmetry, distinct from the vertical contrasts above.

\section{Thermal imprints of the wind}
\label{sec:wind_thermal_effects}

\subsection{Results: High altitude thermal bands}\label{sec:thermal_bands}

Wind-induced temperature changes can alter line brightness. The most conspicuous thermal feature in
all simulations is a pair of hot bands bordering the fast poloidal outflow. The bands appear as hot streaks flanking the polar region in the bottom-row $R$--$z$ temperature maps of Figures~\ref{fig:channelmaps_beta} and \ref{fig:channelmaps_sigfuv}. They form at the boundary between the fast outflow and the slowly moving gas below it, where the poloidal shear across the flow, $S=|(\hat{\boldsymbol{n}}\cdot\nabla)\,\boldsymbol{v}_{\rm pol}|/\Omega_K$, peaks; here $\boldsymbol{v}_{\rm pol}=(v_R,v_z)$ and $\hat{\boldsymbol{n}}$ is the unit vector perpendicular to $\boldsymbol{v}_{\rm pol}$ in the $R$--$z$ plane. We checked (not shown) that at $R\le10$\,AU, the temperature maximum, the shear maximum and the base of the outflow coincide to within $\Delta(|z|/R)\approx0.1$. Farther out, the bands lie above the local shear layer, as expected if the outflow carries warm gas outward from smaller radii.

The bands reach several thousand kelvin inside 10\,AU, with temperatures of $5{,}000$--$17{,}000$~K in B1.25e3. Their radial extent does not increase monotonically with field strength: the B2.5e3 band remains near $2{,}000$~K out to $R\sim50$\,AU, whereas the B1.25e3 band cools more rapidly. At larger radii the hot bands remain at $|z|/R\gtrsim1$, largely above the line-emitting layers, and have little effect on the synthetic observations. A hot polar region also appears in the strong-field model of \citet[][their Figure~1]{Hu2025}, who associate it with enhanced MHD heating in low-density, strongly magnetized gas.

A time-averaged energy-budget reconstruction (not shown) indicates that ambipolar heating is insufficient to sustain the bands, while $P\,dV$ work is predominantly cooling. Numerical dissipation in the poorly resolved shear layer may supply the missing heat. Thus, although the bands recur across the simulation suite, their peak temperatures remain uncertain because the heating mechanism has not been established.

\subsection{Results: Midplane current layer}\label{sec:current_layer}
The horizontal-field reversal near the midplane forms a thin current layer heated by ambipolar diffusion (Figure~\ref{fig:poloidal_b_lic}), as also reported by \citet{Mori2025}. In the two strongest-field runs it produces bright $^{12}$CO stripes where the $\tau_\nu=1$ surface crosses the layer (Figure~\ref{fig:channelmaps_beta}). Intensity maxima lie within $\approx1$ and $\approx10$~AU of the $B_\phi$ reversal for B2.5e3 and B1.25e3, respectively. Temperatures reach $\approx23$--$36$~K in the former, above the local thermal-relaxation target $T_{\mathrm{eq}}\approx14$~K (Section~\ref{sec:temperature}), and $\approx150$--$190$~K in the latter. 
The B2.5e3 layer also produces a narrow streak extending roughly perpendicular to the upper Keplerian lobe.

The single midplane stripe persists in B2.5e3, but weakens at late times in B1.25e3: between 18,000 and 24,000 inner orbits, heating at $R\approx285$~AU drops by a factor of $\sim13$ and the temperature excess drops from $\approx130$ to $\approx26$~K, although the field reversal remains a single midplane layer. Several weaker stripes then trace layers at $|z|\approx25$--$50$~AU, heated to $\approx10$--$15$~K above $T_{\mathrm{eq}}$ by comparable compressional and ambipolar heating. The stripes lie where the near-side $\tau_\nu=1$ surface wraps around the outer rim of the optically thick CO disk and crosses the cold midplane (Section~\ref{sec:betavar}), which makes the heated layer stand out. Replacing the outer CO cut at $r=290$~AU by a smooth exponential decline preserves this cold crossing, which then moves inward with the edge, and truncating CO at $270$--$295$~AU preserves the stripes: the outer edge controls where the layer is exposed, not the heated structure itself.

Optically thick CO is sensitive to modest temperature excesses: raising the temperature from 22 to 32~K increases the $J=2$--1 Planck function by $\sim60\%$. The stripes could therefore reveal a locally dissipative accretion layer even without a CO wind spiral, as in B2.5e3. In our models the dissipation is ambipolar heating of the accretion-carrying current; whether nonmagnetic processes could produce a comparable warm midplane layer remains to be tested.

\section{Discussion}\label{sec:discussion}

Our simulation results presented above show that magnetized disk winds can produce spiral-shaped channel-map features and distorted Moment~1 patterns, most prominently in [C\,{\sc i}]~1--0 at intermediate field strengths and in $^{12}$CO only in our strongest-field model. Wind motions also fill in the centers and broaden the wings of integrated line profiles, while heated accretion layers and asymmetries across the disk midplane produce additional channel-map signatures (Sections~\ref{sec:wind_thermal_effects} and \ref{sec:Lx_asymmetry}). Their visibility depends on chemical stratification and secular evolution as well as wind strength. Below, we compare these results with previous models and existing observations, assess the detectability of the predicted signatures, and discuss promising strategies for future observations.

\subsection{Comparison with \texorpdfstring{\citeauthor{Gressel2020}}{Gressel et al.}}
\label{sec:gressel_comparison}

The synthetic observations of \citet{Gressel2020} are best compared with our line profiles, since they present disk-integrated spectra and moment maps but no channel maps. Their [C\,{\sc i}]~1--0 line at $492$~GHz is the transition we model. In their magnetically driven outflow model ($\beta_{\rm p}=10^4$) the [C\,{\sc i}] profile is blueshifted at most inclinations, i.e.\ skewed toward velocities approaching the observer, since the line traces the outflowing gas, and its double peak is almost washed out, whereas their weak-field model ($\beta_{\rm p}=10^8$) retains a symmetric profile, with two peaks at higher inclinations.

Our [C\,{\sc i}] profiles (Section \ref{sec:lineprofiles}) show a weaker change in line shape with increasing field strength: from B5e4 to B2.5e3 the line center fills in (ratio $0.57$ to $0.77$) and the wings broaden, but the horns persist. The profiles also remain symmetric, with intensity-weighted mean velocities within $0.03\,\mathrm{km\,s^{-1}}$ of the systemic velocity in all runs with detectable [C\,{\sc i}]. The [C\,{\sc i}] line of B1.25e3 is far too faint to be observed (Section~\ref{sec:obs_profiles}).

At nearly the same inclination ($45^\circ$ in their
Figure~15 and $47.5^\circ$ here), their strong-field profile is much
more strongly blueshifted and its rotational horns are much less
distinct. One possible explanation is that fast inner-wind gas
supplies a larger fraction of the [C\,{\sc i}] flux in their model,
whose domain ends at $22.5$~au. In our models, emission from larger
radii, where rotation remains important, may dilute the fast-wind
contribution. This could explain why our horns persist. The net
blueshift in their model also requires the approaching emission to
outweigh the receding emission in the flux-weighted mean velocity.

\subsection{Comparison with \texorpdfstring{\citeauthor{Hu2025}}{Hu et al.}}
\label{sec:hu_comparison}

\citet{Hu2025} find prominent $^{12}$CO and [C\,{\sc i}]~1--0 loops in their ``strongB'' model ($\beta_0=10^4$) and subtler wind signatures in ``weakB'' ($\beta_0=10^5$). In our sequence, B5e4 remains essentially hydrodynamic, clear [C\,{\sc i}] wind spirals appear at $\beta_0$ of a few thousand, and prominent $^{12}$CO spirals appear only in B1.25e3.

The nominal $\beta_0$ values are not directly comparable; we instead compare the initial midplane $\beta$ at 100~au. Hu et al. report $\beta(100\,{\rm au})=2.9\times10^3$ and $2.9\times10^4$ for ``strongB'' and ``weakB''. In our initial midplane, $P$ and $B^2$ share the same radial power law, but $P$ has an exponential taper, giving $\beta(R)\simeq\beta_0\exp[-(R-1\,{\rm au})/150\,{\rm au}]$ and hence $\beta(100\,{\rm au})\simeq0.52\beta_0$. At fixed nominal $\beta_0$, Hu et al.'s $\beta$ at 100~au is thus smaller by a factor of 1.8; ``strongB'' is close to B5e3. This can account for part of the offset.

The remaining difference in the field strength at which prominent
$^{12}$CO wind features appear may reflect differences in wind loading
and magnetic coupling.
Hu et al.'s more strongly bent initial poloidal field ($m=0.5$ versus 1) can favor magnetocentrifugal loading. Their nonequilibrium thermochemistry evolves ionization, diffusivities, heating, and cooling with the flow, whereas we use thermal relaxation and simplified ionization. Isolating these effects would require comparing the evolved field, gas pressure, and Elsasser numbers in the line-forming regions.

Their additional stellar 300~eV XUV component drives photoevaporation, increases the ``weakB-XUV'' mass-loss rate, and changes the C/CO distribution.
It is not required for the magnetic loops: ``strongB'' and ``strongB-XUV'' have similar wind mass-loss rates, and the purely photoevaporative model lacks the characteristic $^{12}$CO loops.

We tested the sensitivity to the coronal target temperature by
setting it to 2.25 times the fiducial value in B2.5e3-hot and 0.75 times the fiducial value in B1.25e3-cool. In
both simulations, the systemic-channel morphology of both tracers evolves
similarly to that in the fiducial runs across the sampled epochs. In a quantitative
comparison around 25,000 inner orbits, B2.5e3-hot has about 2\% less
systemic-channel flux in $^{12}$CO and 8\% less in [C\,{\sc i}] than B2.5e3.
At the end of the simulation, B1.25e3-cool retains the two-armed
systemic-channel $^{12}$CO spiral, with broader, more diffuse emission
around the arms than in the fiducial B1.25e3 run (maps not shown).
The role of other effects of coupled thermochemistry remains open.

Tracer visibility also depends on the sharpness of our post-processed chemical fronts and on shielding by the inner radial damping zone (Section~\ref{sec:front_uncertainties}). Changing that shielding by a factor of two shifts the switch from [C\,{\sc i}]~1--0 to $^{12}$CO wind spirals by about a factor of two in $\beta_0$, comparable to the aforementioned normalization offset.
Hu et al.'s 10~au inner boundary could likewise affect irradiation and the C/CO distribution, but testing its role requires a controlled comparison of the inner-boundary radiation treatment.

\subsection{Observational Constraints}\label{sec:obs_constraints}

\subsubsection{Signal-to-noise estimates}\label{sec:obs_snr}

We estimate signal-to-noise ratios (S/N) for the noise-free synthetic products assuming Gaussian noise, independent between beams and channels, with rms $\sigma_{\rm beam}$ in Jy\,beam$^{-1}$ per channel. The ray-traced channel intensities (Section~\ref{sec:channel}) are averaged over the channel width.
Line profiles integrate the intensity over pixel solid angles.

Signals add linearly, and independent noise adds in quadrature. The resulting S/N for a channel map, an aperture-integrated profile in channel $j$, and a Moment~0 map is
\begin{align}
\mathrm{S/N}_{\rm chan}&=\frac{\bar I^{\rm beam}_{j,\ell}}{\sigma_{\rm beam}},\label{eq:snr_chan}\\
\mathrm{S/N}_{\rm prof,\,j}&=\frac{\sum_{\ell=1}^{N_{\rm beam}}\bar I^{\rm beam}_{j,\ell}}{\sigma_{\rm beam}\sqrt{N_{\rm beam}}},\label{eq:snr_prof}\\
\mathrm{S/N}_{M_0}&=\frac{\sum_j\bar I^{\rm beam}_{j,\ell}}{\sigma_{\rm beam}\sqrt{M}},\label{eq:snr_m0}
\end{align}
where $\bar I^{\rm beam}_{j,\ell}$ is the beam-convolved, unit-converted form of $\bar I_j$ in spatial beam $\ell$. As in Equations~\ref{eq:mom0}--\ref{eq:mom1}, $j$ indexes velocity channels; the Moment~0 sum runs over $M$ channels at fixed $\ell$. The common channel width cancels from the Moment~0 S/N.

For profiles, the aperture encloses the full simulation domain, with $R_{\rm ap}=300$~AU and
\begin{equation}\label{eq:snr_nbeam}
N_{\rm beam}=\frac{\pi\,(R_{\rm ap}/d)^2}{1.133\,\theta_{\rm maj}\theta_{\rm min}}.
\end{equation}
Here $R_{\rm ap}$ is in AU, $d$ in pc, and the beam FWHM widths $\theta_{\rm maj}$ and $\theta_{\rm min}$ in arcseconds. At $d=158$~pc the aperture area is $11.3\,\mathrm{arcsec}^2$. For Moment~0 we sum the full adaptive velocity range, using $M=101$ or $51$ channels of width $\Delta v=0.2\,\mathrm{km\,s^{-1}}$ (Section~\ref{sec:moments}). Restricting the sum to emission-bearing channels would improve the S/N. Useful Moment~1 velocities require a Moment~0 S/N of at least a few in the same beam.

We adopt a detection threshold of $\mathrm{S/N}=3$. With noise scaling as $t^{-1/2}$, an observation of duration $t_{\rm obs}$ requires
\begin{equation}\label{eq:snr_time}
t_{\rm det}=t_{\rm obs}\left(\frac{3}{\mathrm{S/N}}\right)^2
\end{equation}
to reach this threshold. These order-of-magnitude estimates depend on the assumed carbon abundance and neglect correlated noise, continuum subtraction, foreground absorption, and potential gains from matched filtering or stacking.

\subsubsection{Noise levels}\label{sec:obs_noise}

We adopt two noise references for [C\,{\sc i}]~1--0. The first is the archival ALMA Band~8 observation of the [C\,{\sc i}] line in IM~Lup \citep{Law2023}: 9~min on source, a beam of $0.41''\times0.35''$ and an rms of $65\,\mathrm{mJy\,beam^{-1}}$ per $0.15\,\mathrm{km\,s^{-1}}$ channel, which gives $\sigma_{\rm beam}=56\,\mathrm{mJy\,beam^{-1}}$ for our $0.2\,\mathrm{km\,s^{-1}}$ channels and $N_{\rm beam}=70$.

Our second reference is a deep but feasible [C\,{\sc i}]~1--0 observation with $\sigma_{\rm beam}=10\,\mathrm{mJy\,beam^{-1}}$ per $0.2\,\mathrm{km\,s^{-1}}$ channel, which requires about 3~h on source in Band~8 according to the ALMA Sensitivity Calculator\footnote{\url{https://almascience.eso.org/proposing/sensitivity-calculator}}. For comparison, \citet{Urbina2024} reached $22\,\mathrm{mJy\,beam^{-1}}$ per $0.3\,\mathrm{km\,s^{-1}}$ channel for HD~163296. We evaluate it for a $0.3''$ beam ($N_{\rm beam}=111$), which provides the best surface-brightness sensitivity for faint, extended [C\,{\sc i}] emission, and for a $0.1''$ beam ($N_{\rm beam}\approx1000$; ``hi-res'' in Table~\ref{tab:snr}).

Although the $^{12}$CO and [C\,{\sc i}]~1--0 channel maps have comparable specific intensities (Section~\ref{sec:channel}), the existing $^{12}$CO data of IM~Lup are far deeper. With the noise of the MAPS $^{12}$CO $J=2$--1 images ($1.05\,\mathrm{mJy\,beam^{-1}}$ per $0.2\,\mathrm{km\,s^{-1}}$ channel at $0.15''$; \citealt{Oberg2021}), the systemic $^{12}$CO channel map reaches $\mathrm{S/N}\approx29$--$37$ in all runs, compared with $2.8$--$3.3$ for [C\,{\sc i}] at the archival IM~Lup depth. Sensitive, spatially resolved $^{12}$CO data are available beyond MAPS, including the $^{12}$CO $J=3$--2 maps of 15 disks from exoALMA \citep{teague2025}. Spatially resolved [C\,{\sc i}]~1--0 observations are much less common \citep{Law2023,Urbina2024}, limiting current tests of the predicted [C\,{\sc i}] wind signatures. We therefore focus the sensitivity analysis on [C\,{\sc i}].

\subsubsection{Results: Channel maps}\label{sec:obs_channel}

Table~\ref{tab:snr} quotes the S/N at the 95th percentile of beam intensities among emitting map positions, representing a bright region rather than the single brightest spot. We evaluate the systemic channel (Figure~\ref{fig:channelmaps_beta}) and the brighter member of each pair at $\pm0.6$ and $\pm1.2\,\mathrm{km\,s^{-1}}$ (Figure \ref{fig:channelmaps_vel}).

For the deeper Band~8 setup at $0.3''$, all sampled channels are readily detected except in the [C\,{\sc i}]~1--0-faint B1.25e3 run, with B5e3 the brightest. 

At the archival IM~Lup depth, all sampled channels of B5e3 and the offset channels of B2.5e3 reach $\mathrm{S/N}=3$. The remaining channels (the systemic channels of B2.5e3 and B1e4, and the $\pm0.6\,\mathrm{km\,s^{-1}}$ channel of B1e4) reach $\mathrm{S/N}\approx2.8$--$3.0$ and would cross the threshold with about one additional minute on source (Equation~\ref{eq:snr_time}).

For the deeper Band~8 setup at $0.1''$, none of the channel maps is detected. Reaching $\mathrm{S/N}=3$ requires about 6--11~h for the spiral-producing runs and 7--13~h for B1e4. These estimates put a targeted ALMA test in a well-chosen disk within reach of an integration of order 10~h on source. 

The B1.25e3 [C\,{\sc i}]~1--0 maps remain undetectable under all three noise prescriptions. At this field strength, however, the wind is evident in $^{12}$CO, which shows a systemic-channel spiral (Figure~\ref{fig:channelmaps_vel}) and a twisted Moment~1 pattern (Figure~\ref{fig:12co_moments_beta}), and the existing $^{12}$CO data of IM~Lup are deep enough to detect it (Section~\ref{sec:obs_noise}).

\subsubsection{Results: Moment maps}\label{sec:obs_moments}

We use the Moment~0 S/N to assess whether the emission supports useful Moment~1 measurements in Figures~\ref{fig:12co_moments_beta} and \ref{fig:ci_moments_beta}. Integrating over channels improves detectability, but a formal Moment~0 detection alone does not ensure recognizable velocity perturbations (Section~\ref{sec:obs_spirals}).

For the deeper Band~8 setup at $0.3''$, the [C\,{\sc i}]~1--0 Moment~0 maps are detected with ample margin (Table~\ref{tab:snr}). At the archival IM~Lup depth, the three models with measurable Moment~0 emission reach $\mathrm{S/N}\approx5.5$--$8.6$ in bright regions. For the deeper setup at $0.1''$, B1e4 and B5e3 reach $\mathrm{S/N}\approx3.1$ and $3.8$, respectively. B2.5e3 reaches $\mathrm{S/N}\approx2.4$ and would require about $4.7$~h on source in total to reach $\mathrm{S/N}=3$. The B1.25e3 [C\,{\sc i}] emission yields no usable map.

\subsubsection{Results: Line profiles}\label{sec:obs_profiles}

Measuring the shape of the [C\,{\sc i}]~1--0 line requires sensitivity across the line core, including the central dip and both horns. We use the 21 channels centered from $-2$ to $+2\,\mathrm{km\,s^{-1}}$ relative to systemic. The S/N of the summed core flux is $\sum_j \mathrm{S/N}_{\rm prof,\,j}/\sqrt{21}$ under our assumption of independent channel noise (Equation~\ref{eq:snr_prof}). We also report the lowest per-channel S/N in this interval to show how well the full core is sampled (Table~\ref{tab:snr}).

At the archival IM~Lup depth, B5e3 and B2.5e3 reach $\mathrm{S/N}\geq3$ in all 21 core channels, and B5e4 and B1e4 reach it in 19 of 21. With the deeper Band~8 setup, all four runs reach that threshold across the core at both resolutions. B1.25e3 remains undetectable even after summing the core flux. These estimates indicate the precision of the measured profiles. As shown in Section~\ref{sec:lineprofiles_turbulence}, coherent winds and turbulence can produce similar integrated line shapes.

\begin{table*}
    \centering
    \small
    \caption{[C\,{\sc i}]~1--0 signal-to-noise ratios for a 300~AU aperture at 158~pc using the noise prescriptions defined in the text. Line profiles use the 21 channels centered within $\pm2\,\mathrm{km\,s^{-1}}$ of systemic velocity. We give the S/N of their summed flux and the minimum per-channel S/N (Equation~\ref{eq:snr_prof}). Channel map: $\mathrm{S/N}_{\rm chan}$ (Eq.~\ref{eq:snr_chan}) for $0.2\,\mathrm{km\,s^{-1}}$ channels, selecting the brighter of $\pm v$ for $|v|>0$. Channel-map and Moment~0 S/N use the 95th-percentile beam. The Moment~0 calculation (Equation~\ref{eq:snr_m0}) uses snapshots at 27,990 inner orbits and sums 51 channels in B1e4 and B5e3 and 101 in B2.5e3. The IM~Lup, deep, and hi-res beams are $0.41''\times0.35''$, $0.3''$, and $0.1''$, respectively. The B1.25e3 emission is too faint for usable moment or channel maps.}
    \label{tab:snr}
    \begin{tabular}{llrrrr}
    \hline
    Quantity & Noise & B1e4 & B5e3 & B2.5e3 & B1.25e3 \\
    \hline
    Line profile, summed core S/N & IM~Lup & 26.8 & 33.5 & 30.8 & 0.0030 \\
     & deep (hi-res) & 119 (40) & 149 (50) & 137 (46) & 0.013 (0.0044) \\
    Line profile, minimum channel S/N in core & IM~Lup & 2.50 & 3.24 & 3.06 & 0.00065 \\
     & deep (hi-res) & 11.1 (3.7) & 14.4 (4.8) & 13.6 (4.5) & 0.0029 (0.0010) \\
    \hline
    Channel map, $v=0$ & IM~Lup & 2.8 & 3.3 & 3.0 & N/A \\
     & deep (hi-res) & 11 (1.4) & 13 (1.7) & 11 (1.5) & N/A \\
    Channel map, $|v|=0.6\,\mathrm{km\,s^{-1}}$ & IM~Lup & 3.0 & 3.6 & 3.4 & N/A \\
     & deep (hi-res) & 11 (1.6) & 14 (1.9) & 13 (1.7) & N/A \\
    Channel map, $|v|=1.2\,\mathrm{km\,s^{-1}}$ & IM~Lup & 4.2 & 4.7 & 4.0 & N/A \\
     & deep (hi-res) & 15 (2.0) & 17 (2.2) & 15 (2.0) & N/A \\
    \hline
    Moment 0 & IM~Lup & 6.86 & 8.59 & 5.49 & N/A \\
     & deep (hi-res) & 25.25 (3.11) & 30.89 (3.77) & 19.67 (2.40) & N/A \\
    \hline
    \end{tabular}
\end{table*}

\subsubsection{Visibility of spirals and asymmetries}\label{sec:obs_spirals}

In Moment~1 maps, recognizing [C\,{\sc i}]~1--0 wind spirals
requires their $\sim0.2\,\mathrm{km\,s^{-1}}$ centroid shifts relative to
smooth rotation to exceed the centroid uncertainty in the same beam.
The deeper Band~8 setup meets this condition at $0.3''$. At the archival
IM~Lup depth, the velocity-integrated emission would be detectable but
the centroids would be too uncertain to recover the spiral shifts.
Increasing the beam from $0.1''$ to $0.3''$ retains about two thirds of
the centroid shift while increasing the beam area ninefold, favoring
the coarser beam for detection in Moment~1.

\begin{figure}
    \centering
    \includegraphics[width=\columnwidth]{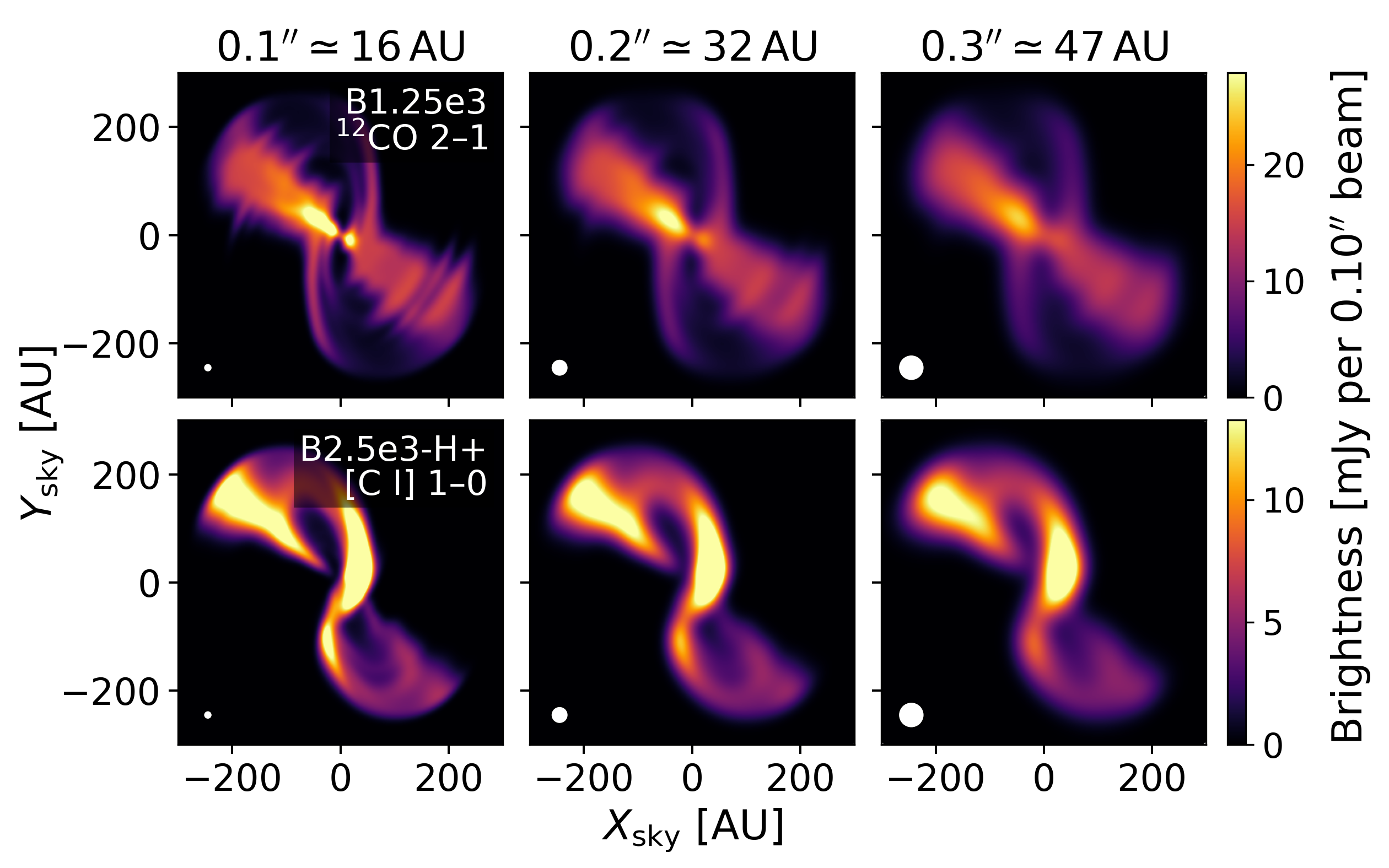}
    \caption{Effect of angular resolution on systemic-velocity
    channel maps of $^{12}$CO $J=2$--1 in B1.25e3 (top) and
    [C\,{\sc i}]~1--0 in B2.5e3-H+ (bottom). Columns show circular
    Gaussian beams of $0.10''$, $0.20''$, and $0.30''$ FWHM from left
    to right. Each row uses a fixed brightness scale expressed in
    mJy per $0.10''$ reference beam.}
    \label{fig:beam_smear}
\end{figure}

Figure~\ref{fig:beam_smear} illustrates how beam smearing changes
the morphology in individual systemic-velocity channel maps. In the
$^{12}$CO map of B1.25e3, resolving the heated-current-layer stripes
requires beams of $\lesssim0.1''$ (Section~\ref{sec:wind_thermal_effects}).
The spirals remain visible at coarser resolution.

In the [C\,{\sc i}]~1--0 map of B2.5e3-H+ (Figure~\ref{fig:beam_smear},
bottom row), the narrow arcs blur as the beam grows from $0.10''$ to
$0.30''$, while the large-scale brightness asymmetry remains visible.
The other maps in Figure~\ref{fig:asymmetry_summary} likewise retain their
brightness asymmetries at $0.30''$.

\subsection{Comparison with existing observations}

\subsubsection{\texorpdfstring{$^{12}$CO}{12CO} observations}

The exoALMA $^{12}$CO channel maps \citep{pinte2025} show arcs and
localized velocity kinks, mostly attributed to planets, companions or
instabilities, but no spirals like those in B1.25e3.
Some maps show emission extending sideways from the Keplerian lobes
or between the upper and lower surfaces. Similar extensions arise
where our emitting layers enter the outflow
(Figures~\ref{fig:channelmaps_beta} and \ref{fig:channelmaps_sigfuv}),
but identifying winds requires source-specific modelling.

The lack of $^{12}$CO spirals agrees with most of our parameter range:
they appear only in B1.25e3, while weaker-field
$^{12}$CO maps remain nearly Keplerian even when [C\,{\sc i}]~1--0, unobserved
by exoALMA, reveals a wind. One possibility is that the net
vertical fields in these disks are too weak to produce prominent
$^{12}$CO spirals (Section~\ref{sec:obs_magnetic_constraints}). At still
weaker field strengths, [C\,{\sc i}]~1--0 spirals may also be absent
(Section~\ref{sec:obs_ci_comparison}). For example, the stellar accretion
rate of IM~Lup is $\sim10^{-8}\,M_\odot\,\mathrm{yr}^{-1}$
\citep{Alcala2017LupusAccretion}, of the same order as the rate through
20~AU in our weakest-field run, B5e4
($2.1\times10^{-8}\,M_\odot\,\mathrm{yr}^{-1}$), which shows no
prominent spirals.

Alternatively, grain growth and settling may deplete atmospheric small
grains, allowing deeper FUV penetration (larger $\Sigma_{\rm FUV}$).
Both chemical fronts then move into slower, rotation-dominated gas,
erasing the [C\,{\sc i}]~1--0 spiral (Section~\ref{sec:fuv}).
The strongest-field $^{12}$CO spiral should likewise disappear:
moving only the CO front to $0.12\,{\rm g\,cm^{-2}}$ already removes it,
at a smaller column than the $0.18\,{\rm g\,cm^{-2}}$ reached at
$\Sigma_{\rm FUV}=0.06\,{\rm g\,cm^{-2}}$ with our fiducial
$\Sigma_{\rm CO}/\Sigma_{\rm FUV}=3$.
\citet{Rich2021DustHeights} found that the small-grain scattering
surface lies below the $^{12}$CO emitting surface beyond about 100~AU
in IM~Lup and HD~163296. Comparing scattered-light and carbon-line
emitting surfaces in the same disks could test whether spiral visibility
tracks the vertical distribution of small grains.

\subsubsection{\texorpdfstring{[C\,{\sc i}]~1--0}{[C I] 1--0} observations}\label{sec:obs_ci_comparison}

Existing [C\,{\sc i}]~1--0 surveys primarily provide disk-integrated
spectra \citep{Kama2016CISurvey,Pascucci2023CISurvey}. Resolved ALMA maps
are available for individual disks \citep[e.g.,][]{Booth2023HD169142,Temmink2023HD142527}.
Observations combining the angular resolution and channel sensitivity
needed to test the predicted spirals remain scarce. The 9-minute archival
IM~Lup observation of \citet{Law2023} shows no localized deviations
or wind signatures, motivating deeper observations.
At the archival IM~Lup depth, the synthetic velocity-integrated
[C\,{\sc i}]~1--0 emission would be detectable in bright regions
(Moment~0 $\mathrm{S/N}\approx{}$\marius{$5.5$--$8.6$}, Table~\ref{tab:snr}), but the
predicted spirals would remain unrecognisable in the velocity-centroid
(Moment~1) maps (Section~\ref{sec:obs_spirals}).
This non-detection therefore does
not yet constrain the wind.

Deeper [C\,{\sc i}] observations could also test for wind
signatures in nearly face-on disks. In B2.5e3, wind-induced structure is
visible in the synthetic systemic-velocity map even at $i=15^\circ$
(Figure~\ref{fig:channelmaps_inclination}).

In HD~163296, \citet{Urbina2024} analyze 13.1~min of archival ALMA
Band~8 [C\,{\sc i}]~1--0 observations, imaged with a $0.78''\times0.49''$ beam
and $0.3\,\mathrm{km\,s^{-1}}$ channels, and measure [C\,{\sc i}] and $^{12}$CO
emitting heights of $z/R\sim0.2$ and $0.2$--$0.3$, respectively,
significantly below the $z/R\gtrsim0.5$ [C\,{\sc i}]-emitting layer in
IM~Lup \citep{Law2023}. 

Our models associate lower layers with
slower, rotation-dominated gas, suggesting less favorable conditions
for detecting extended wind spirals. However, these heights are resolution-sensitive
and do not alone constrain wind velocities.

The thermochemical model of
\citet[][Figure~4]{Alarcon2022} likewise places abundant C\,{\sc i} near
$z/R\sim0.2$ at $R\sim50$~AU. Combining approximately 17~min of
Band~8 data at $0.65''\times0.40''$ resolution and
$0.6\,\mathrm{km\,s^{-1}}$ channel spacing, they also detect a localized bipolar
anomaly in the [C\,{\sc i}]~1--0 velocity-centroid map relative to CO
(their Figure~3), which they tentatively associate with planet-related
inflow or outflow rather than an extended disk wind.
The [C\,{\sc i}] channel maps of \citet[][Figure~10]{Urbina2024} show no
obvious extended wind spirals, but brightness enhancements closer to the
star may hint at our projected inner/outer lobe separation, although
the resolution and sensitivity preclude a firm identification.

\subsubsection{Magnetic-field constraints}\label{sec:obs_magnetic_constraints}

In TW~Hya, \citet{teague2025b} infer a total field strength of
order 10~mG at $60$--$120$~AU in the CN-emitting layer. Their fits favor
a nearly vertical field at radii interior to the dust continuum gap at
$\sim82$~AU and an in-plane field just outside it, where the radial and toroidal
components cannot be distinguished. The CN excitation is consistent
with LTE, so it gives a lower limit on the local gas density and hence
on the gas pressure and plasma $\beta$ in the emitting layer.

Across our sequence, as $\beta_0$ decreases from $5\times10^4$ to
$1.25\times10^3$ (initial midplane $|B_z|$ at 100~AU of $0.074$ and
$0.47$~mG, respectively), the median $|B_\phi|$ in the hatched regions of
Figure~\ref{fig:channelmaps_beta} rises overall from $1.3$ to $2.6$~mG.
From the weakest to the strongest run, the doubling of $|B_\phi|$
raises the median magnetic pressure by about a factor of four, while the
median gas pressure in the same regions falls by about a factor of five.
Together these changes explain why the median $\beta$ falls about twentyfold, from $16.8$ to $0.82$.
Differential rotation winds the poloidal field
(Section~\ref{sec:inner_evolution}), and the toroidal component dominates
the magnetic pressure in these regions\footnote{Computing $\beta$ from $B_\phi$
alone changes the medians by at most about 4\%.}.
The further decrease in $\beta$ between the two strongest-field runs
mainly reflects lower gas pressure. 

The simulations thus give a model-dependent relation between
the initial midplane vertical field and the late-time atmospheric
toroidal field. The two strongest-field runs yield nearly the same
atmospheric $|B_\phi|$, so even within this sequence that measurement
would poorly constrain the initial vertical field at the strong-field
end. Inferring the midplane vertical flux in TW~Hya would require
predicting the field components probed by CN for a range of midplane
fluxes in a model of that disk.

Uncertainty in the masses of observed disks also affects the
field strengths inferred from our simulations. At fixed temperature and
vertical field strength, a higher surface density raises the initial
midplane $\beta_0$. The field strength corresponding to a given
$\beta_0$ in our spiral comparison therefore depends on the adopted
surface density.

\subsection{Directions for future observations}

Our results suggest the following strategy for detecting wind signatures in [C\,{\sc i}]. The [C\,{\sc i}]~1--0 line at $492.16$~GHz lies in ALMA Band~8. Because the [C\,{\sc i}] emission is faint and extended, surface-brightness sensitivity matters more than resolution: a beam of $\approx0.2$--$0.3''$ retains most of the Moment~1 shift of the spirals while collecting several times more flux per beam than a $0.1''$ beam (Section~\ref{sec:obs_spirals}).

With the deeper Band~8 setup at $0.3''$, the [C\,{\sc i}]~1--0
channel maps reach $\mathrm{S/N}\approx11$--$17$ in the three detectable
runs listed in Table~\ref{tab:snr}. At $0.1''$, reaching
$\mathrm{S/N}=3$ in the sampled channels requires about 6--13~h on source
(Section~\ref{sec:obs_channel}).
We recommend $\approx0.2\,\mathrm{km\,s^{-1}}$ channels.
If the goal also includes measuring the disk-integrated line
profile, the velocity coverage should extend at least
$\pm5\,\mathrm{km\,s^{-1}}$ from systemic to capture the line wings
(Section~\ref{sec:lineprofiles}). Large, moderately inclined disks
with elevated C\,{\sc i} layers, such as IM~Lup, are promising
targets, although emitting height alone does not constrain field
strength. Disks with resolved $^{12}$CO maps from DSHARP, MAPS,
and exoALMA provide a natural sample for [C\,{\sc i}] follow-up
\citep{andrews18,Oberg2021,teague2025}. Complementary $^{12}$CO maps at $\lesssim0.1''$, where
available, could distinguish heated accretion-layer emission from
other narrow disk-emission structures (Section~\ref{sec:obs_spirals}).

The [C\,{\sc i}]~2--1 line at $809$~GHz in ALMA Band~10 is
a complementary target for future wind searches. It can be brighter
in warm gas, and \citet{Leemker2024HD100546} present observations of this
line in HD~100546. Comparing resolved maps in both transitions could help
identify where the wind signatures originate, since differences in
excitation and optical depth\footnote{The optical depth of each line
depends on the neutral-carbon column per unit velocity, the transition
strength, and the populations of the fine-structure levels.} can cause
the lines to trace different layers of the flow. Lower atmospheric
transmission and stronger sensitivity to water vapor make Band~10
observations more demanding and favor very dry, stable conditions.

\section{Summary}
\label{sec:summary}

We investigated the observable signatures of magnetized disk winds in PPDs using global, two-dimensional axisymmetric non-ideal MHD simulations covering 1--300~AU and both disk hemispheres. We varied the initial magnetic-field strength, FUV shielding, stellar X-ray luminosity, and Hall polarity, and followed the simulations for up to 28,000 inner orbits ($\simeq5.4$~orbits at $R=300$~AU). Using a parameterized carbon-abundance prescription and \texttt{RADMC-3D} post-processing, we constructed $^{12}$CO $J=2$--1 and [C\,{\sc i}]~1--0 channel maps, moment maps, and integrated line profiles, and assessed their detectability with ALMA. Our main findings are as follows.

Wind visibility depends jointly on magnetic-field strength and which layers of the flow the tracers sample. Wind-induced projected poloidal motion produces spiral-shaped extensions in near-systemic channel maps and twists the Moment~1 velocity pattern. Prominent [C\,{\sc i}]~1--0 spirals occur at initial midplane plasma-beta values $\beta_0=5\times10^3$--$2.5\times10^3$, whereas $^{12}$CO spirals require our strongest fiducial field, $\beta_0=1.25\times10^3$. Sightlines with total optical depth greater than unity contribute about half of the selected $^{12}$CO spiral brightness and about 14\% of the selected [C\,{\sc i}] spiral brightness in the two cases analyzed. 

In spatially integrated [C\,{\sc i}]~1--0 profiles, the wind fills in the line center and broadens the wings while preserving the double horns. Integrated CO profiles change appreciably only in the strongest-field run. We find that our normalized [C\,{\sc i}] wind profiles can be closely matched by rotation-plus-microturbulence models, with $\alpha_{\rm line}=(\sigma_{\rm turb}/c_s)^2=0.04$ and $0.64$ for $\beta_0=10^4$ and $2.5\times10^3$, respectively, although differences remain in the stronger-field wings. This similarity calls for particular caution when inferring turbulence from integrated line profiles: coherent wind motions can be mistaken for substantial turbulent broadening. Spatially resolved velocity information (e.g. channel maps) can help distinguish these contributions.

Ambipolar heating of the midplane current layer can produce narrow bright stripes in CO channel maps, potentially revealing an accretion layer even without a CO wind spiral. Resolving these stripes likely requires a beam of $\lesssim0.1''$ ($\lesssim16$~AU at the adopted IM~Lup distance of 158~pc) in nearby disks.

Asymmetries across the disk midplane that develop spontaneously in our simulations can produce pronounced brightness asymmetries in [C\,{\sc i}]~1--0 channel maps. Enhanced stellar X-ray luminosity and aligned Hall drift appear to promote these asymmetries, but they also develop spontaneously in our Hall-free weak-field run with $\beta_0=5\times10^4$.

Secular evolution cannot be neglected: spiral brightness changes as the emitting column depletes and the flow projection evolves, without necessarily indicating a weakening wind. The late fading suggests that strong-field CO spirals may be transient over disk lifetimes, but our simulations do not establish their eventual disappearance. The models with [C\,{\sc i}]~1--0 wind features deplete more slowly. Their late time accretion rates at 20~AU are $\sim(0.8$--$2)\times10^{-7}\,M_\odot\,\mathrm{yr}^{-1}$, compared with $\sim3\times10^{-7}\,M_\odot\,\mathrm{yr}^{-1}$ in the CO-spiral model. Whether [C\,{\sc i}] spirals remain observable longer than their CO counterparts is uncertain.

To find winds that CO alone can miss, we recommend deep ALMA Band~8 [C\,{\sc i}]~1--0 observations of large, inclined disks at $0.2''$--$0.3''$ resolution and $\sim0.2\,\mathrm{km\,s^{-1}}$ channel width, prioritizing surface-brightness sensitivity. Higher-resolution CO maps, where available, could probe the deeper molecular layer and help distinguish emission from a heated accretion layer from other narrow features. Wind non-detections must be interpreted together with chemical stratification, sensitivity, and evolutionary state rather than as evidence for an absent outflow.

\begin{acknowledgments}
We thank Geoffroy Lesur for early guidance and Xue-Ning Bai for helpful discussions on the setup of our simulations. 
This work was supported in part by the National Science Foundation
under Grant No.\ 2407762. The simulations were run on the Nova cluster
at Iowa State University and the Vista cluster at the Texas Advanced
Computing Center. Simulation data were stored on Nova.
\end{acknowledgments}

\section*{AI Use Disclosure}
We used OpenAI Codex and Anthropic Claude Cowork to help modify the IDEFIX
simulation setup code, develop Python scripts for visualizing simulation and
ray-tracing outputs, and check references and sensitivity calculations.
We used Codex to assist with drafting and editing the manuscript.
The authors take responsibility for the scientific results, figures, and
final text.

\appendix

\section{Hydrostatic-equilibrium solver}\label{app:hse_solver}

\subsection{Reduction to a fixed-sound-speed equation}

For a prescribed sound-speed field $c_s^2(r,\theta)$,
Eqs.~\eqref{eq:hse_polar} and \eqref{eq:hse_radial} form a linear differential
equation for $L=\ln P$, since $v_\phi^2$ can be eliminated between them.  The
full HSE construction is nevertheless nonlinear indirectly, since $c_s^2$ is not an
independently prescribed field. After the initial iteration it depends on the radial column density via Equation (\ref{eq:temperature}).  Thus,
each fixed-$c_s^2$ differential problem is formally linear in $L$, whereas the
coupled temperature--density fixed point described below is nonlinear.  In addition, the
smooth positive-part regularization of $v_\phi^2$ introduced below makes the
implemented discrete row residual nonlinear.  Substituting
Eq.~\eqref{eq:hse_radial} into Eq.~\eqref{eq:hse_polar} gives
\begin{equation}
    \frac{\partial L}{\partial \theta}
    = \frac{\cot\theta}{c_s^2}\left(\frac{GM_*}{r} + r\,c_s^2\,\frac{\partial L}{\partial r}\right),
    \label{eq:hse_combined}
\end{equation}
which couples each polar row to its radial neighbours through
$\partial L/\partial r$.

\subsection{Polar row march}

We discretize the meridional domain on a polar mesh.  The index $i=0,\ldots,N_r-1$ labels radial cell centres
$r_i$, while $j=0,\ldots,N_\theta-1$ labels polar cell centres $\theta_j$;
thus $L_{i,j}\equiv L(r_i,\theta_j)$, and a ``row'' is the radial vector
$\boldsymbol L_j=(L_{0,j},\ldots,L_{N_r-1,j})$ at fixed $\theta_j$. The
midplane row provides the initial condition for the march.  Rows with
$\theta_j<\pi/2$ ($\theta_j>\pi/2$) are then solved successively toward the upper (lower) polar boundary.  Within each new polar row, all $N_r$ values of $L_{i,j}$ are
determined simultaneously by Newton's method (see below) because the radial derivative couples neighbouring
values of $i$.

The radial mesh is padded inward to $0.5\,$AU using the same
logarithmic spacing as the active grid.  This places the solver's inner boundary inside the active grid's inner
edge while retaining the radial stencil needed for the polar march. We
discard the padding after convergence.  On this padded mesh, the radial derivative is in general represented by the
three-point quadratic stencil (second order accurate in $\Delta r$)
\begin{equation}
    (D_rL)_{i,j}=\sum_k D_{ik}L_{k,j},
    \label{eq:hse_radial_stencil}
\end{equation}
where only $k=i-1,i,i+1$ contribute in the interior.  Second-order forward and
backward stencils are used at the two radial boundaries.

Recall that the quantity in parentheses on the right-hand side of
Eq.~\eqref{eq:hse_combined} is simply the squared azimuthal velocity.  On the
discrete mesh we denote this provisional, unregularized value by
\begin{equation}
    \hat v_{\phi,i,j}^{2}
    =\frac{GM_*}{r_i}+r_i c_{s,i,j}^2(D_rL)_{i,j}.
    \label{eq:hse_qraw}
\end{equation}
During a Newton iteration the trial pressure profile can temporarily make
$\hat v^{2}_{\phi,i,j}<0$, even though a negative squared rotation speed is unphysical.
Rather than impose the non-differentiable clipping $\max(\hat v^{2}_{\phi,i,j},0)$, the code
uses its smooth approximation
\begin{equation}
    \left(\hat v^{2}_{\phi,i,j}\right)^{+}=\frac{1}{2}\left(\hat v^{2}_{\phi,i,j}
    +\sqrt{\hat v^{4}_{\phi,i,j}+\delta_v^2}\right),
    \label{eq:hse_qplus}
\end{equation}
The smoothing scale $\delta_v=10^{-3}\,v_K^2(1\,\mathrm{AU})$ has units of
speed squared. The approximation tends to $\max(\hat v^{2}_{\phi,i,j},0)$
as $\delta_v\rightarrow0$.

If $j'$ denotes the already
converged row immediately closer to the midplane and
$\Delta\theta_j=\theta_j-\theta_{j'}$, trapezoidal integration of
Eq.~\eqref{eq:hse_combined} gives for each radial cell the nonlinear residual:
\begin{equation}
    {\cal R}_{i,j}=L_{i,j}-L_{i,j'}
    -\frac{\Delta\theta_j}{2}
    \left[
    \frac{\left(\hat v^{2}_{\phi,i,j}\right)^{+}\cot\theta_j}{c_{s,i,j}^2}
    +\frac{\left(\hat v^{2}_{\phi,i,j'}\right)^{+}\cot\theta_{j'}}{c_{s,i,j'}^2}
    \right]=0.
    \label{eq:hse_row_residual}
\end{equation}
The residual is nonlinear in the unknowns $L_{i,j}$ of the current row, because $\hat v^{2}_{\phi,i,j}$ depends on them through the radial derivative $D_rL$ and enters through the smooth positive part; the preceding row $L_{i,j'}$ is known and held fixed.

\subsection{Newton solver and row linear algebra}

For the polar row $j$, let
$\boldsymbol L_j^{(m)}=(L_{0,j}^{(m)},\ldots,L_{N_r-1,j}^{(m)})^{\mathsf T}$
denote the current approximation at Newton iteration $m$.  Evaluating
Eq.~\eqref{eq:hse_row_residual} at this approximation gives the residual
vector
$\boldsymbol{\cal R}^{(m)}=({\cal R}_{0,j}^{(m)},\ldots,
{\cal R}_{N_r-1,j}^{(m)})^{\mathsf T}$.  We seek a correction
$\delta\boldsymbol L^{(m)}=(\delta L_0^{(m)},\ldots,
\delta L_{N_r-1}^{(m)})^{\mathsf T}$ that drives this residual to zero.  The
Jacobian $\boldsymbol{\cal J}^{(m)}$ is the $N_r\times N_r$ matrix with entries
\begin{equation}
    {\cal J}_{ik}^{(m)}\equiv
    \left.\frac{\partial {\cal R}_{i,j}}{\partial L_{k,j}}
    \right|_{\boldsymbol L_j^{(m)}}.
    \label{eq:hse_jacobian_definition}
\end{equation}
Linearizing the residual $\boldsymbol{\cal R}_j(\boldsymbol L_j)$ about the current row,
$\boldsymbol{\cal R}(\boldsymbol L_j^{(m)}+
\delta\boldsymbol L^{(m)})\simeq
\boldsymbol{\cal R}^{(m)}+\boldsymbol{\cal J}^{(m)}
\delta\boldsymbol L^{(m)}$, gives the matrix equation
\begin{equation}
    \boldsymbol{\cal J}^{(m)}\delta\boldsymbol L^{(m)}
    =-\boldsymbol{\cal R}^{(m)},
    \qquad
    \boldsymbol L_j^{(m+1)}=\boldsymbol L_j^{(m)}
    +\delta\boldsymbol L^{(m)}.
    \label{eq:hse_newton}
\end{equation}
Suppressing the iteration superscript for readability, the individual
Jacobian entries are
\begin{equation}
    {\cal J}_{ik}=\delta_{ik}
    -\frac{\Delta\theta_j}{2}\frac{\cot\theta_j}{c_{s,i,j}^2}
    \frac{1}{2}\left(1+\frac{\hat v^{2}_{\phi,i,j}}
    {\sqrt{\hat v^{4}_{\phi,i,j}+\delta_v^2}}\right)
    r_i c_{s,i,j}^2 D_{ik}.
    \label{eq:hse_jacobian}
\end{equation}
Here $\delta_{ik}$ is the Kronecker delta and $D_{ik}$ is the radial
derivative matrix defined by Eq.~\eqref{eq:hse_radial_stencil}. The
parenthetical factor multiplied by $1/2$ is the derivative of the smooth
positive-part function in Eq.~\eqref{eq:hse_qplus} with respect to
$\hat v^{2}_{\phi,i,j}$.
A row is accepted when
$\max_i|{\cal R}_{i,j}|<10^{-10}$, with a safety limit of 30 Newton iterations.

\subsection{Outer temperature--density fixed point}

We relax the outer temperature--density iteration, not the Newton row
correction (Equation~\eqref{eq:hse_newton}). After marching from the midplane toward both poles, we recover $\rho_{i,j}=\exp(L_{i,j})/c_{s,i,j}^2$ and compute
\begin{equation}
    \Sigma_+(r_i,\theta_j)=r_i
    \int_0^{\theta_j}\rho(r_i,\theta)\sin\theta\,d\theta,
    \qquad
    \Sigma_-(r_i,\theta_j)=r_i
    \int_{\theta_j}^{\pi}\rho(r_i,\theta)\sin\theta\,d\theta.
    \label{eq:hse_columns}
\end{equation}
The simulation's disk--corona prescription then gives a target
$\widehat{c_s^2}$. For the smooth initial state, we approximate its
radial shielding column by
$\Sigma_r\simeq\min(\Sigma_+,\Sigma_-)/\epsilon$,
where $\epsilon$ is the aspect ratio at 1~AU. Using the true radial
column changes the temperature by less than 10\% in almost all cells
and never by a factor of two; differences occur near the FUV front
and relax within about an orbit after startup. Since $c_s^2$ spans
two orders of magnitude, we relax it geometrically:
\begin{equation}
    \ln c_{s,n+1}^2=(1-\lambda)\ln c_{s,n}^2
    +\lambda\ln\widehat{c_{s,n}^2}.
    \label{eq:hse_log_relax}
\end{equation}
Convergence requires
$\max|\widehat{c_s^2}-c_s^2|/c_s^2<10^{-5}$.
If this residual grows for ten successive iterations, we halve
$\lambda$ and continue from the latest finite state. This damps
oscillations of the disk--corona transition height, the main unknown
between the prescribed disk and coronal temperature profiles.
In practice, $\lambda=0.15$ sufficed for nearly all runs.

Direct iteration at the fiducial parameters generally fails to converge.
We therefore start with a broader transition (larger
$\Delta_{\mathrm{tr}}$ in Equation~\eqref{eq:wcor_dyn}) and hotter corona
(larger $h_{c,0}$), then approach the targets in ten and twenty steps,
respectively.
For efficiency, we solve on grids coarsened by factors of four and two,
then interpolate the converged solution to the target resolution.

\subsection{Resulting Equilibrium}
\begin{figure*}
    \centering
    \includegraphics[width=0.7\textwidth]{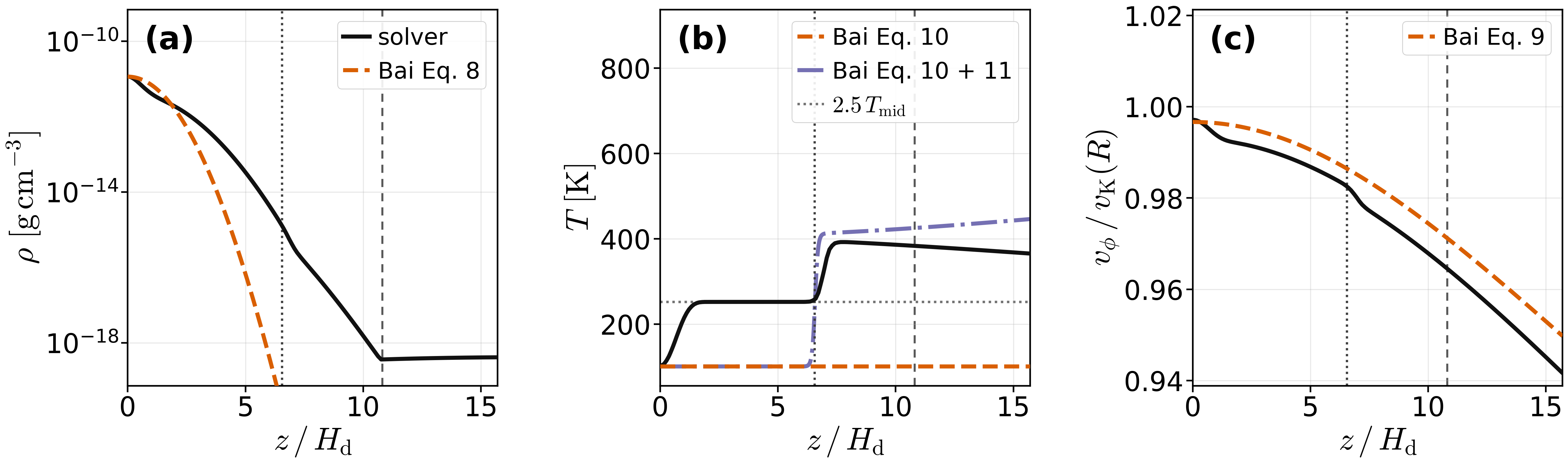}
    \caption{Initial HSE profiles at $R=5$~AU from our solver (solid)
    and the analytic model of \citet{bai2017} evaluated with our fiducial
    parameters. The vertical dotted and dashed lines mark the FUV front
    and the onset of the Alfv\'en-speed cap, respectively. The horizontal
    dotted line in (b) marks $2.5\,T_{\rm mid}$.}
    \label{fig:hse_check}
\end{figure*}

Figure~\ref{fig:hse_check} shows our fiducial equilibrium solutions. Compared with the vertically isothermal disk of \citet{bai2017},
our warm atmosphere (Section~\ref{sec:temperature}) raises the density by
orders of magnitude above a few scale heights, altering the shielding column
that sets the FUV front. The rotation speeds
agree to within one percent below the height where the Alfv\'en-speed cap
sets the density.

\section{Numerical-floor mass removal in column integrals}
\label{app:column_tracers}

The numerical density floor and Alfv\'en-speed cap add mass to the conserved
gas density.  That mass must remain in the MHD state for the clamps to control
the timestep, but it should ideally not shield the disk from the radiation used in the
heating and ionization prescriptions.  Moreover, it cannot be reconstructed
from the instantaneous values of $\rho$ and $B$ after it has been advected away
from the cell in which a clamp acted.  We therefore evolve two passive mass
tracers.  Their primitive variables $f_0$ and $f_A$ are the local mass
fractions introduced by the analytic density floor and the Alfv\'en-speed cap,
respectively, and their conserved variables are
\begin{equation}
    C_0\equiv\rho f_0,
    \qquad
    C_A\equiv\rho f_A.
    \label{eq:floor_tracer_def}
\end{equation}
IDEFIX evolves these additional conserved quantities according to
\begin{equation}
    \frac{\partial C_a}{\partial t}
    +\boldsymbol{\nabla}\!\cdot(C_a\boldsymbol v)=S_a,
    \qquad a\in\{0,A\}.
    \label{eq:floor_tracer_transport}
\end{equation}
The finite-volume tracer flux is the Riemann-solver mass flux multiplied by
the upwinded fraction $f_a$.  The tagged components therefore follow the same
numerical transport as the total mass, while the tracers themselves do not
enter the momentum, induction, or energy equations.

Only the density increment actually added during a clamp operation is tagged.
If $\rho^-$ is the density immediately before application of the two clamps,
their sequential targets and tracer increments are
\begin{align}
    \rho_0 &\equiv \max(\rho^-,\rho_{\mathrm{floor}}),
    &\Delta C_0 &= \rho_0-\rho^-, \\
    \rho_A &\equiv
    \max\!\left(\rho_0,\frac{B^2}{v_{A,\mathrm{cap}}^2}\right),
    &\Delta C_A &= \rho_A-\rho_0.
    \label{eq:floor_tracer_sources}
\end{align}
The increments are added to any tagged mass already in the cell rather than
replacing it.  Density supplied by the analytic floor in the initial condition
is tagged at initialization, and tracer changes at the damping source and
radial boundaries are made consistently with the corresponding mass changes.

The common integrand in Eqs.~\eqref{eq:sigma_radial}--\eqref{eq:sigma_below}
is then $\rho_{\mathrm{col}} \equiv\rho-C_0-C_A =\rho(1-f_0-f_A)$.
Consequently, tagged mass in a radial cell is
absent from every cumulative radial column exterior to that cell, without
classifying cells according to whether a floor is active at the current time.
The radial and two polar columns use the same $\rho_{\mathrm{col}}$.  To
suppress timestep-scale fluctuations originating near the inner radial boundary, each instantaneous column is passed
through the exponentially weighted moving average
\begin{equation}
    \overline{\Sigma}^{\,n+1}
    =(1-\alpha_\Sigma)\overline{\Sigma}^{\,n}
    +\alpha_\Sigma\Sigma_{\mathrm{raw}}^{n+1},
    \qquad
    \alpha_\Sigma=1-e^{-\Delta t/\tau_\Sigma},
    \label{eq:column_ema}
\end{equation}
where $\tau_\Sigma=0.5\,P_K(R_{\mathrm{in}})$.  
The moving-average accumulator is initialized by $\overline{\Sigma}^{\,0}=\Sigma_{\mathrm{raw}}^0$.
The filter leaves a time-independent column unchanged and attenuates temporal
variations on timescales shorter than $\tau_\Sigma$.  Relative to the local
orbital period, its averaging timescale is
$\tau_\Sigma/P_K(R) = 1/2 \left(R/R_{\mathrm{in}}\right)^{-3/2}$,
which equals $0.063$ at $R=4R_{\mathrm{in}}$ and $0.012$ at
$R=12R_{\mathrm{in}}$.  The averaging therefore targets rapid numerical
variability while leaving the secular evolution of the column structure unchanged.

\bibliography{lit}{}
\bibliographystyle{aasjournalv7}

\end{document}